\documentclass[a4paper,11pt]{article}
\usepackage{jcappub}
\usepackage{aas_macros}   % defines \mnras, \apj, \prd, \jcap used by the ADS .bib

\usepackage[T1]{fontenc}
\usepackage{comment}
\DeclareRobustCommand{\VAN}[3]{#2}
\let\VANthebibliography\thebibliography
\def\thebibliography{\DeclareRobustCommand{\VAN}[3]{##3}\VANthebibliography}
\DeclareUnicodeCharacter{2212}{-}

\usepackage{tikz}
\usepackage{tikz-feynman}
\usetikzlibrary{arrows.meta,decorations.pathreplacing,calc}
\tikzfeynmanset{compat=1.1.0}
\usepackage{graphicx}	% Including figure files
\usepackage{amsmath}	% Advanced maths commands
\usepackage{bm}
\usepackage{amsfonts} % for \mathbb
\usepackage{booktabs}
\usepackage{nicematrix}
\usepackage{tikz}
\usepackage{mathtools}

\usetikzlibrary{fit,backgrounds}
\newcommand{\halfspace}{\hspace{1pt}}
\newcommand\HI{{\hbox{H\halfspace$\rm \scriptstyle I$}}}

\newcommand\HeIII{{\hbox{He\halfspace$\rm \scriptstyle III$}}}
\newcommand\OIII{{\hbox{O\halfspace$\rm \scriptstyle III$}}}

\newcommand{\Dop}{\hat{\bm{\mathcal{D}}}}
\newcommand{\Th}{\hat{\bm{\vartheta}}}
\newcommand{\Ps}{\hat{\bm{\psi}}}
\newcommand{\iu}{\mathrm{i}}
\title{Evolving perturbations in the cosmic photoionizing ultraviolet background}
\author[a,b]{Sankalan Bhattacharyya}
\author[a,b]{and Avery Meiksin}
\affiliation[a]{Higgs Centre for Theoretical Physics, University of Edinburgh, James Clerk Maxwell Building, Mayfield Rd, Edinburgh EH9 3JZ, UK}
\affiliation[b]{Institute for Astronomy, University of Edinburgh, Blackford Hill, Edinburgh EH9 3HJ, UK}
\emailAdd{Sankalan.Bhattacharyya@ed.ac.uk}
\emailAdd{meiksin@ed.ac.uk}
\abstract{ We describe analytically how fluctuations develop in the cosmic photoionizing radiation background, developing a formalism for computing large-scale structure correlations interfaced against the population statistics of ionising sources. We study observationally accessible clustering signatures of source memory, anisotropy and density fluctuations. We also quantify general relativistic transport corrections in anticipation of future high-precision measurements of the Lyman-$\alpha$\ forest. Our formalism generalises existing radiative transfer frameworks, for the first time facilitating both anisotropic and dynamical source modelling, and on perturbed backgrounds. We illustrate how our approach may be used to constrain the emission history and beaming of ionizing source populations. We also quantify ﬂuctuations in the \HI\ Ly$\alpha$ ﬂux redshift-space power spectrum and its spatial correlation function at redshifts $z=2.3,2.8$ and 3.2. We find that large-scale photoionisation rate ﬂuctuations modify the shape of the Baryonic Acoustic Oscillation (BAO) peak in the correlation function, and show that varying astrophysical source parameters lead to order unity magnitude modulation of its amplitude. These effects introduce a potential systematic bias to be considered when interpreting upcoming higher redshift Lyman-$\alpha$ surveys for cosmological parameter inference requiring sub-percent precision measurement of the BAO position.}
\begin{document}
\maketitle
\flushbottom

%%%%%%%%%%%%%%%%% BODY OF PAPER %%%%%%%%%%%%%%%%%%
\section{Introduction}
Cosmic radiation fields mediate the furthest-reaching astrophysical signals after gravitation, exerting appreciable influence on the large-scale structure of the Universe. In particular, the ultra-violet background (UVB) is responsible for molding the ionization state of the baryonic filaments populating the cosmic web, carrying photons whose mean-free paths cover sizable fractions of the Hubble horizon. Thus, we anticipate large-scale clustering features in the ionization equilibrium of this intergalactic medium (IGM) to canvass coherent astrophysical signatures and potentially interfere with the inference of cosmological parameters. The material itself occupies a unique position among the late-universe cosmic species, in contrast to the primordial relics, as fluctuations in the UVB are both source driven and feedback sensitive. Instead of streaming from a distant boundary, the field is continuously fed in the late Universe by Active Galactic Nuclei (AGN) and galaxies, sources with complex and evolving population statistics. The spatial clustering and emission statistics of these sources may be expected to induce rich clustering features in the radiation field. However, existing theoretical tools, including cosmological simulations and effective field theory frameworks are not capable of effectively distinguishing these signals. The current generation of simulation suites lack the dynamic range to evolve the gigaparsec size boxes required for percent-level clustering analysis while also resolving kiloparsec scale sources. Moreover, radiative transfer is computationally expensive and capabilities are currently limited to hydrodynamic approximations that do not resolve detailed angular structure or ray-tracing schemes that simplify light-travel times and concentrate on a few sources. On the other hand, the existing EFT formulation of the structure of the intergalactic gas \cite{ivanov2024dontmissforesttrees} does not consider radiative transfer effects, and the nonlocal transport structure cannot be characterized by a quasi-local bias expansion along dark matter world-lines. This motivates the development of bottom-up theoretical frameworks formalizing the transfer of astrophysical signals onto cosmological structure.

We expect the UVB to influence a number of astrophysical probes sensitive to IGM physics. In particular, the increasing depths of Quasi-Stellar Object (QSOs) surveys are enabling increasingly accurate determinations of the large-scale structure of the Intergalactic Medium (IGM), and over increasing spatial scales. This is measured through the Ly$\alpha$ forest, the signature fluctuations that the IGM induces in the spectra of high redshift QSOs \cite{Bautista_2017, 2017A&A...608A.130D}. Fluctuations in the photoionizing UVB induced by QSOs \cite{2004ApJ...610..642C,2004MNRAS.350.1107M,Pontzen_2014}, as well as thermal fluctuations from QSO \HeIII\ regions \cite{2024MNRAS.535.1035M}, leave an imprint on the \HI \ power spectrum of the Ly$\alpha$ forest, offering the possibility of using the Ly$\alpha$ forest flux auto-correlation function and power spectrum to place constraints on the properties of QSOs, such as their lifetimes \cite{2019MNRAS.482.4777M}, radiative opening angles \cite{Suarez_2017} and far ultra-violet (FUV) spectra \cite{2026arXiv260916992I}.

The use of steady-state, isotropic radiative transfer models has become standard in perturbative studies of the large-scale IGM and the BAO signal \cite{2014MNRAS.442..187G, 2014ApJ...792L..34P, 2023MNRAS.520..948L}.
The lack of time-dependence presents an obvious drawback. Observations show strong evolution in the comoving number density of QSOs \cite{2019ApJ...884...19G, Kulkarni_2019}, the dominant sources of the UVB at $z<4$ \cite{2012ApJ...746..125H}. The comparison of QSO numbers to the numbers of local massive black holes \cite{1992MNRAS.259..725S, 1998MNRAS.300..817H, 1998ApJ...503..505H, 2002MNRAS.335..965Y}, the numbers and clustering strengths of QSOs \cite{2008MNRAS.390.1179W, 2013ApJ...762...70C, Pizzati_2024}, and the sizes of regions of decreased Ly$\alpha$ absorption proximate to a QSO \cite{2003AJ....126....1W, 2019ApJ...883..123Z, 2021MNRAS.505..649K}, suggest QSOs have finite lifetimes of as short as a million years to approaching a billion years.

AGN unification models require the emission from quasars to be significantly beamed \cite{2015ARA&A..53..365N}; this introduces anisotropy into the system which the UVB models must incorporate. Imaging in [\OIII] emission reveals biconal photoionization beaming \cite{1988ApJ...328..519P, 1989Natur.341..422T}, as does X-ray imaging with \emph{Chandra} \cite[eg][]{2018ApJ...855..131F}. Comparisons of dust and X-ray emission suggest covering fractions of the central engine of 30 to 60 percent, as do comparisons of the numbers of Type-II to Type-I AGN. Direct \emph{Hubble Space Telescope} imaging of extended biconal [\OIII] emission around the central engine suggest opening angles for ionizing radiation of about $30^\circ-70^\circ$ \cite{2013ApJS..209....1F, 2024MNRAS.535..621T}. These AGN are all at low redshifts ($z<1$). The opening angles of the ionization cones of high redshift ($z>2$) AGN are largely unconstrained by direct measurements. An attempt to constrain the opening angles using photoionization of the Ly$\alpha$ forest measured in QSO sightlines with a nearby foreground QSO suggests a bimodal distribution of highly obscured or only partially obscured QSOs, although the number of such pairs is still low \cite{2018ApJ...861..122S}. An investigation of anisotropic steady-state sources shows that the shot noise in the power spectrum of the UVB will be suppressed compared with the assumption of isotropic sources since the actual number density of sources is larger by the inverse of the biconal solid angle \cite{Suarez_2017} (SP17). For moderate beaming as suggested by low redshift AGN, this effect is inadequate to suppress the expected shot noise contribution to the BAO signal detected at $z\simeq2.3$. Allowing for finite AGN lifetimes of less than 100~Myr, however, may be adequate for suppressing the shot noise contribution \cite{2019MNRAS.482.4777M} (MM19), compared with the predictions for isotropic sources.

In this paper, we extend modeling of the transport of UVB fluctuations and calculate estimates for large-scale correlations in the ionizing background. We present a general framework which facilitates both anisotropic and dynamical source modeling, and estimate their imprint on Ly$\alpha$ flux measurements using simple conical beaming and finite lifetime source models. We investigate the interplay of these two effects and quantify the impact of UVB fluctuations on the distortion of the Baryon Acoustic Oscillation (BAO) scale signal in the Ly$\alpha$ forest. We also formulate a general relativistic description of the dynamics and quantify the influence of gravitational fluctuations on the clustering of the ionising background. The paper is structured as follows. In the next section we introduce our theoretical approach,  deriving the transport equations that govern the evolution of statistical moments of fluctuations and then present fiducial modeling for sourcing such fluctuations. In Sec.~3, we characterize asymptotics and explore how our approach recovers existing results. In Sec. ~4, we describe the machinery used to connect the clustering in the UVB to the observable Ly$\alpha$ flux power spectrum. In Sec.~5, we apply our framework to estimate the large-scale Ly$\alpha$ flux power spectrum and auto-correlation functions for fiducial source models. We summarise our results in the Conclusions section. Further details of the derivations and our models, along with the relativistic extension, are in the appendices. For numerical calculations, we assume cosmological parameters from the Planck 2018 data release \cite{2020}.

\section{Theoretical framework}

\subsection{Cosmological radiative transfer}
A homogenous and isotropic universe may be described on large-scales as an unperturbed FLRW spacetime, characterized by the following line element,
\begin{equation}
\mathrm{d} s^2=-\mathrm{d} t^2+a^2(t)\left(\frac{\mathrm{d} r^2}{1-k r^2}+r^2 \mathrm{~d} \Omega^2\right).
\end{equation}
(We take the speed of light $c=1$.) Given a geometry, the transport of a relativistic species may then be formulated following \cite{1966AnPhy..37..487L},

\begin{equation}
p^\alpha \frac{D F}{d x^\alpha}=C_{\nu}[F], \quad\text{where}\quad\frac{D}{d x^\alpha} \equiv \frac{\partial}{\partial x^\alpha}-\Gamma_\alpha{ }^\beta{ }_\gamma p^\gamma \frac{\partial}{\partial p^\beta},
\end{equation}
$F$ is the photon phase-space distribution function and $C_{\nu}$ is the collisional operator. When considering radiation, the distribution function may be transformed to intensity as $I_\nu=E^3 hF$, where $E$ is the photon energy. For the unperturbed FLRW metric equation, the cosmological radiative transfer equation for the specific intensity $I_v$ (in units of energy flux per frequency per solid angle) for such  an expanding spacetime at a position $\boldsymbol{r}$ in direction $\hat{\boldsymbol{n}}$ at cosmic epoch $t$ is (re-inserting factors of $c$)

\begin{equation}
\begin{aligned}
\frac{1}{c} \frac{\partial I_v(\boldsymbol{r}, \hat{\boldsymbol{n}}, t)}{\partial t} & +\frac{1}{c} \frac{\dot{a}}{a}\left[3 I_v(\boldsymbol{r}, \hat{\boldsymbol{n}}, t)-v \frac{\partial I_v(\boldsymbol{r}, \hat{\boldsymbol{n}}, t)}{\partial v}\right] \\
& +\hat{\boldsymbol{n}} \cdot \nabla I_v(\boldsymbol{r}, \hat{\boldsymbol{n}}, t) \\
& =-\alpha_v(\boldsymbol{r}, \hat{\boldsymbol{n}}, t) I_v(\boldsymbol{r}, \hat{\boldsymbol{n}}, t)+j_v(\boldsymbol{r}, \hat{\boldsymbol{n}}, t)
\label{eq:Inu}
\end{aligned}
\end{equation}
where $\alpha_\nu$ is the inverse attenuation length (also known as the absorption coefficient), $j_v$ is a source term (the angle-dependent emission coefficient), and $a(t)$ is the cosmological expansion factor, related to redshift $z$ by $a=1 /(1+z)$. Gravitational inhomogeneities play a subdominant role and so, for clarity, are neglected in the main text; we formulate the dynamics on perturbed backgrounds in Appendix \ref{appendix: Relativistic Effects} and quantify the corrections in Sec.~5.

We begin with the approach of \cite{2019MNRAS.482.4777M} (MM19), summarised here. For most of this work, we consider solutions to the frequency-integrated form of the radiative transfer equation, assuming spatially correlated spectral fluctuations are subdominant to the percent level as indicated in MM19. As we are ultimately interested in fluctuations in the \HI\ photoionisation rate, to derive a frequency-averaged equation, we integrate Eq.~(\ref{eq:Inu}) over frequency, weighting by the frequency dependence of the \HI\ photoionisation cross-section, taken to be $\sigma_\nu \sim \nu^{-3}$,

\begin{equation}
\frac{1}{c} \dot{f}+\frac{1}{c} \frac{\dot{a}}{a} \frac{I_L \sigma_L}{h_{\mathrm{P}}}+\hat{\boldsymbol{n}} \cdot \nabla f=-\alpha_{\mathrm{eff}} f+j,
\end{equation}
where the frequency averaged fields are explicitly defined by,

\begin{equation}
f \equiv \int_0^{\infty} \mathrm{d} v\left(\frac{I_v}{h_{\mathrm{P}} v}\right) \sigma_v, \quad j \equiv \int_0^{\infty} \mathrm{d} v\left(\frac{j_v}{h_{\mathrm{P}} v}\right) \sigma_{\mathrm{v}}
\end{equation}
and the effective attenuation coefficient is constructed from,

\begin{equation}
\alpha_{\mathrm{eff}} \equiv \frac{\int_0^{\infty} \mathrm{d} v \frac{I_v}{h_p v} \alpha_\nu \sigma_v}{\int_0^{\infty} \mathrm{d} v \frac{I_v}{h_{p} v} \sigma_v}.
\end{equation}
Here $I_L$ and $\sigma_L$ are the values of the metagalactic intensity and photoelectric absorption cross-section at the photoelectric threshold energy, respectively. In terms of the dimensionless absorption coefficient and spectral redshift factor

\begin{equation}
\chi \equiv \frac{c}{H}\left\langle\alpha_{\text {eff }}\right\rangle, \quad \zeta \equiv \frac{\left\langle I_L\right\rangle \sigma_L}{h_{\mathrm{P}}\langle f\rangle},
\end{equation}
respectively, and the dimensionless radiation field evolution factor

\begin{equation}
\phi \equiv \frac{c\langle j\rangle / H}{(\chi+\zeta)\langle f\rangle},
\end{equation}
the linearly perturbed time-dependent radiative transfer equation in Fourier space for comoving wavevector $\boldsymbol{k}$ is 

\begin{equation}
\partial_{\bar{t}} \tilde{\delta}_f+(\phi-1)\zeta\tilde\delta_f+ \zeta \tilde{\delta}_{I_L}-\mathrm{i} a^{-1} \hat{\boldsymbol{n}} \cdot \boldsymbol{\kappa} \tilde{\delta}_f+\phi\chi\tilde{\delta}_f=\chi b_{\chi, \Gamma}\left(\tilde{\delta}_{\mathrm{S}}-\tilde{\delta}_{\Gamma}\right),
\label{eq:tdrt}
\end{equation}
where $\boldsymbol{\kappa}=c\boldsymbol{k}/H(\bar t)$ and $d\bar t=H(t)dt$. Here, $\langle...\rangle$ denotes spatial averaging, assuming statistical ergodicity, and $\tilde{\delta}_{\mathrm{S}}$ is an \lq effective source term,\rq\ defined by
\begin{equation}
\tilde{\delta}_{\mathrm{S}}(\bar{t})=q(\bar{t}) \tilde{\delta}_j(\bar{t})-\frac{b_{\chi, \delta}}{b_{\chi, \Gamma}} \tilde{\delta},
\label{eq:dS}
\end{equation}
where,
\begin{equation}
q(\bar{t}) \equiv \frac{[c\langle j(\bar{t})\rangle / H(\bar{t})]}{b_{\chi, \Gamma}(\bar{t}) \chi(\bar{t})\langle f(\bar{t})\rangle} = \left[\frac{\phi(\bar{t})}{b_{\chi, \Gamma}(\bar{t})}\right]\left[1 + \frac{\zeta(\bar{t})}{\chi(\bar{t})}\right],
\end{equation}
and $\tilde{\delta}_j \equiv \widetilde{\delta j}/ \langle j\rangle$.

We identify $\tilde{\delta}_{I_L} \equiv 
\widetilde{I_L}/\langle I_L\rangle$ with $\tilde{\delta}_f$ to solve Eq.~(\ref{eq:tdrt}) since the fluctuations in the $\sigma_v$-weighted photoionizing background likely trace the fluctuations at the Lyman limit. Following MM19, we have assumed that attenuation depends smoothly only on the density and ionization rate, introducing the two bias parameters $b_{\chi, \delta}$ and $b_{\chi, \Gamma}$. We also adopt the MM19 values, $b_{\chi,\delta}=1$ and $b_{\chi,\Gamma}=-0.2$. A dependence on gas temperature is absorbed into $b_{\chi, \delta}$ because of the effective equation of state relating temperature to density. We do not here include the effects of peculiar velocity on the threshold energies for Lyman series and Lyman continuum absorption. These are expected to be small, down by a factor $v/c$ for peculiar velocity $v$. As we show in the Appendix when discussing a fully general relativistic treatment, these effects remain small.

\subsection{Boltzmann hierarchy}

The formulation of MM19 is in the isotropic source limit where all source emission is independent of local orientations $\hat{\boldsymbol{n}}$. Here, we drop this assumption, and consider the angular structure of the radiation field, facilitating anisotropic sources following a similar approach to SP17. We express the direction vector $\hat{\boldsymbol{n}} = (\sin \theta \cos \phi, \sin \theta \sin \phi, \cos \theta)$ and, to simplify the analysis, rotate the coordinate system such that the wavevector $\boldsymbol{\kappa}$ lies along the $\hat{z}$ axis, i.e., $\boldsymbol{\kappa} = (0, 0, \kappa)$. The product $\hat{\boldsymbol{n}} \cdot \boldsymbol{\kappa}$ appearing in the radiative transfer equation then becomes,

\begin{equation}
\hat{\boldsymbol{n}} \cdot \boldsymbol{\kappa}=\kappa \cos \theta=\sqrt{\frac{4 \pi}{3}} \kappa\, Y_{10}(\theta, \phi).
\end{equation}

To allow for directional dependence of the emissivity and metagalactic intensity, we expand both in a spherical harmonic hierarchy such that for any anisotropic distribution $F$,

\begin{equation}
F(\boldsymbol{x}, \hat{\boldsymbol{n}})=\sum_{\ell^{\prime}, m^{\prime}} F^{\ell^{\prime} m^{\prime}}(\boldsymbol{x}) Y_{\ell^{\prime} m^{\prime}}(\hat{\boldsymbol{n}}),
\end{equation}
for $\ell\in\mathbb{N}$ and $m\in\{-\ell, ... ,\ell\}$. We then multiply both sides of the radiative transfer equation by $Y_{\ell^{\prime} m^{\prime}}^*(\hat{\boldsymbol{n}})$ and integrate over all angles $\hat{\boldsymbol{n}}$. Three classes of distributions arise:\ isotropic distributions, anisotropic distributions and anisotropic distributions projected onto $Y_{10}(\theta, \phi)$ arising from the streaming of the radiation. For isotropic terms $\tilde{\delta} \text { and } \tilde{\delta}_{\Gamma}$ only the $\ell = 0$, $m = 0$ case survives the integration, so we multiply by Kronecker delta factors $\delta_{0 \ell} \delta_{0 m}$ scaled by the zeroth harmonic  $Y_{00}(\theta, \phi) = 1/\sqrt{4\pi}$. For the anisotropic fields $\tilde{\delta}_f$, $\partial_{\bar{t}} \tilde{\delta}_f$ and $\tilde{\delta}_S$, the orthogonality of the spherical harmonics picks out the respective coefficients $\tilde{\delta}_f^{\ell m}$, $\partial_{\bar{t}} \tilde{\delta}_f^{\ell m}$ and $\tilde{\delta}_S^{\ell m}$.
    
Finally, the free-streaming term (the third term in Eq.~[\ref{eq:tdrt}]) reduces to an anisotropic distribution multiplied by $Y_{10}(\theta, \phi)$. This term may be simplified according to standard results regarding integral products of the spherical-harmonic basis. The relevant  identity in terms of Wigner-3j symbols is, 

\begin{equation}
\begin{aligned}
\iint \mathrm{d}^2 \hat{\boldsymbol{n}} Y_l^m(\boldsymbol{n}) Y_1^0(\boldsymbol{n}) Y_{l+1}^{* m}(\hat{\boldsymbol{n}})&=(-1)^m \sqrt{\frac{(2 l+1)(3)(2 l+3)}{4 \pi}}\left(\begin{array}{ccc}
l & 1 & l+1 \\
0 & 0 & 0
\end{array}\right)\left(\begin{array}{ccc}
l & 1 & l+1 \\
m & 0 & -m
\end{array}\right)\\
&=\sqrt{\frac{3(l+m+1)(l-m+1)}{4 \pi(2 l+1)(2 l+3)}}\\
\end{aligned}
\end{equation}
We use this identity to calculate the integral for two values of $\ell^{\prime}$ in the sum over spherical modes, namely $\ell^{\prime}=\ell \pm 1$. By the triangle condition, integrals for any other value of $\ell^{\prime}$ vanish. We then obtain

\begin{equation}
ia^{-1}\iint\,\mathrm{d}^2\hat{\boldsymbol{n}}\,(\hat{\boldsymbol{n}} \cdot \boldsymbol{\kappa})Y_l^{* m}\tilde\delta_f=\frac{i \kappa}{a} \left\{ \sqrt{\frac{(\ell + m)(\ell - m)}{(2\ell - 1)(2\ell + 1)}} \tilde\delta_{f}^{\ell-1, m} \right.+\left.\sqrt{\frac{(\ell+m+1)(\ell-m+1)}{(2 \ell+1)(2 \ell+3)}} \tilde\delta_{f}^{\ell+1, m}\right\}.
\end{equation}

We note that photoionisation rate fluctuations, which are captured by the monopole component ($\ell=0, m=0$) of the specific intensity fluctuation, for a Fourier mode $\kappa$ are
\begin{eqnarray}
\tilde{\delta}_{\Gamma}(\kappa, \bar{t})&=& \frac{\langle f\rangle \int \mathrm{d}^2 \hat{\boldsymbol{n}} \tilde{\delta}_f}{\int \mathrm{d}^2 \hat{\boldsymbol{n}}\langle f\rangle}=\frac{1}{4 \pi} \int \mathrm{d}^2 \hat{\boldsymbol{n}} \tilde{\delta}_f=\frac{1}{\sqrt{4 \pi}} \tilde{\delta}_f^{00}(\bar{t}).\nonumber\\
\label{eq:dGam}
\end{eqnarray}
where $\tilde\delta_f^{00}$ is the coefficient of the $Y_{00}$ term in the harmonic expansion of $\tilde\delta_f$.

%Multiplying by $Y_{\ell m}^*(\boldsymbol{n})$ and integrating over all angles $\boldsymbol{n}$.
Only $\tilde{\delta}_S$ in Eq.~(\ref{eq:tdrt}), through $\tilde{\delta}_j$ in Eq.~(\ref{eq:dS}), has any angular dependence on the RHS; the orthogonality of the spherical harmonics picks out the coefficients $\tilde{\delta}_j^{\ell m}$ for this term. For all other terms, only the $\ell=0, m=0$ case survives the integration. The result is that the final radiative transfer equation per spherical mode is:

\begin{equation}
\begin{aligned}
\partial_{\hat{t}} \tilde{\delta}_f^{\ell m}&+\phi \zeta \tilde{\delta}_{f}^{\ell m}-\frac{i\kappa}{a} \Bigg\{\sqrt{\frac{(\ell+m)(\ell-m)}{(2 \ell-1)(2 \ell+1)}} \tilde\delta_{f}^{\ell-1, m} +\sqrt{\frac{(\ell+m+1)(\ell-m+1)}{(2 \ell+1)(2 \ell+3)}} \tilde\delta_{f}^{\ell+1, m} \Bigg\}  \\
& + \phi\chi\tilde{\delta}_f^{\ell m}=\chi b_{\chi, \Gamma}\left(\tilde{\delta}_{\mathrm{S}}^{\ell m}-\delta_{0 \ell} \delta_{0 m}\tilde{\delta}_{\Gamma}^{00}\right),
\label{eq:tdrtlm}
\end{aligned}
\end{equation}
where $\tilde{\delta}_{\Gamma}^{00}=(4\pi)^{1/2}\tilde{\delta}_{\Gamma}$ for the isotropic scalar field $\Gamma$. This may be represented as

\begin{eqnarray}
\partial_{\hat{t}} \tilde{\delta}_f^{\ell m}&-&\sum_{\ell^{\prime}=\ell\pm1} \Theta_{m \ell \ell^{\prime}}(\kappa) \tilde{\delta}_f^{\ell^{\prime} m}+\phi\left(\chi+\zeta\right)\tilde{\delta}_f^{\ell m} \nonumber\\
& =&\chi b_{\chi, \Gamma}\left(\tilde{\delta}_{\mathrm{S}}^{\ell m}-\delta_{0 \ell} \delta_{0 m}\tilde{\delta}_{\Gamma}^{00}\right),
\end{eqnarray}
where the $\Theta_{m \ell \ell^{\prime}}(\kappa)$ tensor contains the appropriate equilibrium transfer coefficients from the left hand side of Eq.~(\ref{eq:tdrtlm}). %Therefore, we may replace $\tilde\delta_\Gamma^{00}$ by $\tilde\delta_f^{00}$ (Eq.~[\ref{eq:tdrtlm}]). Furthermore,  
There is no coupling across azimuthal ($m$) modes of the Fourier coefficients, and so each  mode may be separated into an uncoupled state space spanning $\ell$. Overall, the multipole hierarchy leaves us with a driven linear system,

\begin{eqnarray}
%\begin{aligned}
\partial_{\bar{t}} \tilde{\delta}_f^{\ell m }+ \sum_{\ell^{\prime}=\ell-1}^{\ell+1}\hat\Psi_{ m \ell \ell^{\prime}}(\kappa) \tilde{\delta}_f^{\ell^{\prime} m }
 =\chi b_{\chi, \Gamma}\tilde{\delta}_{\mathrm{S}}^{\ell m }.
%\end{aligned}
\end{eqnarray}

\subsection{Partially coherent source statistics}

\begin{figure}
    \centering
    \includegraphics[width=0.6\linewidth]{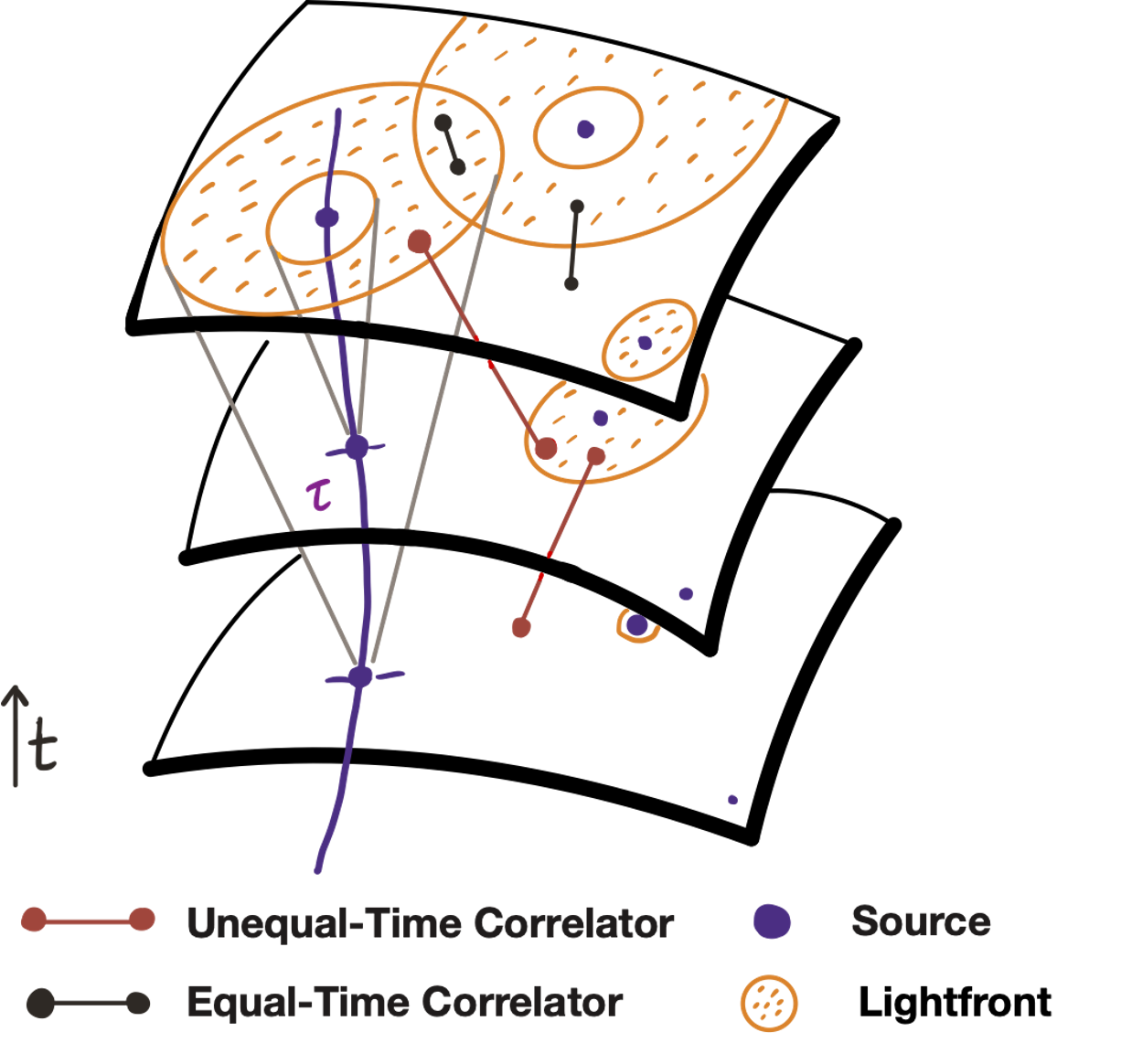}
        \caption{Schematic of emissivity statistics for finite-lifetime sources. The width of active light fronts produced by sources with a characteristic lifetime $\tau$, is contrasted against scales of inferred spatial correlations. For lifetimes much smaller than the light crossing time of the probed scale, there will be strong decoherence of unequal-time covariance of Poisson fluctuations.}
    \label{fig: Memory Schematic}
\end{figure}

The previous section has derived the equations governing deterministic evolution of UVB fluctuations. Here, we present a statistical description of how such fluctuations can be generated, with more detailed arguments offered in Appendix \ref{appendix: Effective Density}. Our approach aims to facilitate the most important astrophysical features, including the spatial clustering of the sources and the partial coherence and angular structure introduced by their finite emission histories and beaming. Following the approach of SP17, and find that the two point statistic for fluctuations in emissivity averaged over an ensemble of beamed sources with uniformly distributed orientations, each with constant emissivity J but with varying density of sources in co-moving volumes (corresponding to a Poisson distribution), is

\begin{equation}
\left\langle\delta_{j, V}^{\ell m} \delta_{j, V}^{* \ell^{\prime} m^{\prime}}\right\rangle=\frac{1}{\bar{n} V} \frac{4 \pi}{2 \ell+1} \begin{cases}\left(J_{\ell} / J_0\right)^2 & \ell=\ell^{\prime}, m=m^{\prime} \\ 0 & \text { otherwise }\end{cases}
\end{equation}
where,
\begin{equation}
j_{\text {aligned }}(\theta, \phi)=J\begin{cases}1 & 0<\theta<\Omega \\
0 & \Omega<\theta<\pi-\Omega \\
1 & \pi-\Omega<\theta<\pi.\end{cases}
\end{equation}
This is for a system of sources where $j_{\text {aligned }}(\theta, \phi)$ indicates the emissivity for a single quasar at the centre of a preferred coordinate system beaming in the $\boldsymbol{\hat z}$ direction, with the constant $J$ defined by $J=L \delta^3(\boldsymbol{x})/\left[4 \pi \left(1-\cos \Omega\right)\right]$, where $L$ is the fixed luminosity per quasar and $\Omega$ is the beam opening half-angle, which may take values in the interval $(0, \pi / 2]$. Note that the QSO luminosities are inferred from the measured fluxes assuming the QSOs shine isotropically, so that the observationally inferred luminosity is $L_\mathrm{obs}=L/(1-\cos\Omega)$.

The $J_{\ell}$ are expressed using the fixed source emissivity by:
\begin{equation}
J_{\ell} \equiv j_{\text {aligned }}^{\ell 0}=J \begin{cases}\sqrt{4 \pi}\left(1-\cos \Omega\right) & \ell=0 \\
\sqrt{\frac{\pi}{2 \ell+1}}\left[1-(-1)^{\ell+1}\right]\left[\mathcal{L}_{\ell-1}-\mathcal{L}_{\ell+1}\right] & \ell>0\end{cases}
\label{eq:Jl}
\end{equation}
where for brevity we have written the Legendre polynomials evaluated at $\cos \Omega$ as $\mathcal{L}_{l-1} \equiv \mathcal{L}_{l-1}\left(\cos \Omega\right)$ and $\mathcal{L}_{l+1} \equiv \mathcal{L}_{l+1}\left(\cos \Omega\right)$. For convenience, we shall write $j_\mathrm{aligned}=Jf(\theta)$ and $J_\ell=Jf_\ell$. More generally, for an arbitrary coordinate system in which the source points in the direction $(\theta = \alpha, \phi =\beta)$, we shall write $j_\mathrm{aligned}=Jf(\alpha,\beta,\theta,\phi)$ and $J_l^m=Jf_l^m(\alpha,\beta)$. We incorporate this analysis in a simple manner into a time dependent treatment by assuming angular dependence is separable from time-dependence in the two point statistic of emisivity. It is important to note that a different approach is taken in the MM19 analysis where luminosity per source is not fixed and treated as a time-dependent field with an associated luminosity density function describing the number of sources per unit volume at a given luminosity. Therefore, averaging over an ensemble of $N$ sources with random orientations will not change the results found in MM19 %\cite{2019MNRAS.482.4777M}
for any two-point statistics containing only one angular dependent field.

However, the two-point statistic for two angular dependent emisivity fields is now suppressed when averaged over the sums of two independent ensembles of source orientation distributions,

\begin{equation}
\left\langle j_N^{\ell m} j_N^{* \ell^{\prime} m^{\prime}}\right\rangle_{\left\{\phi_i, \theta_i, \psi_i\right\}}=\sum_{a=1}^N \sum_{b=1}^N\left\langle j_{(a)}^{\ell m} j_{(b)}^{\ell^{\prime} m^{\prime}}\right\rangle_{\left\{\phi_i, \theta_i, \psi_i\right\}},
\end{equation}
for generalised Euler angles $\theta, \phi, \psi$.
The power spectrum for the source emissivity $\epsilon$ is expressed in terms of the spherical harmonic components of the perturbed emissivity by\footnote{A pair of Latin italic or numerical subscripts on $\delta$ (eg $\delta_{\ell\ell^\prime}$) indicate a Kronecker delta.}

\begin{equation}
\begin{aligned}
P_\epsilon\left(k, t, t^{\prime}\right) &= V_u \left\langle \tilde{\delta}_\epsilon(\boldsymbol{k}, t) 
    \tilde{\delta}_\epsilon^*\left(\boldsymbol{k}, t^{\prime}\right) \right\rangle \\
& = \frac{V_u\Biggl\langle 
    \biggl\langle 
    \bigg[ \sum_{\ell, m} \tilde{\delta}\epsilon_{\ell}^m(\boldsymbol{k}, t) Y_\ell^m(\theta, \phi) \bigg]\bigg[ \sum_{\ell^\prime, m^\prime} \tilde{\delta}\epsilon^{*m^\prime}_{\ell^\prime}(\boldsymbol{k}, t^\prime) 
    Y_{\ell^\prime}^{*m^\prime}(\theta, \phi) \bigg] 
    \biggr\rangle_{} 
    \Biggr\rangle }{\epsilon_{\mathrm{bg}}(t)\epsilon_{\mathrm{bg}}(t^\prime)}\\
& = \frac{V_u}{\epsilon_{\mathrm{bg}}(t)\epsilon_{\mathrm{bg}}(t^\prime)} \frac{1}{4\pi} 
    \left\langle \sum_{\ell, m, \ell^\prime, m^\prime} 
    \tilde{\delta}\epsilon_{\ell}^m(\boldsymbol{k}, t) \tilde{\delta}\epsilon^{*m^\prime}_{\ell^\prime}(\boldsymbol{k}, t^\prime) 
    \delta_{\ell \ell^\prime} \delta_{m m^\prime} 
    \right\rangle \\
& = \frac{V_u}{4\pi} \left\langle \sum_{\ell, m} 
    \tilde{\delta}_{\epsilon}^{\ell m}(\boldsymbol{k}, t) \tilde{\delta}^{* \ell m}_{\epsilon}(\boldsymbol{k}, t^\prime)
    \right\rangle.
\label{eq:Pksh}
\end{aligned}
\end{equation}

Here, the smaller angular brackets denote an averaging over source orientation, i.e. $\langle...\rangle_{\theta,\phi}$. The isotropic, time-dependent result for the power spectrum is:

\begin{equation}
\begin{aligned}
P_\epsilon\left(k, t, t^{\prime}\right) & =V_u\left\langle\tilde{\delta}_\epsilon(\boldsymbol{k}, t) \tilde{\delta}_\epsilon^*\left(\boldsymbol{k}, t^{\prime}\right)\right\rangle \\
& =\frac{1}{n_\mathrm{eff}\left(t, t^{\prime}\right)}+D(t) D\left(t^{\prime}\right) b(t) b\left(t^{\prime}\right) P_{\mathrm{init}}(k),
\end{aligned}
\end{equation}
where for a mixed population of sources, such as QSOs and galaxies, the shot-noise terms add linearly (e.g., for populations \lq$a$' and \lq$b$'),

\begin{equation}
\begin{aligned}
\frac{1}{n_{\text {eff }}\left(t, t^{\prime}\right)}= & \frac{\left[\int_0^{\infty} \mathrm{d} L L^2 \mathfrak{\Xi}_a(L,t,t')\right.  \left.+\int_0^{\infty} \mathrm{d} L L^2 \mathfrak{\Xi}_b(L,t,t')\right]}{\left[\int_0^{\infty} \mathrm{d} L L \Phi(L, t)\right]\left[\int_0^{\infty} \mathrm{d} L L \Phi\left(L, t^{\prime}\right)\right]} ,
\end{aligned}
\end{equation}

where we have introduced kernels,

\begin{equation}
\mathfrak{\Xi}_s(L,t,t')= \int \mathrm{d}t^{\prime\prime} \mathcal{S}_s(t-t^{\prime\prime})\mathcal{S}_s(t^\prime-t^{\prime\prime})\Phi_s\left(L, t''\right)\tau^{-1}_s(L),
\label{eq:memorykernelmain}
\end{equation}
defined with respect to individual source emission history window functions $\mathcal{S}_s(t-t^{\prime\prime})$, assumed to have a compact support characterised by a lifetime $\tau_s$. In the anisotropic case where the two-point statistic includes ensemble averages, after independently summing over random source orientations we obtain

\begin{equation}
\begin{aligned}
 P_\epsilon\left(k, t, t^{\prime}\right)&=\frac{1}{4\pi}{V_u}\sum_{\ell, m}\left\langle\left\langle\tilde{\delta}_\epsilon^{\ell m}(\boldsymbol{k}, t) \tilde{\delta}_\epsilon^{*\ell m}\left(\boldsymbol{k}, t^{\prime}\right)\right\rangle\right\rangle_{\left\{\alpha_i, \beta_i\right\}}\\
& =\frac{1}{4\pi}{V_u}\sum_{\ell=0}^\infty(2\ell+1)\left\langle\tilde{\delta}_\epsilon^{\ell}(\boldsymbol{k}, t) \tilde{\delta}_\epsilon^{*\ell}\left(\boldsymbol{k}, t^{\prime}\right)\right\rangle.
    \label{eq:Pkshl}
\end{aligned}
\end{equation}

We derive the anisotropic shot-noise correlation matrix as, 

\begin{equation}
\begin{aligned}
P_{SN}^{\ell\ell'}\left(t, t^{\prime}\right)&=  \frac{\delta_{\ell \ell'}}{\left[\int_0^{\infty} \mathrm{d} L L \Phi(L, t)\right]\left[\int_0^{\infty} \mathrm{d} L L \Phi\left(L, t^{\prime}\right)\right]}\left\{\int_0^{\infty} \mathrm{d} L L^2 \mathfrak{\Xi}_a(\Omega,L,t,t')\frac{(1-\cos\Omega)}{2\ell+1}\left(\frac{f_\ell(\Omega)}{f_0(\Omega)}\right)^2\right.\\
& +\left.\int_0^{\infty} \mathrm{d} L L^2 \mathfrak{\Xi}_b(L,t,t')\delta_{\ell 0}\right\},
\end{aligned}
\label{eq:neff}
\end{equation}
composing contributions from an anisotropic source population with observed luminosity function $\bar\Phi_a$ and %b corresponding to the
an isotropic population with (observed) luminosity function $\bar\Phi_b$.\footnote{This may be generalised to a distribution of opening angles, possibly luminosity-dependent, by defining $\mathfrak{\Xi}_a(L,\Omega,t,t')$ and integrating over $d\Omega$ as well in Eq.~(\ref{eq:neff}).} In the proceeding calculations we implement the simplest source evolution corresponding to constant emission over a lifetime of length $\tau_s$, for sources at all luminosities, assuming a slowly evolving luminosity function compared with source lifetimes $\tau_{\mathrm{S}}|\dot{\Phi}| \ll \Phi$. In particular, we adopt the following form for the source unequal-time covariance to replace exact integrations of eq. (\ref{eq:memorykernelmain}),

\begin{equation}
\begin{aligned}
\mathfrak{\Xi}_s(L,t,t')& =(1 / 2)\left[\Phi_s(L, t)+\Phi_s\left(L, t^{\prime}\right)\right]  \operatorname{Max}\left[0,\left(1-\frac{\left|t-t^{\prime}\right|}{\tau_{S}}\right)\right].
\label{eq:snapshotcovariancemaintext}
\end{aligned}
\end{equation}
Overall, the emissivity power spectrum reads as,

\begin{equation}
 \frac{V_u}{4\pi}\left\langle\tilde{\delta}_\epsilon^{\ell}(\boldsymbol{k}, t) \tilde{\delta}_\epsilon^{*\ell}\left(\boldsymbol{k}, t^{\prime}\right)\right\rangle= \frac{1}{n_\mathrm{eff}\left(t, t^{\prime}\right)}  +\frac{1}{\epsilon_{\mathrm{bg}}(t) \epsilon_{\mathrm{bg}}\left(t^{\prime}\right)} \sum_{i, j \in \mathrm{q}, \mathrm{g}} \epsilon_{\mathrm{bg}}^{(i)}(t) \epsilon_{\mathrm{bg}}^{(j)}\left(t^{\prime}\right) P_{i j}^{\circledast}\left(k, t, t^{\prime}\right)
\label{eq:Pepsl}
\end{equation}
where, $P_{i j}^{\circledast}\left(k, t, t^{\prime}\right)=D(t) D\left(t^{\prime}\right) b_i(t) b_j\left(t^{\prime}\right) P_{\text {init }}(k)\delta_{\ell 0},$ and $\epsilon_{\mathrm{bg}}=\epsilon_{\mathrm{bg}}^{(\mathrm{q})}+\epsilon_{\mathrm{bg}}^{(\mathrm{g})}$. Physically, this description captures the unequal-time structure of the emissivity correlations as well as the angular structure of the emitted radiation field. Some physical intuition is communicated by the schematic in Figure \ref{fig: Memory Schematic}, which illustrates the finite light cones characterising the decoherence width  of the shot-noise, as set by the characteristic emission lifetimes of the sources.

\subsection{Integration scheme}
\label{subsec:sbh}

%We focus on evolving the driven response of the radiation field against source fluctuations and feedback.
We derive a scheme for including source variability and directionality simultaneously.
The linear solution will possess a decaying mode coupled to any non-vanishing initial condition, and we check the timescale over which this decays. We find that ten effective e-foldings of the propagator, corresponding to $\Delta z \gtrsim 2.5$, is sufficient to damp any initial condition to a negligible contribution, effectively erasing latent inhomogeneities from the reionisation epoch for observation epochs of $z<3.5$. We cannot adopt standard time marching numerical integrators to evolve the linear system for $\delta_f$, because we cannot generally additively incorporate the shot-noise component of our source fluctuation model as a linear component of $\delta_s(t)$. This is because the shot-noise term appears quadratically in the Poisson-averaged unequal-time expectation $\langle \delta_{\epsilon}(t) \delta_{\epsilon}^\dagger(t') \rangle$. The finite source lifetimes induce partially coherent unequal-time covariance in the effective source count $\bar{n}^{\circledast}(t, t^{\prime})$ through emission-overlap windows, which do not generally permit a rank-1 factorisation:

\begin{equation}
P_\epsilon(k, t, t')
\supset \frac{1}{\bar{n}^{\circledast}(t, t')}
\neq \Gamma^{\circledast}(t)\,\Gamma^{\circledast\dagger}(t').
\end{equation}

Therefore, we aim to build an invertible propagator which we may apply to map the source covariance matrix to the evolved field covariance. The formal solution for the spherical harmonic projection of a comoving Fourier mode $\mathbf{k}$ of the radiation field satisfies:

\begin{equation}
\begin{split}
\tilde{\delta}_f^{\ell m}(\boldsymbol{k}, \bar{t})&=\int_{\bar{t}_i}^{\bar{t}} \mathrm{~d} \bar{t}^{\prime} G\left(\bar{t}, \bar{t}^{\prime}\right) \Bigg\{\sum_{\ell^{\prime}} \Theta_{m \ell \ell^{\prime}}(\boldsymbol{k}, \bar t^\prime) \tilde\delta_f^{\ell^{\prime} m}(\boldsymbol{k}, \bar t^\prime)\\
&\left.+b_{\chi, \Gamma}\left(\bar{t}^{\prime}\right) \chi\left(\bar{t}^{\prime}\right)\left[\tilde{\delta}_{\mathrm{S}}^{\ell m}(\boldsymbol{k}, \bar t^\prime)-\delta_{0 \ell} \delta_{0 m}\tilde{\delta}_{\Gamma}^{00}(\boldsymbol{k}, \bar t^\prime)\right]\Bigg\}\right.,
\end{split}
\end{equation}
where we have used the Greens function

\begin{equation}
G\left(\bar{t}, \bar{t}^{\prime}\right)=\exp \left\{-\int_{\bar{t}^{\prime}}^{\bar{t}} \mathrm{~d} \bar{t}^{\prime \prime}\Big[ \phi\left(\bar{t}^{\prime \prime}\right)\left[\chi\left(\bar{t}^{\prime \prime}\right)+\zeta\left(\bar{t}^{\prime \prime}\right)\right]\Big]\right\}.
\label{eqn: Greens Function G}
\end{equation}

By segregating radiation density fluctuations $\tilde{\delta}_f^{\ell m}(\boldsymbol{k}, \bar{t})$ and source emissivity fluctuations, the expression may be recast as

\begin{equation}
\begin{aligned}
 \tilde{\delta}_f^{\ell m}(\boldsymbol{k}, \bar{t})&-\int_{\bar{t}_i}^{\bar{t}} \mathrm{~d} \bar{t}^{\prime} G\left(\bar{t}, \bar{t}^{\prime}\right) \left[\sum_{\ell^{\prime}} \Theta_{m \ell \ell^{\prime}}(\boldsymbol{k}, \bar t^\prime) \delta_f^{\ell^{\prime} m}(\boldsymbol{k}, \bar t^\prime)\right]\\
& =\int_{\bar{t}_i}^{\bar{t}} \mathrm{~d} \bar{t}^{\prime} G\left(\bar{t}, \bar{t}^{\prime}\right) \Bigg\{b_{\chi, \Gamma}\left(\bar{t}^{\prime}\right) \chi\left(\bar{t}^{\prime}\right)\left[\tilde{\delta}_{\mathrm{S}}^{\ell m}(\boldsymbol{k}, \bar t^\prime)-\delta_{0 \ell} \delta_{0 m}\tilde{\delta}_{\Gamma}^{00}(\boldsymbol{k}, \bar t^\prime)\right]\Bigg\}.
\end{aligned}
\end{equation}

The hierarchy of coupled ODEs above may be discretised and cast into an invertible algebraic system. By subdividing the time into intervals $\mathrm{d} \bar{t}_j$ (not necessarily equal), the perturbation in the radiation fields may be expressed at time $\bar{t}_i$ as $\tilde{\delta}_{f}^{\ell m}\left(\bar{t}_i\right)=\tilde{\delta}_{f, i}^{\ell m}$. Therefore,

\begin{equation}
\begin{aligned}
\tilde{\delta}_{f,i}^{\ell m}
 &- \sum_j \mathrm{d}\bar{t}_j\, w_j
   \exp\!\left(-\int_{\bar{t}_j}^{\bar{t}_i} \mathrm{d}\bar{t}'\, \phi(\bar{t}') \left[\chi(\bar{t}')+\zeta(\bar{t}')\right]\right)\\
   &\times\biggl[\sum_{\ell'} \Theta_{m\ell\ell' j}(\boldsymbol{k})\, \delta_{f,j}^{\ell' m}(\boldsymbol{k})
 - \delta_{0\ell}\delta_{0m} \left(b_{\chi,\Gamma}\right)_j \chi_j\, \tilde{\delta}_{\Gamma,j}^{00}(\boldsymbol{k})\biggr] \\
&= \sum_j \mathrm{d}\bar{t}_j\, w_j \left(b_{\chi,\Gamma}\right)_j \chi_j\, \tilde{\delta}_{\mathrm{S},j}^{\ell m}(\boldsymbol{k})  \exp\!\left(-\int_{\bar{t}_j}^{\bar{t}_i} \mathrm{d}\bar{t}'\, \phi(\bar{t}') \left[\chi(\bar{t}')+\zeta(\bar{t}')\right]\right).
\end{aligned}
\label{eq:dlmi}
\end{equation}
where arbitrary integration weights $w_j$ may be implemented. Every operator in Eq.~(\ref{eq:dlmi}) factorises as harmonic~$\otimes$~temporal. The factor common to both source and field terms is the discrete propagator
\begin{equation}
\mathbf{g}_{ij}=\mathrm{d}\bar{t}_j\, w_j\,
\exp\left(-\int_{\bar{t}_j}^{\bar{t}_i}\mathrm{d}\bar{t}'\,\phi(\bar{t}')\left[\chi(\bar{t}')+\zeta(\bar{t}')\right]\right),
\qquad \bar t_j \le \bar t_i.
\label{eq:gmat}
\end{equation}

For the perturbations in $\Gamma$, we require only the $m=0$ components, and so $m$ is hereon suppressed in the notation and we replace $\tilde\delta_\Gamma^{00}$ by $\tilde\delta_f^{00}$ (Eq.~[\ref{eq:dGam}]). We also arrange $\tilde\delta_{f, i}^\ell$ and $\tilde\delta_{S, i}^\ell$ as vectors $\bm{\tilde\delta}_f$ and $\bm{\tilde\delta}_S$, respectively, grouping the $i$ values into blocks for each value of $\ell$. We can then define matrices $\hat{\bm{\mathcal{T}}}$ and $\hat{\bm{\mathcal{Q}}}$ to represent the left action operators in Eq.~(\ref{eq:dlmi}). For numerical calculations we must truncate the hierarchy to a finite and invertible algebraic system with $n_l$ harmonics and $n_t$ integration time-steps. Then Eq.~(\ref{eq:dlmi}) may be expressed as

$$
\hat{\bm{\mathcal{T}}}\bm{\tilde{\delta}}_f=\hat{\bm{\mathcal{Q}}}\bm{\tilde{\delta}}_{\mathrm{S}},
$$
where $\hat{\bm{\mathcal{Q}}}$ is in block diagonal form with blocks for each $\ell$ of the form $\hat{\bm{\mathcal{Q}}}=\bm{1}_{n_l}\otimes\left(\mathbf{g}\,\mathrm{diag}\!\left[b_{\chi,\Gamma}\chi\right]\right),$ and $\hat{\bm{\mathcal{T}}}$ is defined as,

$$
{\hat{\bm{\mathcal{T}}}=\bm{1}-\hat{\bm{\mathcal{N}}}\hat{\bm{\mathcal{\vartheta}}}+\hat{\bm{\mathcal{Q}}}[\bm{1}_{n_t} \oplus \bm{0}
],} 
$$
with $\bm{\mathcal{N}}$ representing a block diagonal matrix with blocks $\hat{\bm{\mathcal{N}}}=\bm{1}_{n_l}\otimes\mathbf{g}.$

The streaming ladder $\hat{\bm{\mathcal{\vartheta}}}$, with $m=0$, is built from appropriately scaled off-diagonal blocks representing the evolving wavenumber term, $\frac{i\kappa}{a}$,

$$
\hat{\bm{\mathcal{\vartheta}}} =  \left( \begin{array}{ccccc}
 & \sqrt{\frac{1}{3}} \hat{\bm{\gamma}} &     \\
\sqrt{\frac{1}{3}} \hat{\bm{\gamma}} &  &  \ddots   \\
 &   \ddots&   & \sqrt{\frac{(n_l-1)^2}{4 (n_l-1)^2-1}} \hat{\bm{\gamma}} \\
 & & \sqrt{\frac{(n_l-1)^2}{4(n_l-1)^2-1}}\hat{\bm{\gamma}}& 
\end{array} \right),
$$

\noindent where $\hat{\bm{\gamma}}$ is a diagonal matrix with components $\gamma_{jj}=i\kappa_j/a_j.$

Then the correlation matrices are related by the congruence,
$$
\hat{\bm{\mathcal{T}}}\left\langle\bm{\tilde\delta}_f\bm{\tilde\delta}_f^\dagger\right\rangle\hat{\bm{\mathcal{T}}}^\dagger = \hat{\bm{\mathcal{Q}}}\left\langle\bm{\tilde\delta}_S\bm{\tilde\delta}_S^\dagger\right\rangle\hat{\bm{\mathcal{Q}}}^\dagger,
$$
where the matrix $\left\langle\bm{\tilde\delta}_S\bm{\tilde\delta}_S^\dagger\right\rangle$ is built according to Eq.~(\ref{eq:dS}). Implementing the relevant bias factors%presented in  Table(\ref{tab:bias_factors}), we  Table~\ref{tab:b1_beta_nu}
, we may then generally solve for the Fourier and harmonic space unequal-time covariance of the fluctuations in the radiation field,

$$
\left\langle\bm{\tilde\delta}_f\bm{\tilde\delta}_f^\dagger\right\rangle = \hat{\bm{\mathcal{T}}}^{-1}\hat{\bm{\mathcal{Q}}}\left\langle\bm{\tilde\delta}_S\bm{\tilde\delta}_S^\dagger\right\rangle\hat{\bm{\mathcal{Q}}}^\dagger\left(\hat{\bm{\mathcal{T}}}^\dagger\right)^{-1},
$$
noting that from Eq.~(\ref{eq:dGam}), we may identify the photoionisation power spectrum with the monopole entry at the final epoch $t_{n_t}$:

\begin{equation}
V_u\left\langle\delta_\Gamma(\bar t_{n_t})\delta_\Gamma^\dagger(\bar t_{n_t})\right\rangle = \frac{V_u}{4\pi}\left[\hat{\bm{\mathcal{T}}}^{-1}\hat{\bm{\mathcal{Q}}}\left\langle\bm{\tilde\delta}_S\bm{\tilde\delta}_S^\dagger\right\rangle\hat{\bm{\mathcal{Q}}}^\dagger\left(\hat{\bm{\mathcal{T}}}^\dagger\right)^{-1}\right]_{n_t,n_t}.
\label{eq:PhotoionisationSolution}
\end{equation}

As we only require the monopole for estimating our observable of interest, for subsequent calculations we avoid performing the full inversion. Instead, we solve the subsystem required to retrieve the monopole, reducing the computational cost from a $\mathcal{O}\!\left((n_l n_t)^3\right)$ to $\mathcal{O}\!\left(n_l n_t^3\right)$ scaling. We initialise our integrations at $z_i=7$, which provides $18$ e-foldings of the propagator before our earliest observation epoch at $z=3.2$. Unless otherwise stated, we truncate our hierarchies at $n_l=250$ harmonics on a uniform in cosmic time grid with intervals of 10~Myr. We have verified that our calculations are converged with respect to $n_l$, $\Delta t$ and $z_i$.

\section{Asymptotics and limiting regimes}
We now characterise the linear response under different limiting regimes to develop intuition. 

\subsection{Quasi-static transport for isotropic sources}

We expect our angular hierarchy to converge to the isotropic result derived in MM19 and we will sketch out how this proceeds. The general isotropic, steady state limit may be framed by the following,

\begin{equation}
\hat{\bm{\mathcal{\psi}}}\bm{\tilde{\delta}}^{\odot}_f(k)=b_{\chi,\Gamma}\chi\bm{\tilde{\delta}}_{\mathrm{S}}(k),
\label{eq:psidelta}
\end{equation}
where $\odot$ specifies the isotropic model and $\hat{\bm{\mathcal{\psi}}}$  represents the symmetric, tri-diagonal matrix:

\begin{equation}
 \left(\begin{array}{cccc}
b_{\chi, \Gamma} \chi+\phi(\chi+\zeta) & -\frac{i\kappa}{a}\sqrt{\frac{1}{3}} & & \\
-\frac{i\kappa}{a}\sqrt{\frac{1}{3}} & \mathbf{\phi(\chi+\zeta)} & -\frac{i\kappa}{a}\sqrt{\frac{4}{15}} & \\
& -\frac{i\kappa}{a}\sqrt{\frac{4}{15}} & \ddots & \ddots  \\
& & \ddots & -\frac{i\kappa}{a}\sqrt{\frac{(j-1)^2}{4 (j-1)^2-1}} \\
& & -\frac{i\kappa}{a}\sqrt{\frac{(j-1)^2}{4 (j-1)^2-1}} & \mathbf{\phi(\chi+\zeta)}
\end{array}\right)
\label{eq:psi}
\end{equation}

In the isotropic limit we  need only the first $(i,j)=(1,1)$ element of the inverse to capture the solution of the zeroth order spherical harmonic. We may use the recurrence relations \cite[as presented in a review by][]{Meurant} to define the diagonal entries:

\begin{equation}
\begin{aligned}
& \left(\hat{\bm{\mathcal{\psi}}}^{-1}\right)_{i i}=\frac{\omega_{i+1} \cdots \omega_n}{\Theta_i \cdots \Theta_n}, \quad\Theta_i\left\{\begin{array}{l}
\omega_n=\alpha_n, \omega_i=\alpha_i-\frac{\beta_i^2}{\omega_{i+1}},   \\
\Theta_1=\alpha_1, \Theta_i=\alpha_i-\frac{\beta_{i-1}^2}{\Theta_{i-1}},  
\end{array}\right.
\end{aligned}
\end{equation}
where the empty product is equal to unity so that $\left(\hat{\bm{\mathcal{\psi}}}^{-1}\right)_{11}=\omega_1^{-1}$. These are derived from the diagonal elements $\alpha_i$ and the symmetric off-diagonal pairs $\beta_i$ of $\hat{\bm{\psi}}$,

\begin{equation}
\alpha_{i} =\phi(\chi+\zeta)+\delta_{i,1}b_{\chi,\Gamma}\chi; \qquad \beta_{p} = -\frac{i\kappa}{a}\sqrt{\frac{p^2}{4 p^2-1}}.
\end{equation}
This captures the continued fraction representation of the arctangent under feedback, 

\begin{equation}
\left(\hat{\psi}^{-1}\right)_{11}=\frac{1}{\alpha_1-\frac{\beta_1^2}{\alpha_2-\frac{\beta_2^2}{\alpha_3-\ldots}}} = \left\{\frac{\kappa}{a}\left[\operatorname{arctan}\left(\frac{\kappa}{a \phi(\chi+\zeta)}\right)\right]^{-1}+b_{\chi, \Gamma} \chi\right\}^{-1}
\end{equation}

Therefore, in the limit $n\rightarrow\infty$ the hierarchy converges to the expected form derived in MM19, %\cite{2019MNRAS.482.4777M},

\begin{equation}
\begin{aligned}
\tilde{\delta}^{\odot}_{\Gamma, \mathrm{SS}}(\boldsymbol{k}, t) =\frac{\phi(\chi+\zeta) \tilde{\delta}_j-b_{\chi, \delta} \chi \tilde{\delta}}{\frac{\kappa}{a}\left[\operatorname{atan}\left(\frac{\kappa}{a \phi(\chi+\zeta)}\right)\right]^{-1}+b_{\chi, \Gamma} \chi}.
\label{eq:SSIsotropic}
\end{aligned}
\end{equation}

\subsection{Quasi-static transport for anisotropic sources}

Similarly, we can extend this algebraic approach to formulate solutions in the steady-state anisotropic limit, denoted with $\circledast$; details are further discussed in Appendix \ref{appendix: SS anisotropic Asymptotic}. In this case we must consider the contributions of harmonic projections at all orders from the source distribution to calculate the evolved monopole:

\begin{equation}
\tilde{\delta}^{\circledast}_{\Gamma, SS}=\sum_{\ell=0}^{\infty}\left(\hat{\psi}^{-1}\right)_{1, \ell+1} \tilde{\delta}_s^{\ell}
\end{equation}
We only require elements of the first row of the inverse to recover all the relevant projections contributing to the monopole,

\begin{equation}
\left(\hat{\psi}^{-1}\right)_{1, j}=(-1)^{j-1}\frac{\beta_{1} \cdots \beta_{j-1}}{\omega_{1} \cdots \omega_j}  \quad \quad \forall j>1.
\end{equation}

We study the large scale behavior of the system; details are provided in Appendix \ref{appendix: SS anisotropic Asymptotic}. For long wavelength modes, we find that the ionization fluctuations are attenuation-dominated, scale-independent and the anisotropic source contribution is linearly dependent on the covering fraction of source beaming up to second order in $\kappa$. Higher-order streaming corrections in this limit may be computed as an expansion in $\kappa$. The ionisation rate power up to errors fourth order in $\kappa$ for our fiducial source model, with diagonal angular spectrum $V_u{\left\langle\tilde\delta_{s} \tilde\delta_{s}^{\dagger}\right\rangle^{\circledast}}_{SS}^{\ell\ell} =C_{\ell}$, reads as,

\begin{equation}
V_u\left\langle\delta_{\Gamma} \delta_{\Gamma}^{\dagger}\right\rangle^{\circledast}_{SS} =\frac{(b_{\chi,\Gamma}\chi)^2C_0}{4 \pi \alpha_1^2}\left(1-\frac{2 \kappa^2}{3 a^2 \alpha_1 \alpha_2}\right)+O\left(\kappa^4\right),
\end{equation}

On the other hand, on small scales ($\kappa\gg1$) all source multipoles contribute to the photoionisation rate at leading order, $\kappa^{-1}$ in amplitude and $\kappa^{-2}$ in power, with comparable weights. The small-scale power therefore preserves a non-trivial dependence on the beaming functions $f_\ell(\Omega)$ at all orders, in contrast to the large-scale limit, where only the monopole survives.

\subsection{Dynamical transport for isotropic sources}

We also record here that in the time-dependent, isotropic limit, the following approximation for short-lived sources, expressed as a Lorentzian interpolation between asymptotic solutions was derived in MM19,

\begin{equation}
V_u\left\langle\tilde{\delta}_{\Gamma} \tilde{\delta}_{\Gamma}^{\dagger}\right\rangle_{\text {SN}} \simeq \frac{1}{A} \frac{[\phi(\chi+\zeta)]^2}{1+\left[\kappa / \kappa_*^{S N}(\kappa)\right]^2} \frac{1}{n_{\text {eff }}},
\end{equation}
where we note the constant $A$ contains a contribution inversely proportional to $H \tau_{\mathrm{S}},$ the lifetime of the source expressed as a fraction of the approximate age of the Universe,

\begin{equation}
\begin{aligned}
A= & \frac{2}{H \tau_{\mathrm{S}}}\left[\left(\phi+b_{\chi, \Gamma}\right) \chi+\phi \zeta-\frac{3}{4}-\frac{1}{2} \alpha_n\right] \\
& -\left\{\frac{4}{\pi^2}\left[\phi(\chi+\zeta)-1 / 2\right]+b_{\chi, \Gamma} \chi\right\}^2.
\end{aligned}
\end{equation}
Here, $\alpha_n$ parametrises the evolution of the effective comoving source density, $n_{eff} \propto (1+z)^{-\alpha_n}$ (MM19 takes $\alpha_n = 2$). The approximation is valid only when $A>0$, and is best for $A\gg1$. The asymptotic shot noise wave number normalization is $\kappa_*^{\mathrm{SN}}(\kappa)=2 \pi[c / H(z)] /\left[(1+z) \lambda_*^{\mathrm{SN}}(\kappa)\right]$ with wavelength normalisation,

\begin{equation}
\begin{aligned}
\lambda_*^{S N}= & 4 \frac{c}{H} A^{-1 / 2}\left\{1+\frac{\pi}{2}\left[\frac{4}{\pi^2}(\phi(\chi+\zeta)-1 / 2)+b_{\chi, \Gamma} \chi\right] \frac{a}{\kappa(a)}\right\}.
\end{aligned}
\end{equation}

\subsection{Dynamical transport for anisotropic sources}

We examine the asymptotic behavior of the fully time-dependent, anisotropic model by introducing convolutions with linear kernels that facilitate the evolving source fluctuation signal. This is done by separating and perturbatively treating the scale-independent and varying components of the system, as described in Appendix \ref{appendix: Dynamical Anistropic}. In the large-scale limit we find that,

\begin{equation}
    \delta_{\Gamma}(\kappa\ll1)=\sum_{n=0}^{\infty}\left(\bm{\hat{\mathcal{G}}}\circ  \hat{\bm{\mathcal{\vartheta}}}\right)^{\circ n} \bm{\hat{\mathcal{G}}} \circ \delta_{S},
\end{equation}
where we denote compositions of Volterra convolutions ($\circ$) such that, $$[G_1 \circ G_2](t, \tau):=\int_\tau^t G_1(t, \lambda) G_2(\lambda, \tau) \mathrm{d} \lambda$$ $$G \circ x(t):=G \circ x(t, 0):=\int_0^t G(t, \tau) x(\tau) \mathrm{d} \tau,$$
and we define a composite Green's kernel,

\begin{equation}
\bm{\hat{\mathcal{G}}}=\operatorname{\bm{Diag}}\left(G_0\left(t, t^{\prime}\right), G\left(t, t^{\prime}\right), \ldots, G\left(t, t^{\prime}\right)\right),
\end{equation}
using the original Green's function (eq. \ref{eqn: Greens Function G}) and additional piece,

\begin{equation}
G_0=\exp \left\{-\int_{\bar{t}^{\prime}}^{\bar{t}} \mathrm{~d} \bar{t}^{\prime \prime}\Big[b_{\chi, \Gamma}\left(\bar{t}^{\prime\prime}\right) \chi\left(\bar{t}^{\prime \prime}\right)+ \phi\left(\bar{t}^{\prime \prime}\right)\left[\chi\left(\bar{t}^{\prime \prime}\right)+\zeta\left(\bar{t}^{\prime \prime}\right)\right]\Big]\right\}.
\end{equation}
At leading order in $\kappa$, we confirm that in the time-dependent treatment the time-varying anisotropic sources also experience scale-independent transport on large scales,

\begin{equation}
V_u\left\langle\delta_{\Gamma}(t) \delta_{\Gamma}^{\dagger}(t')\right\rangle(\kappa\ll1)=G_0\circ b_{\chi,\Gamma}\chi(t) C_{0}(t,t') b_{\chi,\Gamma}\chi(t') \circ G_0/4\pi +\bm{\mathcal{O}}(\kappa^2).
\end{equation}

\section{Ly$\alpha$ flux signature}

We now introduce our estimates for the ionising background fluctuations to the redshift-space Ly$\alpha$ flux power spectrum. We adopt the prescription of \cite{2014MNRAS.442..187G}. Here the fluctuations in the measured Ly$\alpha$ flux $f_\alpha$ in a bright background QSO or galaxy are characterized as

\begin{equation}
\delta_\alpha=f_\alpha / \bar{f}_\alpha-1,
\end{equation}
where $\hat{f}_\alpha$ is the mean Ly$\alpha$ flux across the spectrum. The measured flux depends on the gas density, temperature and velocity, and on the photoionization rate. For a wide range of densities, the temperature is correlated with the density. Similarly, the velocity field is correlated with the density field through mass continuity. Consequently, $\delta_\alpha$ dependencies are approximately confined to gas density perturbations $\delta$ and ionization rate perturbations $\delta_{\mathrm{\Gamma}}$. The density dependence of the velocity may be quantified in terms of the peculiar velocity gradient $\theta=n_i n_j\left(\partial v_i / \partial x_j\right)$, where $v$ is the peculiar velocity at comoving position $\boldsymbol{x}$ and $\boldsymbol{n}$ is a unit vector specifying direction. The dependence of $\theta$ on the density may then be estimated using the linear theory for the Fourier modes of wavevector k, $\tilde{\theta}=f\left(\Omega_m\right) \mu_k^2 \tilde{\delta}$ \cite{1987MNRAS.227....1K}, where $\mu_k \equiv \boldsymbol{n} \cdot \boldsymbol{k} / \boldsymbol{k}$ and $f\left(\Omega_{\mathrm{m}}\right)$ is a peculiar velocity growth factor. Allowing for bias factors

\begin{equation}
b_\delta=\partial \tilde{\delta}_\alpha / \partial \tilde{\delta}_{,} \quad b_\theta=\partial \tilde{\delta}_\alpha / \partial \tilde{\theta} \quad \text { and } \quad b_{\Gamma}=\partial \tilde{\delta}_\alpha / \partial \tilde{\delta}_{\Gamma},
\end{equation}
this framework allows us to compute the full redshift-space Ly$\alpha$ flux power spectrum in a comoving volume, 

\begin{equation}
\begin{aligned}
 %P_\alpha\left(k, \mu_k, z\right) &\equiv V_u\left\langle\tilde{\delta}_{\alpha} \tilde{\delta}_\alpha^{\dagger}\right\rangle \\
P_\alpha\left(k, \mu_k, z\right) =b_{\delta}^2 P_{\mathrm{L}}(k, z)&+V_u b_\theta^2\left\langle\tilde{\theta} \tilde{\theta}^{\dagger}\right\rangle+V_u b_{\Gamma}^2\left\langle\tilde{\delta}_{\Gamma}\tilde \delta_{\Gamma}^{\dagger}\right\rangle \\
& +V_u b_{\delta} b_\theta\left\langle\bar{\delta} \tilde{\theta}^{\dagger}\right\rangle+V_u b_{\delta} b_\theta\left\langle\bar{\theta} \delta^{\dagger}\right\rangle \\
& +V_u b_{\delta} b_{\Gamma}\left\langle\tilde{\delta} \tilde{\delta}_{\Gamma}^{\dagger}\right\rangle+V_u b_\delta b_{\Gamma}\left\langle\tilde{\delta}_{\Gamma} \delta^{\dagger}\right\rangle \\
& +V_u b_\theta b_{\Gamma}\left\langle\tilde{\theta}\tilde{\delta}_{\Gamma}^{\dagger}\right\rangle+V_u b_\theta b_{\Gamma}\left\langle\tilde{\delta}_{\Gamma} \tilde{\theta}^{\dagger}\right\rangle ,
\end{aligned}
\end{equation}
explicitly separating the photoionisation and \HI\ density-tracing fluctuations as,

\begin{equation}
\begin{aligned}
 P_\alpha\left(k, \mu_k, z\right) & =b_\delta^2\left(1+\beta_v \mu_k^2\right)^2 P_{\mathrm{L}}(k, z)+V_u b_{\Gamma}^2\left\langle\delta_{\Gamma} \delta_{\Gamma}^{\dagger}\right\rangle \\
& +V_u b_{\delta} b_{\Gamma}\left(1+\beta_v \mu_k^2\right)\left\langle\tilde{\delta} \tilde{\delta}_{\Gamma}^{\dagger}+\tilde{\delta}_{\Gamma} \tilde{\delta}^{\dagger}\right\rangle.
\end{aligned}
\label{eq:Palpha}
\end{equation}

We then identify the \cite{2014MNRAS.442..187G} peculiar velocity growth factor, $\beta_\nu$, with the corresponding parameters fixing the linear kernel in the effective field theory formulation of \cite{ivanov2024dontmissforesttrees},
$$P_{\alpha,\text {Tree }}(k, \mu_k, z)=\left(b_{\delta}-b_\eta f \mu^2\right)^2 P_{\text {L }}(k,z).$$
So $\beta_{\nu} \equiv -\frac{b_{\eta}}{b_{\delta}}\frac{d (\ln D_{+}) } {d (\ln a)}$ for linear matter growth factor $D_+$, with values at redshifts of 2.8 and 3.2 matching the Sherwood relic simulation EFT best-fit model in \cite{ivanov2024dontmissforesttrees}.
For the parameter values at $z=2.3$ we use the same values adopted in MM19 from \cite{2014MNRAS.442..187G}. The photoionization power, $\left\langle\delta_{\Gamma} \delta_{\Gamma}^{\dagger}\right\rangle$, is computed according to equation (\ref{eq:PhotoionisationSolution}), while the cross-power terms, $\left\langle\tilde{\delta} \tilde{\delta}_{\Gamma}^{\dagger}+\tilde{\delta}_{\Gamma} \tilde{\delta}^{\dagger}\right\rangle$, do not contain a shot-noise component and so may be computed by evolving $\tilde\delta_f$ using a standard time-marching integration. Following \cite{2014MNRAS.442..187G}, and consistent with the baseline parameters in \cite{ivanov2024dontmissforesttrees}, we implement growth factor and biases specified in Tables~\ref{tab:b1_beta_nu} and \ref{tab:bGamma_fit}.
%We must note that these values are most applicable around $z\simeq2$ and it would be instructive for further work to explore more appropriate high-redshift specifications.

\begin{table}
    \centering
    \begin{tabular}{|c|c|c|c|c|}
        \hline
        % More conventional to list z first
        $z$ & $b_{\delta}$ & $b_\eta$ & $\beta_{\nu}$& Source\\
        \hline
        2.3 & -0.17 & - & 1 & \cite{2014MNRAS.442..187G}\\
        2.8 & -0.2168 & 0.324 & 1.46 & \cite{ivanov2024dontmissforesttrees}\\
        3.2 & -0.3049  & 0.2037    & 0.66& \cite{ivanov2024dontmissforesttrees}\\
        \hline
    \end{tabular}
    \caption{Values of used Ly$\alpha$ flux redshift-space distortion linear bias parameters.} 
    \label{tab:b1_beta_nu}
\end{table}

We decompose the angular dependence introduced by redshift-space distortions on the Ly$\alpha$ ﬂux power spectrum into its Legendre components,

\begin{equation}
P_{\alpha}^{(l)}(k, z)=\frac{2 l+1}{2} \int_{-1}^1 \mathrm{~d} \mu_k P_\alpha\left(k, \mu_k, z\right) \mathcal{L}_l\left(\mu_k\right),
\end{equation}
\cite{1998ASSL..231..185H, 2013JCAP...03..024K}. We note that only projections onto even parity $\mu_k$ Legendre polynomials will survive the integration and further that in the linear density, flat-sky approximation only the $l=0,2,4$ components are non-vanishing. The monopole and quadrupole components may be expressed as,

\begin{equation}
\begin{aligned}
P_{\alpha}^{(0)}(k, z)  &= b_\delta^2\left(1+\frac{2\beta_\nu}{3}+\frac{\beta_\nu^2}{5}\right) P_L(k, z) + V_u b_{\Gamma}^2\left\langle\delta_{\Gamma} \delta_{\Gamma}^{\dagger}\right\rangle \\
&+V_u b_\delta b_{\Gamma}\left(1+\frac{ \beta_\nu}{3}\right)\left\langle\delta \delta_{\Gamma}^{\dagger}+\delta_{\Gamma} \delta^{\dagger}\right\rangle,
\end{aligned}
\end{equation}

\begin{equation}
\begin{aligned}
P_{\alpha}^{(2)}(k, z) =b_{\delta}^2\left(\frac{4}{3} \beta_\nu+\frac{4}{7} \beta_\nu^2\right) P_L(k, z) +\frac{2 V_u}{3} b_{\delta} b_{\Gamma} \beta_\nu\left\langle\delta \delta_{\Gamma}^{\dagger}+\delta_{\Gamma} \delta^{\dagger}\right\rangle,
\end{aligned}
\end{equation}
noting that the quadrupole does not depend on the photoionisation rate variance  and that the hexadecapole and higher moments are additionally insensitive to ionisation cross-correlations. We then estimate the Legendre components of the correlation function,

\begin{equation}
\xi_l(r, z)=\frac{\mathrm{i}^l}{2 \pi^2} \int_0^{\infty} \mathrm{d} k k^2 j_l(k r) P_{\alpha}^{(l)}(k, z),
\end{equation}
with $j_l(k r)$ representing the order $l$ spherical Bessel function. Having computed the Legendre basis, we
%approximately
construct the full, angular-dependent correlation function from

\begin{equation}
\xi(r, \mu, z)=\sum_{l=\{0,2,4\}} \mathcal{L}_l(\mu) \xi_l(r, z), \quad \text{where} \quad \mu=\hat{\boldsymbol{n}} \cdot \boldsymbol{r} / \boldsymbol{r}.
\end{equation}

\section{Estimating the influence of UVB fluctuations}
\label{sec:uvbimpact}

\subsection{UVB source model}
\label{subsec:uvbmodel}

We offer estimates for the effects of the UVB fluctuations for the following UVB source model. For the galaxies we adopt the Schechter luminosity function for Lyman Break Galaxies (LBGs) of \cite{Bouwens_2021}, while for the QSO contribution we use the Model 1 luminosity function from \cite{Kulkarni_2019}. We allow for galaxies with absolute AB magnitudes at 1600A (restframe) between $-25<M_\mathrm{AB}^{1600}<-15.9$ and QSOs with absolute AB magnitudes at 1450A (restframe) between $-30<M_\mathrm{AB}^{1450}<-21$, unless stated otherwise. We adjust the escape fraction of \HI-ionizing radiation from the LBGs to recover the \HI-photoionization rates of \cite{2019MNRAS.485...47P}, allowing for the Lyman photon mean-free-path estimate of \cite{2014MNRAS.445.1745W}.

\subsection{UVB spatial correlation signatures}
\label{subsec:uvbfluc}

The anisotropic emission and compact emission history of the sources act in concert to partially decohere the contribution of Poissonian spatial clustering in the source emissivity, suppressing large-scale UVB clustering. The main influence of beaming is to renormalize the inferred shot-noise by the covering fraction of the beamed emission, alongside a small redistribution of power into finer angular structure in the emissivity power spectrum. The finite lifetime on the other hand introduces a decoherence width in the unequal-time emisivity covariance, which suppresses long wavelength fluctuations in the UVB. 
%suppression that either aspect were previously predicted to present individually.
At redshift $z=2.3$, models without the contribution of UVB fluctuations already fit the data well \cite{Bautista_2017, 2025PhRvD.112h3514AarXiv250314739D}, suggesting that our framework supplies an approach to constraining UVB source parameters by examining contours which sufficiently subdue large-scale power to observationally accepted boundaries. However, at higher redshift as the rarity of QSO sources increases and dominates the fluctuation budget while the broadband amplitude of Ly$\alpha$ flux power spectrum weakens, the contribution of UVB fluctuations becomes more pronounced. This suggests that future higher-redshift surveys may be more sensitive to the UVB clustering contribution to the Ly$\alpha$ flux power spectrum and offer tighter constraints on the nature of the photoionizing sources.

\begin{figure*}
    \centering
    \includegraphics[width=1\linewidth]{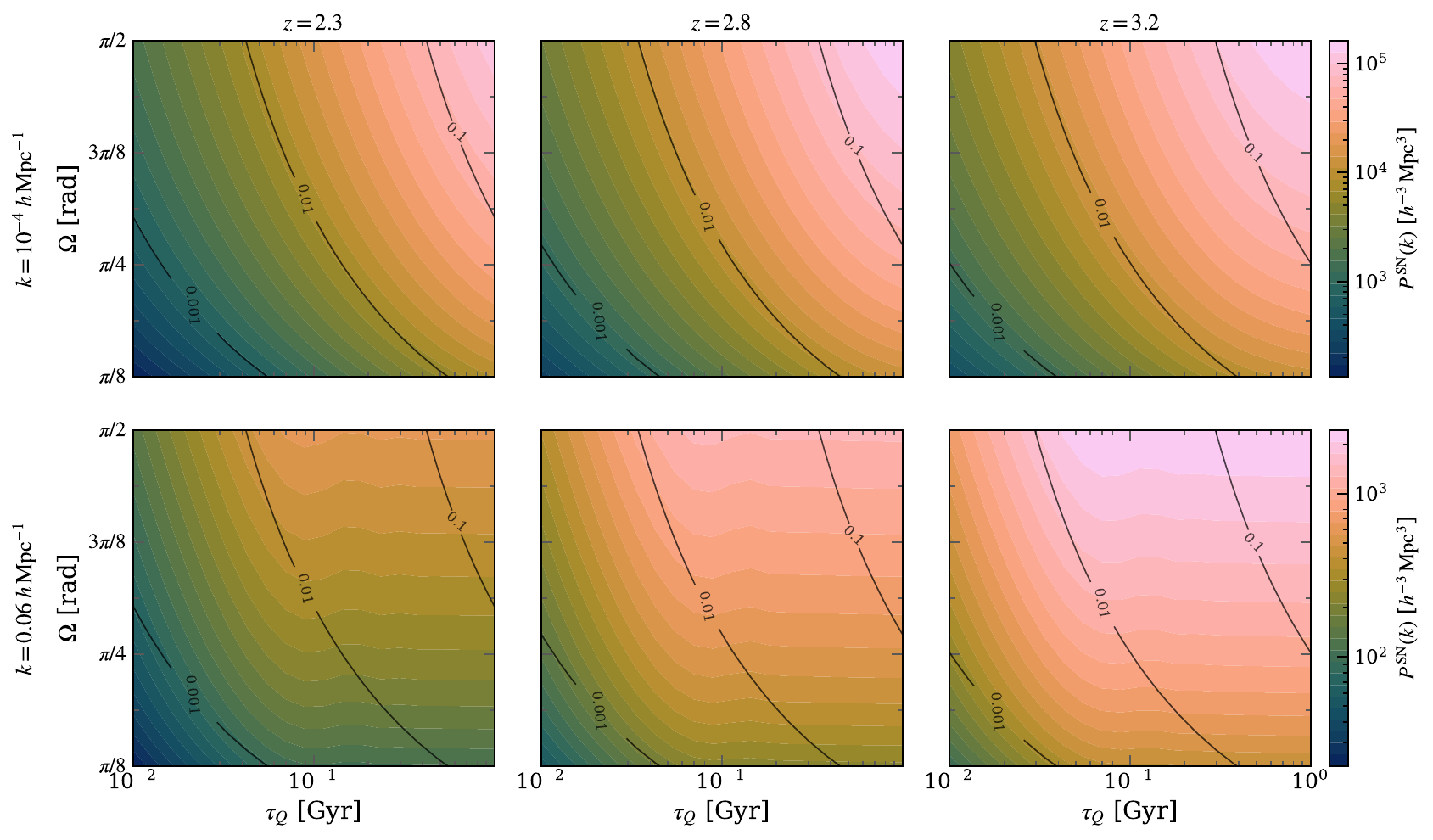}
    \caption{Amplitude of the shot-noise contribution to the ionization rate power spectrum over a QSO beam half-opening angle and lifetime parameter landscape at $z=2.3,2.8,3.2$, evaluated at an asymptotically large scale, $k=10^{-4}\,$hMpc$^{-1}$ (upper panels) and a scale commensurate with the wavenumber of the BAO peak, $k=0.06\,$hMpc$^{-1}$ (lower panels). For this calculation, to ensure convergence, we integrate over cosmic time intervals of $2.5$~Myr. The superimposed black contours represent an approximate visible QSO fraction as estimated by the covering fraction of the beaming angle multiplied by QSO lifetime as a fraction of the Hubble time, $(1-\cos{\Omega})H(z)\tau_Q$, at $10\%, 1\%$ and $0.1\%$. We can see that at very large scales, this approximate modeling for suppression agrees well with the detailed transport calculation, however at intermediate scales near the BAO scale the disagreement is severe. For comparison, at $k=10^{-4}\,$hMpc$^{-1}$, an isotropic quasi-static reference model (see eq. [\ref{eq:SSIsotropic}]) produces an amplitude of $1.5\times10^{5}$, $1.9\times10^{5}$ and $2.3\times10^{5}$h$^{-3}$Mpc$^{3}$ for the redshifts in progressing order, as compared to the maximum values of $1.1\times10^{5}$, $1.6\times10^{5}$ and $1.6\times10^{5}$h$^{-3}$Mpc$^{3}$ calculated above. On the other hand, at $k=0.06\,$hMpc$^{-1}$ the same reference model produces 571.5, 1291 and 2386 h$^{-3}$Mpc$^{3}$ compared with maximum values of 597.1, 1339 and 2440 h$^{-3}$Mpc$^{3}$ presented above. }
    \label{fig: PGamma Contours}
\end{figure*}

Figure \ref{fig: PGamma Contours} displays the transported shot-noise component of the linear ionizing power spectrum at asymptotically large and BAO scales at redshifts $z=2.3$, 2.8 and 3.2, within reach of the DESI Ly$\alpha$ forest survey and its planned extensions \cite{2024AJ....167...62D}. We have superimposed black contours representing approximate visible quasar fractions as estimated by the solid angle fraction of beaming multiplied by QSO lifetime as a fraction of the Hubble time, $(1-\cos{\Omega})H(z)\tau_Q$, at $10\%, 1\%$ and $0.1\%$. Physically, this corresponds to approximately calculating the active fraction of fixed lifetime sources within the lifetime of a horizon patch as oriented towards some privileged observer for an isotropic distribution of beamed sources. At large scales the contours in Figure \ref{fig: PGamma Contours} indicate that such simple suppression factors reasonably capture the clustering signal, while at intermediate scales corresponding to the characteristic BAO signal, the discrepancy from the full transport treatment becomes severe. 

\begin{figure*}
    \centering
    \includegraphics[width=1\linewidth]{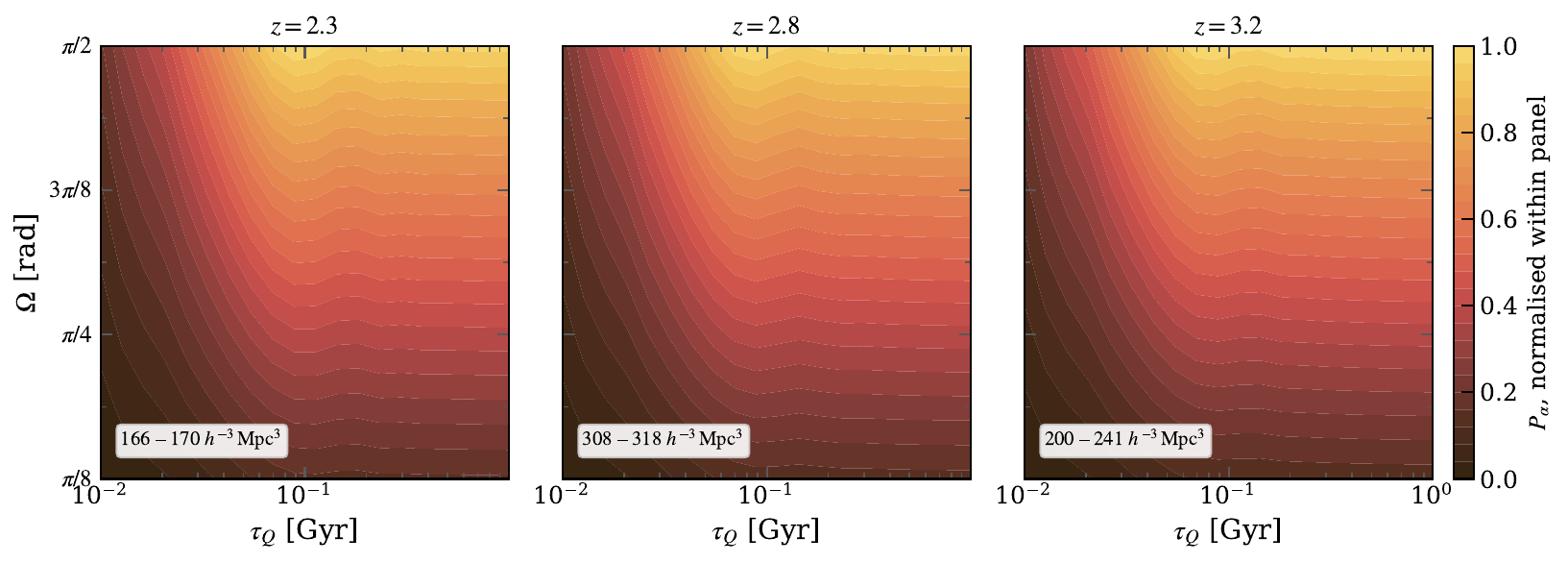}
      \caption{Amplitude of the line-of-sight component of the \HI\ Ly $\alpha$ flux comoving redshift-space 3D power spectrum over beaming and lifetime landscape of QSO sources at $z=2.3,2.8,3.2$ evaluated at the BAO scale of $k\simeq0.059\mathrm{ h\, Mpc^{-1}}$. The BOSS estimate for QSO bias is used ($b_Q(z)=0.278(1+z)^2+0.57$), the galaxy bias is set to $b_G = 3$ and the galaxy lifetime is set to $\tau_G=1\,\mathrm{Gyr}$. The contours follow the same patterns as the raw photionisation autocorrelation, however the dynamic range varies and tends to increase with redshift. The dynamic range in power corresponding to the colour bar ratio is printed as an inset in each panel.}
    \label{fig: LyAContours}
\end{figure*}

\begin{figure*}
    \centering
    \includegraphics[width=1\linewidth]{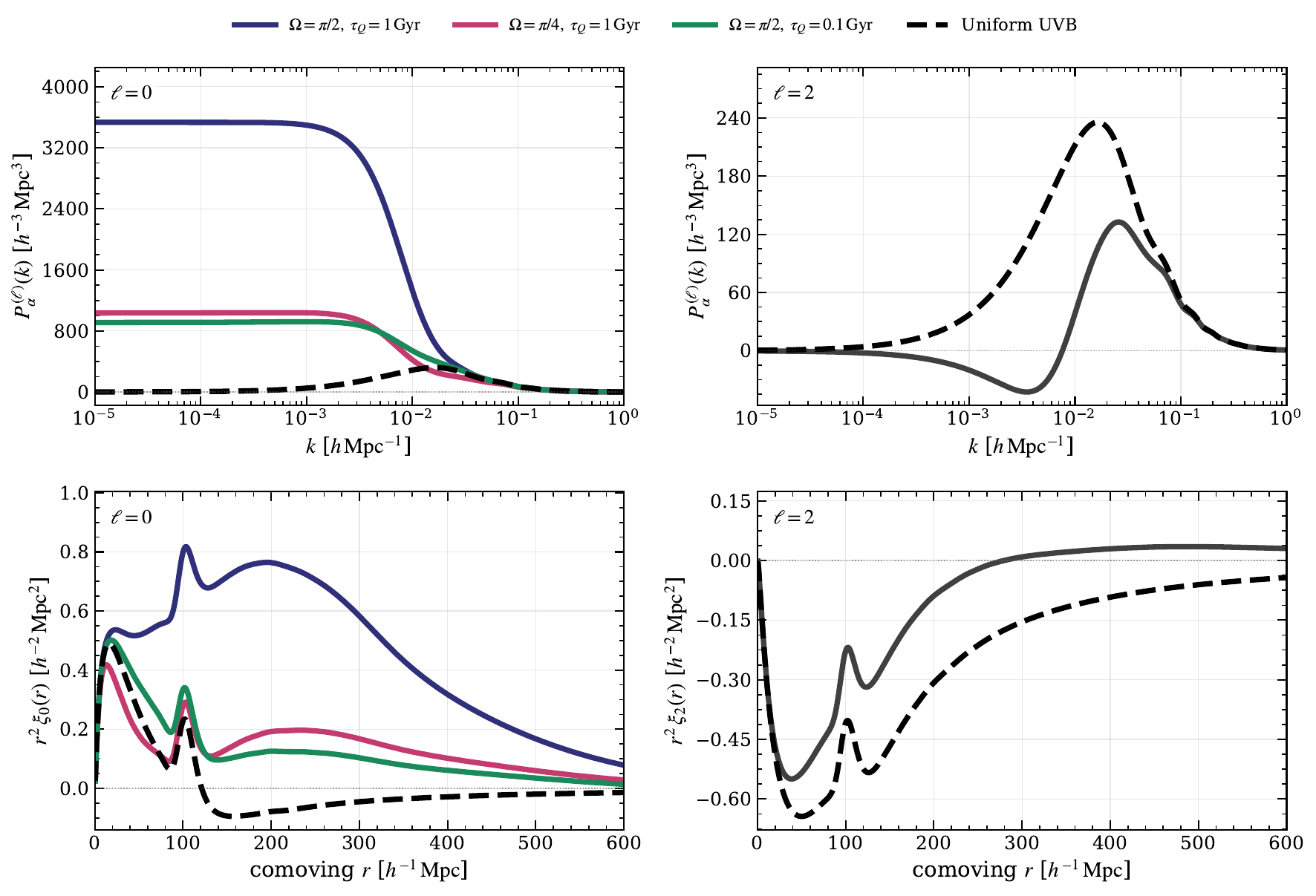}
\caption{Legendre components of the comoving redshift-space power spectrum and spatial correlation function of \HI\ Ly-$\alpha$ ﬂux ﬂuctuations at $z=3.2$. The upper panels display $P_0(k)$ and $P_2(k)$ while the lower panels show $r^2\xi_0(r)$ and $r^2\xi_2(r)$, for a few fiducial QSO source lifetime and beaming parameter combinations. $P_2(k)$ and $r^2\xi_2(r)$ are trivially insensitive to astrophysical parameters as they contain no shot-noise contribution, and so $P_4(k)$ and $r^2\xi_4(r)$ are omitted as they are similarly insensitive to source parameters. Smaller lifetimes and beaming angles suppress large-scale power and decrease the correlation amplitude on scales exceeding the BAO scale. The discrepancy between the uniform UVB model and the clustered UVB models in the quadrupole figures is driven by the spatial clustering of the sources, assumed to trace the dark matter.}
    \label{fig: LYAlpha Multipoles}
\end{figure*}

Figure \ref{fig: LyAContours} shows the line-of-sight component of the \HI\ Ly$\alpha$ flux co-moving redshift-space 3D power spectrum at redshifts $z=2.3$, 2.8, and 3.2 at the scale corresponding to the line-of-sight BAO peak in the Ly$\alpha$ forest correlation function at $z=2.3$ \cite{Bautista_2017}. The source parameter dependent contours are equivalent to those for the raw ionisation power as presented in Figure \ref{fig: PGamma Contours} with a different dynamic range in amplitude determined by the relative contribution in the final flux observable. The dynamic range increases with redshift, demonstrating an increased sensitivity to the astrophysical parametrization. We show the Legendre components of the full power spectrum profile and its spatial correlation function in Figure \ref{fig: LYAlpha Multipoles}. Varying the source beaming and lifetime parameters only influences the monopole components of the power spectrum and spatial correlations, as they alone contain the contribution of the Poisson fluctuations. The large scale plateau amplitude is dominated by this component and decays to within a 1$\%$ discrepancy between clustered UVB models by $k=0.197\mathrm{h\, Mpc^{-1}}$ and from the uniform UVB model by $k=0.252\mathrm{h\, Mpc^{-1}}$. In the quadrupole of the power spectrum the model incorporating UVB clustering has a peak whose amplitude is supressed by $36.4\%$ compared with the uniform UVB case at the same scale. While in the spatial correlation functions the models incorporating UVB fluctuations raise the broadband profiles such that the BAO peak sits up to 249$\%$ higher in the monopole or 46$\%$ closer to zero in the quadrupole. 

\begin{figure}
    \centering
    \includegraphics[width=0.6\linewidth]{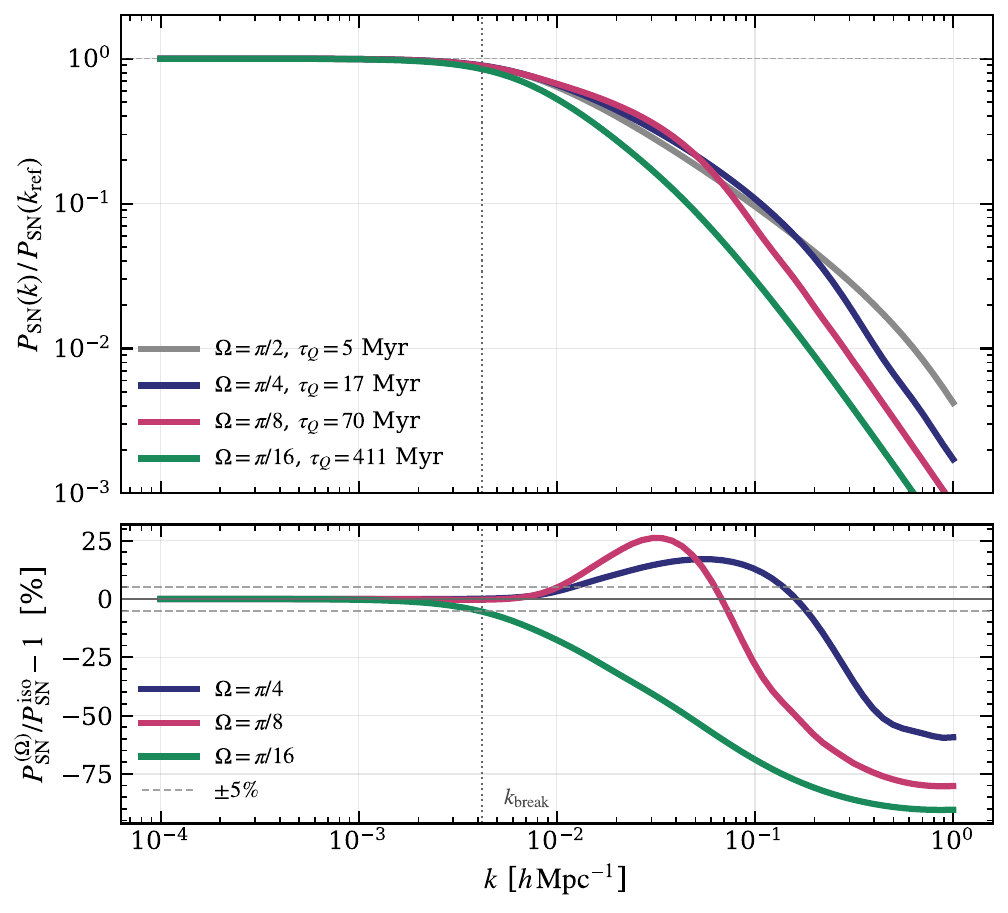}
    \caption{Shot-noise power spectrum degeneracy at $z={3.2}$ between beaming and lifetime. To ensure convergence, we have integrated over cosmic time intervals of $1.25$~Myr and truncated the angular hierarchy at varying $n_l$ with wavenumber up to $n_l=500$. The upper panel presents the power spectrum as a ratio of the asymptotic large-scale value of an isotropic reference model with source lifetime set to 5 Myr and the bottom panel shows percentage deviation of a number of models with the same large-scale plateau amplitude. The dashed grey horizontal lines highlight the five percent deviation threshold and the dotted vertical line highlights the scale at which the first model breaks this threshold, $k=0.0042$ hMpc$^{-1}$.}
    \label{fig: LifetimeBeamingDegen}
\end{figure}

As illustrated, we see that both source beaming and finite source lifetimes act to suppress large-scale spatial correlations in the UVB. We investigate the extent to which these signals are degenerate in Figure \ref{fig: LifetimeBeamingDegen}. We find that with identical asymptotic suppression relative to a fiducial short-lifetime, isotropic model, the clustering signatures of the two channels may be distinguished at intermediate scales. For example, for the tightest beaming model we display, $\Omega=\pi/16$, the shape of the power spectrum deviates from the isotropic reference model with a matched asymptotic value by $1\%$ at $k = 0.0018 \mathrm{h\, Mpc^{-1}}$, $5\%$ at $k = 0.0042\mathrm{h\, Mpc^{-1}}$ and $10\%$ at $k = 0.0066 \mathrm{h\, Mpc^{-1}}$.

\subsection{Baryonic Acoustic Oscillation signature distortion}

\begin{figure*}
    \centering
    \includegraphics[width=1\linewidth]{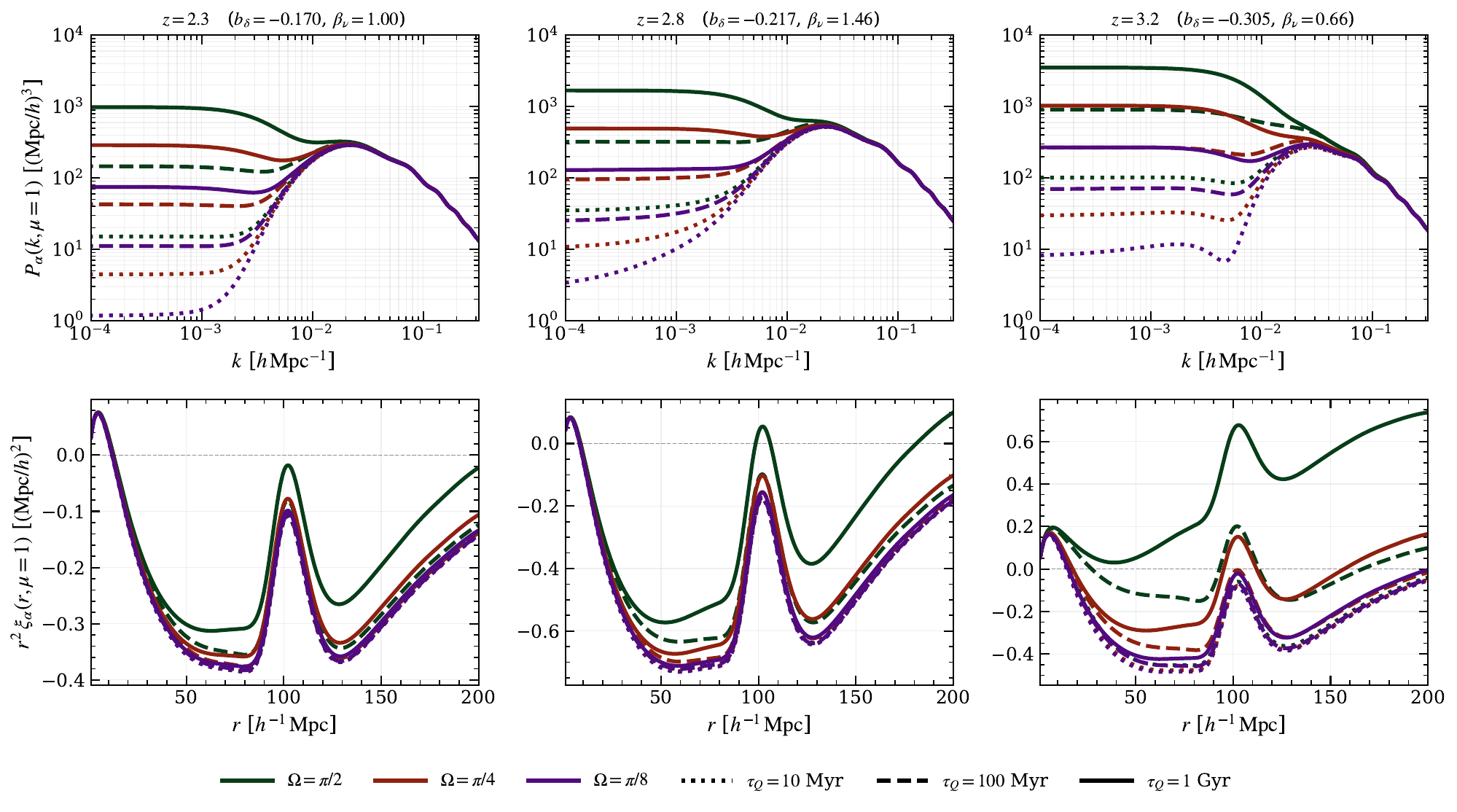}
    \caption{Line-of-sight \HI\ Ly-$\alpha$ ﬂux redshift-space spatial correlation function and comoving redshift-space 3D power spectrum. A range of fiducial QSO source lifetime and beaming parameters are presented to demonstrate broadband distortion. The colors indicate different source beaming opening angles and the line-style indicates source lifetime. The BOSS estimate for QSO bias is used, and the galaxy bias is set to $b_G = 3$ and the galaxy lifetime is set to $\tau_G=1$~Gyr. These estimates suggest that sensitivity of the broadband shape of the correlation function with respect to QSO source parameter variation increases with redshift.}
    \label{fig: LyAPowerCorrelation}
\end{figure*}

We might expect the broadband shape distortion introduced by ionising background fluctuations to bias full shape power spectrum analysis and inference of the Baryon Acoustic Oscillation peak position in the correlation function. We demonstrate the sensitivity to source emission anisotropy and lifetime details, using a few fiducial parameter combinations in Figure \ref{fig: LyAPowerCorrelation}. The large-scale plateau amplitudes of the power spectra exhibit a large dynamic range, greatest at $z=2.3$, largely generated by the shot-noise contribution. However, this contribution trends to diminish less rapidly toward smaller scales with increasing redshift. At $z=2.3$, 2.8 and 3.2, the plateau amplitudes for the same spread of QSO lifetime and opening angles, range over factors of 839, 495 and 429 respectively, between the largest and smallest values for the presented source models. But the scale at which the models reach within $5\%$ agreement between themselves are $k = 0.035 \mathrm{ h\, Mpc^{-1}}$, $0.047\mathrm{ h\, Mpc^{-1}}$ and $0.124 \mathrm{ h\, Mpc^{-1}}$, and with respect to a uniform UVB reference, $k = 0.10 \mathrm{ h\, Mpc^{-1}}$, $0.11\mathrm{ h\, Mpc^{-1}}$ and $0.15 \mathrm{ h\, Mpc^{-1}}$. We also find a divot feature on intermediate scales in the power spectrum, most evident at $z=3.2$, produced by a cancellation between the density response and the density induced UVB response. The magnitude of the shot-noise contribution determines whether this feature is masked and its position is sensitive to the density and ionization bias values. In the line-of-sight spatial correlation function, these effects produce only a small amplitude modulation at low redshift, which becomes more pronounced toward higher redshift, from an absolute spread in the amplitude of $r^2\xi_\alpha(r)$ at the BAO peak of 0.091 to 0.234 and finally 0.762 by $z=3.2$.

\begin{figure*}
    \centering
    \includegraphics[width=1\linewidth]{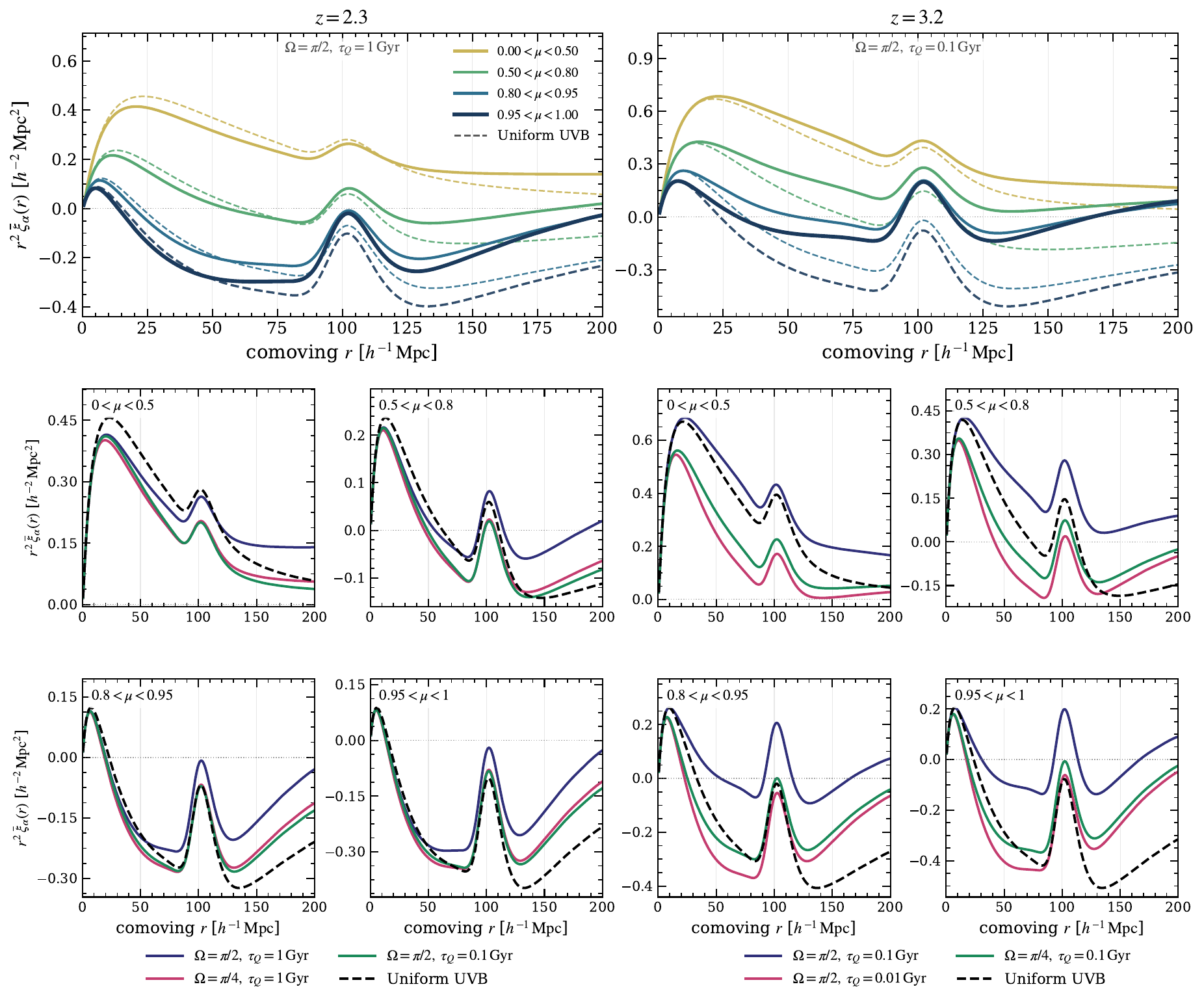}
    \caption{\HI\ Ly-$\alpha$ ﬂux redshift-space spatial correlation function at $z={2.3}$ and $z={3.2}$. The upper panels show the correlation functions averaged over the displayed $\mu$ ranges for a fiducial long QSO lifetime and isotropic beaming model as compared to the result without any $\Gamma$ clustering displayed with dashed lines. The deviation from the uniform UVB reference model becomes more pronounced at higher redshift and for correlations aligned parallel to the line of sight. The lower panels highlights the variance at each $\mu$ range over a spread of QSO source models at the specified redshifts.}
    \label{fig: LyAMuWedges}
\end{figure*}

We also compare our estimates against a recent analysis of Ly$\alpha$ forest flux observations \cite{2025PhRvD.112h3514AarXiv250314739D}. In similar style, we compute spatial correlations averaged over several angular ranges transverse to the line of sight in Figure \ref{fig: LyAMuWedges}. We note that the sensitivity to the UVB source model tends to increase with redshift. At $z=2.3$, the discrepancy between a fiducial source model ($\Omega=\pi/2, \tau_Q=1$~Gyr) and the corresponding uniform UVB case is $80.6\%$ for the range closest to the line of sight ($0.95<\mu<1.00$) and $-6.2\%$ closest to transverse correlations ($0.0<
\mu<0.50$). In contrast, at $z=3.2$ the corresponding deviation by a shorter lifetime source model ($\Omega=\pi/2, \tau_Q=0.1$~Gyr) against uniform rises to +$357\%$ and $9.6\%$. The range between peak amplitudes for different source parameters also increases in all angular ranges from a spread ranging between $-0.0827$ to $-0.0197$ at $z=2.3$ to $-0.0616$ to $0.1990$ at $z=3.2$ in the line of sight range. Furthermore, we find the position of the peak in $r^2\xi_\alpha(r,\mu)$ shifts by at most $0.7\%$ between the uniform UVB model and the clustered models. We have not allowed for a broadband correction, unlike in the observational data analysis. We defer a more detailed discussion of peak position shifts, including broadband marginalization schemes, to a future publication studying the impact of UVB fluctuations on cosmological parameter inference.

\subsection{Relativistic formulation}
\label{sectio}
Relativistic formulations of the Ly$\alpha$ forest \cite{Ir_i__2016}, explore observationally promising signals in cross-correlations with other tracers. In Appendix \ref{appendix: Relativistic Effects}, we develop a general relativistic transport formalism in the gauges commonly adopted for use in the galaxy clustering and CMB literature \cite{Ma_1995} in order to interface with such an analysis. We present formulae characterizing the dynamics of ionising background fluctuations on perturbed backgrounds, which will contribute at the same order to any such signals (equation \ref{eq:NChierarchy} and \ref{eq:CSRelativisticSP}). We consider a time-orthogonal spacetime slicing that accommodates our gauges of interest, 

$$\mathrm{d} s^2=(1+h_{00}) \mathrm{~d} t^2-a(t)^2(\delta_{ij}-h_{ij})\mathrm{d}x^i\mathrm{d}x^j,\quad(c=1).$$ 
 We begin with the kinetic equations governing the photon distribution function and then derive the first-order Boltzmann equation,

\begin{eqnarray}
\frac{\partial\delta F}{\partial t} &+& \frac{1}{a}\hat n\cdot\vec{\nabla}\delta F-\frac{\dot a}{a}E\frac{\partial\delta F}{\partial E}\\
&=&-\frac{1}{2}\left(\dot h_{ij}n^in^j-\frac{1}{a}\hat n\cdot\vec{\nabla}h_{00}\right)E\frac{\partial \bar F}{\partial E},\nonumber
%\label{eq:BEqdF}
\end{eqnarray}
noting that the geodesic equation governing the photon energy $E$ measured in a local Minkowski frame is
\begin{equation}
    \frac{d E}{d t} = -\frac{\dot a}{a}E+\frac{1}{2}\left(\dot h_{ij}n^in^j-\frac{1}{a}\hat n\cdot\vec{\nabla}h_{00}\right)E.
\end{equation}
We then transform variables to specific intensity in the frame of observers at fixed comoving position to recover the following radiative transfer equation, 

\begin{eqnarray}
\begin{aligned}
 \frac{1}{c}\frac{\partial I_\nu}{\partial t}&+\frac{1}{a} \hat{n}\cdot\vec{\nabla}I_\nu+\frac{1}{c}\frac{\dot a}{a}\left(3I_\nu-\nu\frac{\partial I_\nu}{\partial \nu}\right)\\
&+\frac{1}{2} \left(\frac{1}{a}\hat n\cdot\vec{\nabla}h_{00}-\frac{1}{c}\dot h_{i j} n^i n^j\right)\left(3I_\nu- \nu\frac{\partial I_\nu}{\partial \nu}\right) \\
&  = \left(1+\frac{1}{2}h_{00}\right)\left[j_\nu(\vec{x}, \hat n) - \alpha_\nu(\vec{x})I_\nu\right].
\end{aligned}
%\label{BeqInu}
\end{eqnarray} 

We then perform a spectral projection against the \HI\ ionisation cross-section in the rest frame of the absorbers and decompose the linear response into a Fourier and spherical harmonic hierarchy. We find that the most physically relevant gauge is the comoving-synchronous foliation, where spatial slices coincide with cold dark matter rest-frames. The metric takes the following form,

$$
ds^2 = a^2(\tau)\left[ \,d\tau^2 - \left(\delta_{ij} - h_{ij}(\mathbf{x},\tau)\right) dx^i dx^j \right],
$$
where the space-like fluctuation is decomposed into a trace and traceless scalar component,

\begin{equation}
h_{i j}(\boldsymbol{}x, \tau)=-\int d^3 k e^{i \boldsymbol{k} \cdot \boldsymbol{x}}\left\{\hat{k}_i \hat{k}_j h(\boldsymbol{k}, \tau)+\left(\hat{k}_i \hat{k}_j-\frac{1}{3} \delta_{i j}\right) 6 \eta(\boldsymbol{k}, \tau)\right\}.
\end{equation}
Over these coordinates our tracer bias and ionisation feedback parameters are naturally defined and the frequency projections between the coordinate frame and collisional rest frames are trivialized. The angular hierarchy for fluctuation modes then reads as,

\begin{equation}
%\label{eq:uvb-grhierarchy-CS}
\begin{aligned}
\partial_{\bar{t}} \tilde{\delta}_f^{0}
+\phi(\chi + \zeta)\tilde{\delta}_f^{0}
-\frac{i\kappa}{\sqrt{3}a}\tilde{\delta}_f^{1}+\frac{\sqrt{4\pi} \partial_{\bar{t}}h\zeta}{6}
&=
\chi b_{\chi,\Gamma}
\left(
\tilde{\delta}_{\mathrm{S}}^{0}
-\tilde{\delta}_{\Gamma}^{0}
\right),
&& (\ell=0)
\\[0.8ex]
\partial_{\bar{t}} \tilde{\delta}_f^{1}
+\phi(\chi + \zeta)\tilde{\delta}_f^{1}-\frac{i\kappa}{a}
\Bigg[
\frac{1}{\sqrt{3}}\tilde{\delta}_f^{0}
+\sqrt{\frac{4}{15}}\tilde{\delta}_f^{2}
\Bigg]
&=
\chi b_{\chi,\Gamma}\tilde{\delta}_{\mathrm{S}}^{1},
&& (\ell=1)
\\[0.8ex]
\partial_{\bar{t}} \tilde{\delta}_f^{2}
+\phi(\chi + \zeta)\tilde{\delta}_f^{2}
+\frac{\zeta}{2}\frac{\sqrt{16\pi}}{\sqrt{45}}[\partial_{\bar{t}}h+6\partial_{\bar{t}}\eta]
\\
-\frac{i\kappa}{a}
\Bigg[
\sqrt{\frac{4}{15}}\tilde{\delta}_f^{1}
+\sqrt{\frac{9}{35}}\tilde{\delta}_f^{3}
\Bigg]
&=
\chi b_{\chi,\Gamma}\tilde{\delta}_{\mathrm{S}}^{2},
&& (\ell=2)
\\[0.8ex]
\partial_{\bar{t}} \tilde{\delta}_f^{\ell}
+\phi(\chi + \zeta)\tilde{\delta}_f^{\ell}
-\frac{i\kappa}{a}
\Bigg[
\sqrt{\frac{\ell^2}{(2\ell-1)(2\ell+1)}}
\tilde{\delta}_f^{\ell-1}
\\
+\sqrt{\frac{(\ell+1)^2}{(2\ell+1)(2\ell+3)}}
\tilde{\delta}_f^{\ell+1}
\Bigg]&=\chi b_{\chi,\Gamma}\tilde{\delta}_{\mathrm{S}}^{\ell}.\,&& (\ell\geq3)
\end{aligned}
\end{equation}

\begin{figure}
    \centering
    \includegraphics[width=0.6\linewidth]{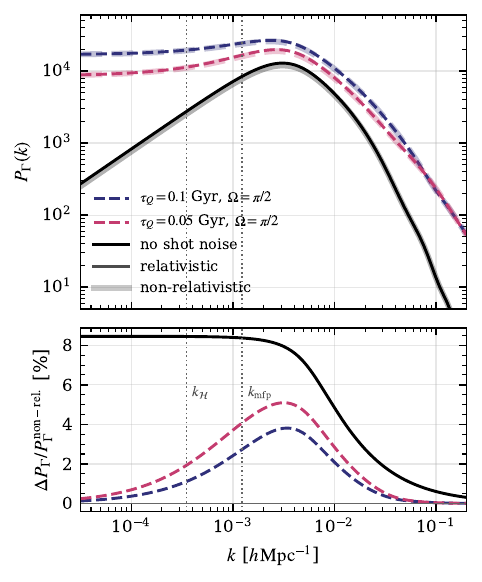}
    \caption{Comoving synchronous gauge ionisation rate power spectrum corrections at $z=2.3$. We present estimates for the relative correction introduced by a perturbed metric on the ionisation rate fluctuations. We overlay the wavenumbers corresponding to the mean free path and Hubble horizon for reference (vertical dotted lines). With significant shot-noise signal the relativistic correction is diluted at large scales and peaks below the mean free path. For a small shot-noise signal the correction is significant, approaching 10$\%$ on large scales.}
    \label{fig:CSGaugeCorrection}
\end{figure}

We interface our photon hierarchy with the dynamics of the dark matter and metric using the CLASS suite \cite{lesgourgues2011cosmiclinearanisotropysolving}, neglecting dynamical back reaction as UVB photons contribute negligibly to bulk cosmic stress-energy. For relativistic calculations we integrate from $z_i=6$, truncating our hierarchies at 250 multipoles with $\Delta t=5$~Myr, and set the galaxy lifetime to $\tau_G=2$~Gyr. We estimate a percent-level correction to the ionising power, mainly driven by spectral redshifting corrections induced by local expansion corrections tracing the matter power spectrum \footnote{Note that the largest corrections are not suppressed by $k$ or $k^2$ relative to density fluctuations. Instead, they represent corrections introduced by the peculiar motion of the neutral gas sampling the UVB photons, which is naturally framed by a relativistic formalism.}. We show in Fig.~\ref{fig:CSGaugeCorrection} that the relative correction may be diluted on large scales by the shot noise, but is preserved around the $5\%$ level just below the mean free path of the photon. On the other hand, we estimate that peculiar velocity corrections from the baryon-dark matter relative velocity are negligible up to factors of ($v/c$), as detailed in Appendix \ref{appendix: Relativistic Effects}. 

\section{Discussion and conclusions}

We have formulated a linear-theory description for the transport of fluctuations in the cosmological photoionizing radiation background. Previous studies have formulated isotropic, quasi-static transport \cite{2014MNRAS.442..187G,2014ApJ...792L..34P}; angular moments of quasi-static transport for anisotropic sources \cite{Suarez_2017} and isotropic, dynamical transport \cite{2019MNRAS.482.4777M}, independently. We extend these approaches to treat the full angular structure of a dynamical radiation field and incorporate general relativistic corrections, generalizing all previous frameworks and now facilitating both dynamical and anisotropic source modeling on perturbed spacetimes. Our formalism offers a theoretical interface between the population statistics of ionising sources and observationally accessible large-scale structure correlations. We have presented illustrative calculations connecting ionising source astrophysics to large-scale clustering in the Ly$\alpha$ forest, implementing simple fiducial models where fluctuations are driven by rare beamed QSO sources with finite lifetimes over an isotropic background supplied by galaxies. Our fiducial emission statistics have invoked simple analytic source modeling, parameterizing populations of isotropic and beamed sources with isotropically distributed orientations and shared emission lifetimes. Our methods may easily be extended to allow for populations with distributions characterising the emission angular profiles and lifetimes. The framework may be used to further study and constrain more refined source models characterizing more realistic AGN light curves, beaming and correlated orientations. In particular, we have shown that the non-gaussian contribution to clustering in the radiation field is able to encode the astrophysical source information, and so higher-point statistics may offer more discerning signals for astrophysical inference. Furthermore, the clustering solutions for the presented toy models may be used to calibrate future generations of cosmological simulations with sufficiently advanced radiative transfer implementations. 

We have studied asymptotic and limiting regimes of our hierarchy and presented analytic formulae characterizing behaviour in these limits. We find that approaching horizon scales, the ionisation rate power spectrum reaches a scale-independent plateau that encodes finite lifetime and covering fraction dependences on anisotropic source beaming, while on small scales is independent of source lifetime but is highly sensitive non-trivially to source anisotropy. 

We have used the framework to explore astrophysical parameter landscapes that characterize QSO lifetime or duty cycles and beaming, estimating the suppression of large-scale ionising power at large super-horizon and intermediate BAO scales. We have thus illustrated the potential for the framework to more generally constrain more detailed ionising source models using signals in existing and upcoming Ly$\alpha$ forest surveys. Both source anisotropy and finite emission histories have a similar suppressive effect on the large-scale power spectrum, offering distinct channels to partially separate the Poissonian spatial clustering contribution to the source emissivity power spectrum before it is transported into the UVB fluctuation power. However, we have demonstrated that the clustering signatures originating from these mechanisms are not degenerate at intermediate scales, and may in principle be distinguished with a high precision full shape analysis.

We have also quantified the impact of general relativistic radiative transfer effects, estimating percent-level corrections to the physical clustering of the ionising background. We present descriptions of the radiative transfer in both comoving synchronous and conformal Newtonian gauges, and demonstrate their consistency.

Finally, we have estimated the effect of the UVB fluctuations on the \HI\ Ly$\alpha$ flux redshift-space power spectrum and its spatial correlation function at redshifts 2 < z < 4. According to our modeling we find that at $z=2.3$ photoionization rate fluctuations modify the shape of the Baryonic Acoustic Oscillation peak in the correlation function a small amount but its influence grows at higher redshifts to order unity level amplitude modulation and sub-percent level positional shift. Therefore, we find that the combined treatment of time-dependent radiative transfer and angular structure introduce a potential bias worth investigating in further detail with regard to cosmological parameter inference pipelines utilising upcoming Ly$\alpha$ forest measurements to test extensions to the standard $\Lambda$CDM cosmology.

There is scope to improve the model by incorporating thermal fluctuations in the IGM and absorption response as relics from patchy reionisation. While we have formulated a linear theory monochromatic model, a fully frequency-dependent treatment may also provide small corrections. Furthermore, current EFT analyses of the Ly$\alpha$ forest do not include UVB fluctuations as a separate long-range degree of freedom, despite introducing a clustering contribution whose non-local transport structure will not be well characterised by a bias expansion local to dark matter trajectories. This could be remedied by incorporating a new dynamical variable representing UVB fluctuations with an explicit transport kernel as we have presented. Additionally, further analysis of ultra-large scales may require the relativistic treatment of the UVB we have presented to facilitate precision analysis of primordial non-gaussianity and extensions to the $\Lambda$CDM model in a gauge-invariant analysis of the Ly$\alpha$ forest. We also hope that our treatment of source statistics has illustrated the significance of non-gaussian statistical features that encode astrophysical source information, suggesting that higher-point statistics may offer further insights. 

\acknowledgments

SB is funded by a Science and Technology Facilities Council (STFC) PhD studentship. We acknowledge the use of a number of software packages, including numpy \cite{harris2020array}, Scipy \cite{2020SciPy-NMeth}, Astropy \cite{2018} and significant use of the CLASS calculation suite \cite{lesgourgues2011cosmiclinearanisotropysolving}. We also acknowledge the literature search, checks for internal consistencies and coding assistance of the Claude large-language model (https://www.anthropic.com). 

\appendix

\section{Relativistic formulation}
\label{appendix: Relativistic Effects}
Here we formulate the general relativistic dynamics and explore the impact of peculiar velocities and gravitational fluctuations on the form of the radiative transfer and clustering. We consider fluctuations about a flat FLRW metric with orthogonal time and space components, to accommodate calculations in both the comoving synchronous and conformal Newtonian gauges:
%start in the Newtonian-Conformal Gauge with the metric describing the perturbed FLRW Universe:

\begin{equation}
\mathrm{d} s^2=(1+h_{00}) \mathrm{~d} t^2-a(t)^2(\delta_{ij}-h_{ij})\mathrm{d}x^i\mathrm{d}x^j,\quad\quad(c=1).
\end{equation}
In terms of the conformal time $d\tau=dt/a(t)$, the metric coefficients are $g_{\alpha\beta}=a^2(t)(\eta_{\alpha\beta}+h_{\alpha\beta})$ with $\eta_{00}=1$ and $\eta_{ij}=-\delta_{ij}$; $g^{\alpha\beta}=a^{-2}(t)(\eta_{\alpha\beta}-h_{\alpha\beta})$ to first order in $h_{ij}$. (Here, Latin indices $i$, $j$, $k$ exclusively designate spatial components; Greek indices designate general space-time components.) For the synchronous gauge, $h_{00}=0$. Following \cite{1966AnPhy..37..487L}, we solve for the invariant phase-space distribution function $F(\vec{x}, E, \hat n)$, where $\vec{x}$ is the coordinate 4-vector, $E=h_\mathrm{P}\nu$, where $h_\mathrm{P}$ is Planck's constant, is the photon energy measured in a local Minkowski frame and $\hat n$ is the direction of a photon in the coordinate space, by constructing the momentum part of phase space using a tetrad field $e_a$ in the tangent bundle which provides a basis for the tangent space at each event in which the metric takes Minkowski form, $g_{\mu\nu}e^\mu_ae^\nu_b=\eta_{ab}$. 
Because we will want the intensity in the local Minkowski frame, we keep the distribution function as a function of $E$. The 4-momentum coordinate space components $p^\alpha$ are related to the tetrad basis momentum components $\Pi^a$ by $p^\alpha = \Pi^a e_a^\alpha$. The Boltzmann equation in covariant form is then
\begin{equation}
\Pi^aD_a F = Q(E,\vec{x},\hat n)-K(E,\vec{x})F,
\label{eq:BEq}
\end{equation}
where the Liouville operator is,
\begin{equation}
    D_a=e_a^\alpha\frac{\partial}{\partial x^\alpha}-\gamma_{ac}^b\Pi^c\frac{\partial}{\partial \Pi^b},
    \label{eq:LOp}
\end{equation}
where,
$$\gamma_{ac}^b=e_a^\alpha e^b_\beta e_{c; \alpha}^\beta,$$
are the Ricci rotation coefficients, $Q=j_\nu/(h_\mathrm{P}E^2)$ is the invariant emissivity, and $K=E\alpha_\nu$ is the invariant inverse attenuation length. We choose $e_a^\alpha=a^{-1}(\delta_a^\alpha-\frac{1}{2}h_a^\alpha)$, noting indices are raised and lowered by the Minkowski metric:\ $h_a^\alpha=\eta^{\alpha\beta}h_{\beta a}$, etc. Here, the timelike vectors $e^\mu_{0}$ lie perpendicular to constant coordinate time hypersurfaces, relating to a family of observers at rest on the comoving grid. In the conformal Newtonian gauge this corresponds to non-inertial observers with fixed comoving position, and in the comoving synchronous gauge it coincides with the Cold Dark Matter rest frame. We find the non-vanishing coefficients are structured as,

\begin{center}
\[
\gamma^\alpha_{\beta\gamma} =
\left\{
\begin{aligned}
\gamma^{0}_{0c} &= \frac{h_{00,c}}{2a}, \\
\gamma^{b}_{00} &= \frac{h_{00,b}}{2a}, \\
\gamma^{0}_{ac} &= \frac{\dot a}{a}\,\delta_{ac}
- \frac{\dot h_{ac} + (\dot a/a)h_{00}\delta_{ac}}{2}, \\
\gamma^{b}_{a0} &= \frac{\dot a}{a}\,\delta_{ab}
- \frac{\dot h_{ab} + (\dot a/a)h_{00}\delta_{ab}}{2}, \\
\gamma^{b}_{ac} &= \frac{h_{ac,b} - h_{ab,c}}{2a}.
\end{aligned}
\right.
\]
\end{center}

We take $\Pi^0=E$ and $\Pi^i=E\gamma^i$ in the tangent bundle, where the $\gamma^i$ are the direction cosines in the tangent plane. In coordinate space $p^0=(E/a)(1-h_{00}/2)$ and $p^i=p^0 n^i$, where the $n^i$ are the direction cosines in coordinate space. The requirement $\vec{p}\cdot\vec{p}=p^\alpha p_\alpha=\Pi^\alpha \Pi_\alpha$ gives $(1-h_{00}/2)n^i=\gamma^i+h_{ij}\gamma^j/2$ to first order in the metric perturbation. Then to first order, the Boltzmann equation becomes

\begin{equation}
\begin{aligned}
\Pi^a D_a F&=  E\left(1-\frac{1}{2} h_{00}\right) \frac{\partial F}{\partial t}+E\left(1-\frac{1}{2} h_{00}\right)\frac{1}{a} \hat{n}\cdot\vec{\nabla}F
-\frac{\dot a}{a} E^2 \frac{\partial F}{\partial E}\\&+\frac{1}{2} \frac{\dot a}{a} h_{00} E^2 \frac{\partial F}{\partial E}-\frac{1}{2 a} \left(\hat n\cdot\vec{\nabla}h_{00}\right) E^2 \frac{\partial F}{\partial E} \\
& +\frac{1}{2} \dot h_{i j} n^i n^j E^2 \frac{\partial F}{\partial E}= Q(E,\vec{x}, \hat n) - K(E,\vec{x})F.
\label{eq:BEqF}
\end{aligned}
\end{equation}
Noting that the geodesic equation for $p^0$ gives
\begin{equation}
    \frac{d E}{d t} = -\frac{\dot a}{a}E+\frac{1}{2}\left(\dot h_{ij}n^in^j-\frac{1}{a}\hat n\cdot\vec{\nabla}h_{00}\right)E,
\end{equation}
Eq.~(\ref{eq:BEqF}) may be expressed more succinctly as
\begin{equation}
\begin{aligned}
\Pi^a D_a F &= E\left(1-\frac{1}{2} h_{00}\right) \left(\frac{\partial F}{\partial t}+\frac{1}{a} \hat{n}\cdot\vec{\nabla}F 
+\frac{dE}{dt}\frac{\partial F}{\partial E}\right)\\
&= Q(E,\vec{x}, \hat n) - K(E,\vec{x})F.
\label{eq:BEqFs}
\end{aligned}
\end{equation}

The result is applicable to Cosmic Microwave Background fluctuations in the early universe. For a spatially uniform and isotropic background $\bar F$, the Liouville equation for fluctuations $\delta F=F-\bar F$ is
\begin{eqnarray}
\frac{\partial\delta F}{\partial t} &+& \frac{1}{a}\hat n\cdot\vec{\nabla}\delta F-\frac{\dot a}{a}E\frac{\partial\delta F}{\partial E}\\
&=&-\frac{1}{2}\left(\dot h_{ij}n^in^j-\frac{1}{a}\hat n\cdot\vec{\nabla}h_{00}\right)E\frac{\partial \bar F}{\partial E},\nonumber
\label{eq:BEqdF}
\end{eqnarray}
in agreement with \cite{1970ApJ...162..815P} for the synchronous gauge ($h_{00}=0$) and with \cite{1996AnPhy.246...49K} for the conformal Newtonian gauge. In terms of the intensity $I_\nu=E^3 h_\mathrm{P}F$ in the local Minkowski frame, Eq.~(\ref{eq:BEqFs}) becomes, on re-inserting factors of $c$,
\begin{eqnarray}
\begin{aligned}
 \frac{1}{c}\frac{\partial I_\nu}{\partial t}&+\frac{1}{a} \hat{n}\cdot\vec{\nabla}I_\nu+\frac{1}{c}\frac{\dot a}{a}\left(3I_\nu-\nu\frac{\partial I_\nu}{\partial \nu}\right)\\
&+\frac{1}{2} \left(\frac{1}{a}\hat n\cdot\vec{\nabla}h_{00}-\frac{1}{c}\dot h_{i j} n^i n^j\right)\left(3I_\nu- \nu\frac{\partial I_\nu}{\partial \nu}\right) \\
&  = \left(1+\frac{1}{2}h_{00}\right)\left[j_\nu(\vec{x}, \hat n) - \alpha_\nu(\vec{x})I_\nu\right].
\label{BeqInu}
\end{aligned}
\end{eqnarray} 
Note that Eq.~(\ref{BeqInu}) implicitly assumes $\hat{n}\cdot\vec{\nabla}I_\nu\sim O(h)$.
The emission and absorption coefficients here are measured in the local Minkowski frames of observers with fixed comoving position (where the photon will have a measured energy of $E$). To relate them to the values $j^\prime_{\nu^\prime}$ and $\kappa^\prime_{\nu^\prime}$ in the rest frames of emitters and absorbers,
they must be rescaled by the ratio of the photon frequency $\nu^\prime$ in said frame to the photon frequency $\nu$ in the Minkowski frame, according to $j_\nu=(\nu/\nu^\prime)^2j^\prime_{\nu^\prime}$ and $\alpha_\nu=(\nu^\prime/\nu)\alpha^\prime_{\nu^\prime}$. Allowing for a peculiar velocity $\vec{v}$ of some observer relative to the tetrad frame, the measured photon frequencies are then related by $\nu=(1+\vec{v}\cdot\vec{n}/c)\nu^\prime$, corresponding to the first order Doppler effect.

\subsection{Frequency averaging on time-orthogonal slices}

To obtain a frequency-averaged description, we again integrate equation (\ref{BeqInu}) against the \HI\ cross section, discarding spectral information while maintaining angular structure for a non-thermal, effective photon density description of the radiation field. We make this transformation as we are ultimately interested in the ionisation influence of the radiation, and as \HI\ has a smoothly decaying cross section, with smooth source spectral profiles that we do not expect to possess sharp features, integrating over frequency provides an accurate description of the local number density of ionising photons above the photoelectric threshold.

We intend to relate our new dynamical variables to those defined in a local inertial frame in order to adapt to our previously established machinery modeling local Newtonian astrophysics, including gas attenuation and source emissivity. The mapping yields linear corrections to spectral projections of the collisional terms when casting coordinate-frame dynamics in terms of rest-frame frequency dependent variables. In particular we choose to integrate against the hydrogen cross section with respect to the absorber rest-frame measured frequency in order to simplify spectral projections. We define the absorber and emitter rest frame integrated variables,
$$
f'=\int_0^{\infty} d \nu^{a}\left(I_{\nu^{a}} / h_{\mathrm{P}} \nu^{a}\right) \sigma_{\nu^{a}}, \quad j'=\int_0^{\infty} d \nu^{s}\left(j_{\nu^{s}} / h_{\mathrm{P}} \nu^{s}\right) \sigma_{\nu^{s}}
$$
Here the \HI\ cross section, $\sigma_\nu=\sigma_L\left(\nu / \nu_L\right)^{-s} \theta\left(\nu-\nu_L\right),$ where $\theta$ is a step function and $\nu_L$ is the frequency at the Lyman edge. The emission integral involves mappings between emitter, absorber and tetrad frames and so depends on the relative absorber-emitter velocity,

\begin{equation}
\begin{aligned}
\int_{0}^{\infty}d\nu\frac{\sigma_{\nu^a}}{h_p \nu}j_{\nu} &=\left[1+2\epsilon^s-s(\epsilon^s-\epsilon^a)\right] j^{\prime}+\left( \epsilon^s-\epsilon^a\right) \frac{\sigma_L}{h_p} j’_L.
\end{aligned}
\end{equation}
We have used the shorthand, $\epsilon=\vec{v}\cdot\vec{n}/c$, distinguishing absorbers and emitters with superscript $a$ and $s$ respectively. The absorption integral simplifies more readily,

\begin{equation}
 \int_0^{\infty} d\nu\, I(\nu)\,\alpha(\nu)\,\frac{\sigma(\nu^{a})}{h_p \nu}=(1+2\epsilon^{a})f'\alpha'.
\end{equation}

Note that we have assumed for simplicity that collisional absorption coincides with the hydrogen ionization frame of interest, discarding any distinction between diffuse intergalactic hydrogen and Lyman limit systems. Furthermore, we note that the local Doppler correction has a spacetime dependence and so framing the dynamics in terms of our integrated intensity variable introduces corrections as follows,

\begin{equation}
\begin{aligned}
     \int_0^{\infty} d\nu\, \frac{\sigma(\nu^{a})}{h_p \nu}\biggl[\frac{1}{c}\partial_{\bar t}&+\frac{1}{a}\hat n\cdot\vec\nabla\biggr] I(\nu)=(1+3\epsilon^{(a)})\left[\frac{1}{c}\partial_{\bar t}+\frac{1}{a}\hat n\cdot\vec\nabla\right]f'\\
    &+\left[\frac{1}{c}\partial_{\bar t}+\frac{1}{a}\hat n\cdot\vec\nabla\right]\epsilon^{(a)}\left[ (3-s)f'+\frac{\sigma_L I'_L}{h_p}\right]
\end{aligned}
\end{equation}
Ultimately, we arrive at the following description of fluctuations in the integrated dynamical variables,

\begin{equation}
\begin{aligned}
 \frac{1}{c} \partial_t f'&+\frac{1}{a} \hat{n} 
%\cdot \vec{\nabla} f'+\cdot\left[(3-s)f'+\frac{I_L^{\prime} \sigma_L}{h_p}\right]\cdot
\cdot \vec{\nabla} f'+\left[(3-s)f'+\frac{I_L^{\prime} \sigma_L}{h_p}\right]\times\\
 \Bigg\{\frac{1}{c} \partial_t\epsilon^{(a)}&+\frac{1}{a}(\hat{n} \cdot \vec{\nabla})\epsilon^{(a)}+ \frac{H}{c} + \frac{1}{2}\left[\frac{1}{a} \hat{n} \cdot \nabla h_{00}-\frac{1}{c} \dot{h}_{i j} n^i n^j\right]\Bigg\}\\
&=\left(1+\frac{h_{00}}{2}\right) \left\{\left[1+2\epsilon^{(s)}-3\epsilon^{(a)}-s(\epsilon^{(s)}-\epsilon^{(a)})\right] j^{\prime}\right.\\
&+\left(\epsilon^{(s)}-\epsilon^{(a)}\right) \frac{\sigma_LJ_L'}
{h_p}
%\right. \left.
\left.-\left(1-\epsilon^{(a)}\right) f' \alpha^{\prime}\right\}.
\end{aligned}
\end{equation}

Maintaining the definitions for $\phi,\chi$ and $\zeta$ in the main text, we will need to introduce a new parameter capturing additional information about the background evolution of the emissivity field,

\begin{equation}
\begin{aligned}
\quad\mathcal{J} \equiv \frac{\sigma_L \langle J'_L \rangle c}{h_p  \langle f \rangle H}.
\end{aligned}
\end{equation}
We proceed to calculate the linearised Boltzmann hierarchy under two common gauge frameworks. We intend to explore the sensitivity of calculations at BAO scales to foliation discrepancy and check to what degree the clustering analysis requires a relativistic treatment.

\subsection{Conformal Newtonian dynamics}

In the absence of an anisotropic contribution to the bulk stress-energy sourcing metric fluctuations, there is only a single independent component of $h_{ij}$, so that $h_{ij}=h\delta_{ij}$ may be taken, with $\dot h_{ij}n^in^j=\dot h$. In conventional notation of the conformal Newtonian gauge, $h_{00}=2\Psi$ and $h=2\Phi$. We also take $s=3$ to fix our \HI\ cross section weighting. Thus our dynamical equation reads,

\begin{equation}
\begin{aligned}
 \frac{1}{c} \partial_t f'+\frac{1}{a} \hat{n} \cdot \vec{\nabla} f'&+\left(\frac{I_L^{\prime} \sigma_L}{h_p}\right) \bigg[\frac{1}{c} \partial_t\left(\epsilon^{(a)}\right)+\frac{1}{a}(\hat{n} \cdot \vec{\nabla})(\epsilon^{(a)})+ \frac{H}{c} + \frac{1}{a} \hat{n} \cdot \nabla \Psi-\frac{1}{c} \dot{\Phi}\delta_{i j} n^i n^j\bigg] \\
&=\left(1+\Psi\right)\Big[(1-\epsilon^{(s)}) j^{\prime}+\left(\epsilon^{(s)}-\epsilon^{(a)}\right) \frac{\sigma_LJ_L'}{h_p}-\left(1-\epsilon^{(a)}\right) f' \alpha^{\prime}\Big].
\end{aligned}
\end{equation}

We adopt the usual assumption of neglecting vorticity in the peculiar velocity fields, which dilute with expansion, and treat peculiar velocities according to the divergence of scalar potentials, denoted $\vartheta$ such that $\vartheta=\nabla\cdot\mathbf{v}(\mathbf{x})$ and $\tilde{\mathbf{v}}(\mathbf{k})=\frac{i \mathbf{k} }{k^2}\tilde{\vartheta},$ where  $\mathbf{v}$ is the proper peculiar velocity in units of c and $\nabla$ is the comoving gradient operator. Expanding $f$, $\alpha_{eff}$ and $I_L$ in plane wave perturbations, to first order, we obtain the following mode description of the fluctuations,

\begin{equation}
\begin{aligned}
 \partial_{\bar{t}} \tilde{\delta}_f&+\phi(\chi+\zeta)\tilde\delta_f+\frac{\tilde\vartheta^{CDM} ac}{H|\boldsymbol{\kappa}|^2}\partial_{\bar{t}}\zeta-\frac{i \boldsymbol{\hat{n}} \cdot \boldsymbol{\kappa}}{a} \tilde{\delta}_f \\
&+ \zeta\left[\frac{ic}{H} \frac{\boldsymbol{\hat{n}} \cdot \boldsymbol{\kappa}}{|\boldsymbol{\kappa}|^2}\partial_{\bar{t}}\tilde{\vartheta}+\frac{c}{H a} \frac{(\boldsymbol{\hat{n}} \cdot \boldsymbol{\kappa})^2}{|\boldsymbol{\kappa}|^2} \tilde{\vartheta}- \frac{i\boldsymbol{\hat{n}\cdot\kappa}}{a} \tilde{\Psi}-\partial_{\bar{t}} \tilde{\Phi}\right] \\
& =\chi b_{\chi, \Gamma}\left(\tilde{\delta}_S-\hat{\delta}_{\Gamma}\right)+\Big[\phi(\chi+\zeta)-\chi\Big]\left(\tilde{\Psi}-\frac{i\boldsymbol{\hat{n}} \cdot \boldsymbol{\kappa}}{|\boldsymbol{\kappa}|^2}\frac{c}{H}\tilde{\vartheta}\right)\\
&+\left[\phi(\chi+\zeta)-\mathcal{J}\right]\frac{i\boldsymbol{\hat{n}} \cdot \boldsymbol{\kappa}}{|\boldsymbol{\kappa}|^2} \frac{c}{H}\tilde{\vartheta}^{bc}.
\end{aligned}
\end{equation}
Here, $\tilde\vartheta$ has been taken to denote Fourier mode amplitudes of the baryon velocity potential in the Newtonian gauge, $\tilde\vartheta^{CDM}$ the cold dark matter potential and $\tilde\vartheta^{bc}$ the baryon-dark matter relative velocity potential. We note that in order to generalize the local response modeling from MM19 we must introduce slicing corrections. The relevant time-slicing correction between fluctuation modes of a scalar physical quantity $X(t)$ defined on the background, between comoving synchronous and conformal Newtonian folitations, is given by $\tilde\delta_X^{(CN)}=\tilde\delta_X^{(CS)}+\frac{\tilde\vartheta^{CDM} ac}{H|\boldsymbol{\kappa}|^2}\partial_{\bar{t}}\log\langle X\rangle$, where CN and CS refer to conformal Newtonian and comoving synchronous gauges, respectively. \cite[See][for a derivation.]{Ma_1995} The simplifying assumption that the Lyman limit intensity fluctuation is the same as the integrated intensity fluctuation is gauge sensitive, ie choosing $\tilde\delta_{I_L}^{(CS)}=\tilde\delta_{f}^{(CS)}$ is transformed appropriately as $\tilde\delta_{I_L}^{(CN)}=\tilde\delta_{f}^{(CN)}+\frac{\tilde\vartheta^{CDM} ac}{H|\boldsymbol{\kappa}|^2}\partial_{\bar{t}}\log\zeta$. Furthermore, the scale-independent local bias coefficients are most naturally defined in the comoving synchronous gauge. Therefore, in numerical calculations the source fluctuations defined in the Newtonian gauge above must be built from the synchronous gauge, the bias applied and then transformed appropriately. The emissivity fluctuation contains the following correction,
\begin{equation}
    \tilde\delta_{j}^{CN}=\tilde\delta_{j}^{CS}+\frac{\tilde\vartheta^{CDM} ac}{H|\boldsymbol{\kappa}|^2}\partial_{\bar{t}}\log\left[\phi(\chi+\zeta)\langle f\rangle H\right].
\end{equation}

The absorption fluctuations obey $\tilde{\delta} \chi=\chi\left(b_{\chi, \delta} \tilde{\delta}+b_{\chi, \Gamma} \tilde{\delta}_{\Gamma}\right)$ in the comoving synchronous gauge, therefore, in the conformal Newtonian gauge they may be built from
\begin{equation}
\begin{aligned}
\tilde{\delta} \chi^{(CN)}&=\chi b_{\chi, \delta} \tilde{\delta}^{(CS)}+\frac{\chi\tilde\vartheta^{CDM} ac}{H|\boldsymbol{\kappa}|^2}\partial_{\bar{t}}\log(\chi H)+\chi b_{\chi, \Gamma} \left(\tilde{\delta}^{(CN)}_{\Gamma}-\frac{\tilde\vartheta^{CDM} ac}{H|\boldsymbol{\kappa}|^2}\partial_{\bar{t}}\log\langle f \rangle\right).
\end{aligned}
\end{equation}
We have defined the ionizing feedback term $\tilde\delta_\Gamma^{(CN)}$, for which the solution is sought, directly in the conformal Newtonian gauge. We appropriately absorb the slicing corrections to the emissivity and absorption fluctuations into the conformal Newtonian effective source term, $\tilde\delta_s$. Projection against spherical-harmonics captures the following angular hierarchy for the Fourier modes

\begin{equation}
\begin{aligned}
\partial_{\bar{t}} \tilde{\delta}_f^{\ell m}&+\phi(\chi+\zeta)\tilde{\delta}_f^{\ell m} -\delta_{0 \ell} \delta_{0 m} \sqrt{4\pi}\Big[\partial_{\bar{t}}\tilde{\Phi}\zeta-\frac{c\tilde\vartheta\zeta}{3Ha}-\frac{\tilde\vartheta^{CDM} ac}{H|\boldsymbol{\kappa}|^2}\partial_{\bar{t}}\zeta\Big] \\
&+ \sqrt{\frac{4\pi}{3}}\frac{i\kappa}{a}\delta_{1\ell} \delta_{0 m} \left(\frac{a c}{H\kappa^2}\partial_{\bar{t}}\tilde{\vartheta}-\tilde\Psi\right)\zeta+\delta_{2\ell} \delta_{0 m}\sqrt{\frac{16\pi}{45}}\frac{c}{Ha}\tilde\vartheta\zeta \\
&- \frac{i\kappa}{a} \Bigg[\sqrt{\frac{(\ell+m)(\ell-m)}{(2 \ell-1)(2 \ell+1)}} \tilde\delta_{f}^{\ell-1, m}+\sqrt{\frac{(\ell+m+1)(\ell-m+1)}{(2 \ell+1)(2 \ell+3)}}\tilde\delta_{f}^{\ell+1, m} \Bigg] \nonumber\\
& =\chi b_{\chi, \Gamma}\left(\tilde{\delta}_{\mathrm{S}}^{\ell m}-\delta_{0 \ell} \delta_{0 m}\tilde{\delta}_{\Gamma}^{00}\right)+\sqrt{4\pi}\delta_{0 \ell} \delta_{0 m} \tilde{\Psi}[\phi(\chi+\zeta)-\chi] \\
&-\sqrt{\frac{4\pi}{3}}\frac{i c}{H \kappa}\delta_{1\ell} \delta_{0 m} \Big\{\tilde{\vartheta}\left[\phi(\chi+\zeta)-\chi\right]+[\mathcal{J}-\phi(\chi+\zeta)]\tilde\vartheta^{bc}\Big\}.
\end{aligned}
\label{eq:NCRelativisticSP}
\end{equation}

We have neglected the gravitational contribution of the UVB and only consider the impact of gravitational fluctuations and peculiar velocities on the UVB. The components we require are described by

\begin{eqnarray}
\label{eq:uvb-grhierarchy}
\begin{aligned}
\partial_{\bar{t}} \tilde{\delta}_f^{0 }&+\phi(\chi+\zeta)\tilde{\delta}_f^{0}- \sqrt{4\pi}\partial_{\bar{t}}\tilde{\Phi}\zeta +\frac{\sqrt{4\pi}}{3}\frac{c}{Ha}\tilde\vartheta\zeta +\frac{\sqrt{4\pi}\tilde\vartheta^{CDM} ac}{H|\boldsymbol{\kappa}|^2}\partial_{\bar{t}}\zeta\nonumber\\
& - i\kappa \tilde\delta_{f}^{1}/(\sqrt{3}a)=\chi b_{\chi, \Gamma}\left(\tilde{\delta}_{\mathrm{S}}^{\ell m}-\tilde{\delta}_{\Gamma}^{00}\right)+\sqrt{4\pi} \tilde{\Psi}\left[\phi(\chi+\zeta)-\chi\right],
     && (\ell=0)
\\[0.8ex]
\partial_{\bar{t}} \tilde{\delta}_f^{1}&+\phi(\chi+\zeta)\tilde{\delta}_f^{1}+ \sqrt{\frac{4\pi}{3}}\frac{i\kappa}{a} \left[\frac{a c}{H\kappa^2}\partial_{\bar{t}}\tilde{\vartheta}-\tilde\Psi\right]\zeta- \frac{i\kappa}{a} \left[\tilde\delta_{f}^{0}/\sqrt{3}+\sqrt{4/15}\,\tilde\delta_{f}^{2}\right] \nonumber =\chi b_{\chi, \Gamma}\tilde{\delta}_{\mathrm{S}}^{1}\\
&-\sqrt{\frac{4\pi}{3}}\frac{i c}{H \kappa} \Big\{\tilde{\vartheta}\left[\phi(\chi+\zeta)-\chi\right]+\left[\mathcal{J}-\phi(\chi+\zeta)\right]\tilde\vartheta^{bc}\Big\},
     && (\ell=1)
\\[0.8ex]
\partial_{\bar{t}} \tilde{\delta}_f^{2}&+\phi(\chi+\zeta)\tilde{\delta}_f^{2}+\sqrt{\frac{16\pi}{45}}\frac{c}{Ha}\tilde\vartheta\zeta- \frac{i\kappa}{a} \Bigg[\sqrt{\frac{4}{15}} \tilde\delta_{f}^{1}+\sqrt{\frac{9}{35}}\tilde\delta_{f}^{3} \Bigg] \nonumber =\chi b_{\chi, \Gamma}\tilde{\delta}_{\mathrm{S}}^{2},
     && (\ell=2)
\\[0.8ex]
\partial_{\bar{t}} \tilde{\delta}_f^{\ell}&+\phi(\chi+\zeta)\tilde{\delta}_f^{\ell}- \frac{i\kappa}{a} \Biggl[\sqrt{\frac{\ell^2}{(2 \ell-1)(2 \ell+1)}} \tilde\delta_{f}^{\ell-1}+\sqrt{\frac{(\ell+1)(\ell+1)}{(2 \ell+1)(2 \ell+3)}}\tilde\delta_{f}^{\ell+1} \Biggr] \nonumber=\chi b_{\chi, \Gamma}\tilde{\delta}_{\mathrm{S}}^{\ell}.
     && (\ell> 2)
\label{eq:NChierarchy}
\end{aligned}
\end{eqnarray}
Here, we have suppressed the azimuthal superscript, choosing $m=0$, and we ultimately solve for the monopole, $(\ell,m)=(0,0$). In practice, we find that the contribution of the baryon-dark matter velocity dispersion at linear order and low redshifts is negligible. The terms proportional to relative velocity introduce fractional corrections of order $|\Delta P_{\Gamma}^{\tilde\vartheta^{bc}}|/P_{\Gamma}^{\rm non- rel.}\sim10^{-5}$ to the non-relativistic calculation, so we may neglect them and $\vartheta^{bc}$ does not need to be distinguished from $\vartheta^{\rm CDM}$ to preserve percent-level accuracy in quantifying clustering corrections. 

\subsection{Comoving synchronous dynamics}

We now formulate a description in the comoving synchronous gauge, 
$$
ds^2 = a^2(\tau)\left[ \,d\tau^2 - \left(\delta_{ij} - h_{ij}(\mathbf{x},\tau)\right) dx^i dx^j \right],
$$
in which the clock perturbations are eliminated and the form of the spatial perturbations are left partially unspecified. The scalar degrees of freedom in space-space perturbations are decomposed into a traceless and trace scalar field contribution in Fourier space,

\begin{equation}
h_{i j}(\boldsymbol{}x, \tau)=-\int d^3 k e^{i \boldsymbol{k} \cdot \boldsymbol{x}}\left[\hat{k}_i \hat{k}_j h(\boldsymbol{k}, \tau)+\left(\hat{k}_i \hat{k}_j-\frac{1}{3} \delta_{i j}\right) 6 \eta(\boldsymbol{k}, \tau)\right].
\end{equation}

In \cite{Ma_1995}, the following mapping between conformal Newtonian scalar mode perturbations and comoving synchronous linear-theory perturbations in $k$-space was derived

\begin{equation}
\begin{aligned}
\Psi(\boldsymbol{k}, \tau) & =\frac{1}{2 k^2}\left\{\ddot{h}(\boldsymbol{k}, \tau)+6 \ddot{\eta}(\boldsymbol{k}, \tau)+\frac{\dot{a}}{a}[\dot{h}(\boldsymbol{k}, \tau)+6 \dot{\eta}(\boldsymbol{k}, \tau)]\right\} \\
\Phi(\boldsymbol{k}, \tau) & =\eta(\boldsymbol{k}, \tau)-\frac{1}{2 k^2} \frac{\dot{a}}{a}[\dot{h}(\boldsymbol{k}, \tau)+6 \dot{\eta}(\boldsymbol{k}, \tau)] .
\end{aligned}
\end{equation}

This dictionary may enforce the constraint that metric fluctuations are sourced by an isotropic stress-energy fluctuation, again eliminating one degree of freedom, by imposing $\Phi=\Psi$. In this gauge the emitters and absorbers have zero peculiar velocity up to the baryon-Cold Dark Matter relative velocity. Given that the relative velocity is gauge-invariant, following the analysis in the conformal Newtonian gauge, we may neglect this. Therefore, the dynamical equation for the frequency-integrated variables in the synchronous gauge simplifies to

\begin{equation}
\frac{1}{c} \frac{\partial f}{\partial t}+\frac{1}{a} \hat{n} \cdot \vec{\nabla}f+\frac{\sigma_L I_{\nu_L}^{\prime}}{h_p}\left[\frac{1}{c} \frac{\dot{a}}{a}-\frac{1}{2c}\frac{\partial h_{ij}}{\partial t}n^in^j\right]
= j^{\prime}- \alpha_{\text {eff }}^{\prime} f.\\
\end{equation}

The equation takes a particularly simple form as the frame that the radiative transfer was formulated in coincides with dark matter geodesics, and we are also here taking the baryons as tracking the dark matter to linear order. Ultimately, the collisional response is identical to the Newtonian (ie non-relativistic) local response, with fluctuation variables reinterpreted on the specified foliation. In Fourier space, we obtain the following linearised description

\begin{eqnarray}
\begin{aligned}
\partial_{\tilde{t}} \tilde{\delta}_f + \phi (\chi+\zeta) \tilde{\delta}_{f} &+ \Bigg[\frac{(\boldsymbol{\kappa} \cdot \hat{\boldsymbol{n}})^2}{|\boldsymbol{\kappa}|^2}(\partial_{\tilde{t}}h+6\partial_{\tilde{t}}\eta)-2\partial_{\tilde{t}}\eta\Bigg] \frac{\zeta}{2} \\
&-\mathrm{i} a^{-1} (\boldsymbol{\kappa} \cdot \hat{\boldsymbol{n}}) \tilde{\delta}_f=\chi b_{\chi, \Gamma}\left(\tilde{\delta}_{\mathrm{S}}-\tilde{\delta}_{\Gamma}\right).
\end{aligned}
\end{eqnarray}

Noting the harmonic decomposition, 
$(\hat{n} \cdot \hat{k})^2=\frac{1}{3}\left[\sqrt{\frac{16\pi}{5}}Y_0^2+\sqrt{4\pi}Y^0_0\right],$ we project the Fourier modes onto spherical harmonic coefficients,

\begin{equation}
\begin{aligned}
\partial_{\bar{t}}\tilde{\delta}_f^{\ell m}
 &+ \frac{\zeta}{2}\,\delta_{0m}\biggl[\frac{\sqrt{4\pi}}{3}\bigl(\partial_{\bar{t}}h+6\partial_{\bar{t}}\eta\bigr)
 \left(\delta_{0\ell}+\tfrac{2}{\sqrt{5}}\,\delta_{2\ell}\right)
 - 2\sqrt{4\pi}\,\delta_{0\ell}\,\partial_{\bar{t}}\eta\biggr]\\
&- \frac{\mathrm{i}\kappa}{a}\Biggl[\sqrt{\frac{(\ell+m)(\ell-m)}{(2\ell-1)(2\ell+1)}}\;\tilde{\delta}_f^{\ell-1,m} + \sqrt{\frac{(\ell+m+1)(\ell-m+1)}{(2\ell+1)(2\ell+3)}}\;\tilde{\delta}_f^{\ell+1,m}\Biggr] \\
&+ \phi\chi\,\tilde{\delta}_f^{\ell m}
 + \phi\zeta\,\tilde{\delta}_{I_L}^{\ell m} 
 = \chi\, b_{\chi,\Gamma}\bigl(\tilde{\delta}_{\mathrm{S}}^{\ell m}
 - \delta_{0\ell}\delta_{0m}\,\tilde{\delta}_{\Gamma}^{00}\bigr),
\end{aligned}
\label{eq:CSRelativisticSP}
\end{equation}
Noting again that as we are interested in solving for $m=0$ we suppress azimuthal mode superscripts, to obtain the final forms we use,

\begin{equation}
\label{eq:uvb-grhierarchy-CS}
\begin{aligned}
\partial_{\bar{t}} \tilde{\delta}_f^{0}
+\phi(\chi + \zeta)\tilde{\delta}_f^{0}
-\frac{i\kappa}{\sqrt{3}a}\tilde{\delta}_f^{1}+\frac{\sqrt{4\pi} \partial_{\bar{t}}h\zeta}{6}
&=
\chi b_{\chi,\Gamma}
\left(
\tilde{\delta}_{\mathrm{S}}^{0}
-\tilde{\delta}_{\Gamma}^{0}
\right),
&& (\ell=0)
\\[0.8ex]
\partial_{\bar{t}} \tilde{\delta}_f^{1}
+\phi(\chi + \zeta)\tilde{\delta}_f^{1}-\frac{i\kappa}{a}
\Bigg[
\frac{1}{\sqrt{3}}\tilde{\delta}_f^{0}
+\sqrt{\frac{4}{15}}\tilde{\delta}_f^{2}
\Bigg]
&=
\chi b_{\chi,\Gamma}\tilde{\delta}_{\mathrm{S}}^{1},
&& (\ell=1)
\\[0.8ex]
\partial_{\bar{t}} \tilde{\delta}_f^{2}
+\phi(\chi + \zeta)\tilde{\delta}_f^{2}
+\frac{\zeta}{2}\frac{\sqrt{16\pi}}{\sqrt{45}}[\partial_{\bar{t}}h+6\partial_{\bar{t}}\eta]
\\
-\frac{i\kappa}{a}
\Bigg[
\sqrt{\frac{4}{15}}\tilde{\delta}_f^{1}
+\sqrt{\frac{9}{35}}\tilde{\delta}_f^{3}
\Bigg]
&=
\chi b_{\chi,\Gamma}\tilde{\delta}_{\mathrm{S}}^{2},
&& (\ell=2)
\\[0.8ex]
\partial_{\bar{t}} \tilde{\delta}_f^{\ell}
+\phi(\chi + \zeta)\tilde{\delta}_f^{\ell}
-\frac{i\kappa}{a}
\Bigg[
\sqrt{\frac{\ell^2}{(2\ell-1)(2\ell+1)}}
\tilde{\delta}_f^{\ell-1}
\\
+\sqrt{\frac{(\ell+1)^2}{(2\ell+1)(2\ell+3)}}
\tilde{\delta}_f^{\ell+1}
\Bigg]&=\chi b_{\chi,\Gamma}\tilde{\delta}_{\mathrm{S}}^{\ell}.\,&& (\ell\geq3)
\end{aligned}
\end{equation}

\begin{figure*}
    \centering
    \includegraphics[width=1\linewidth]{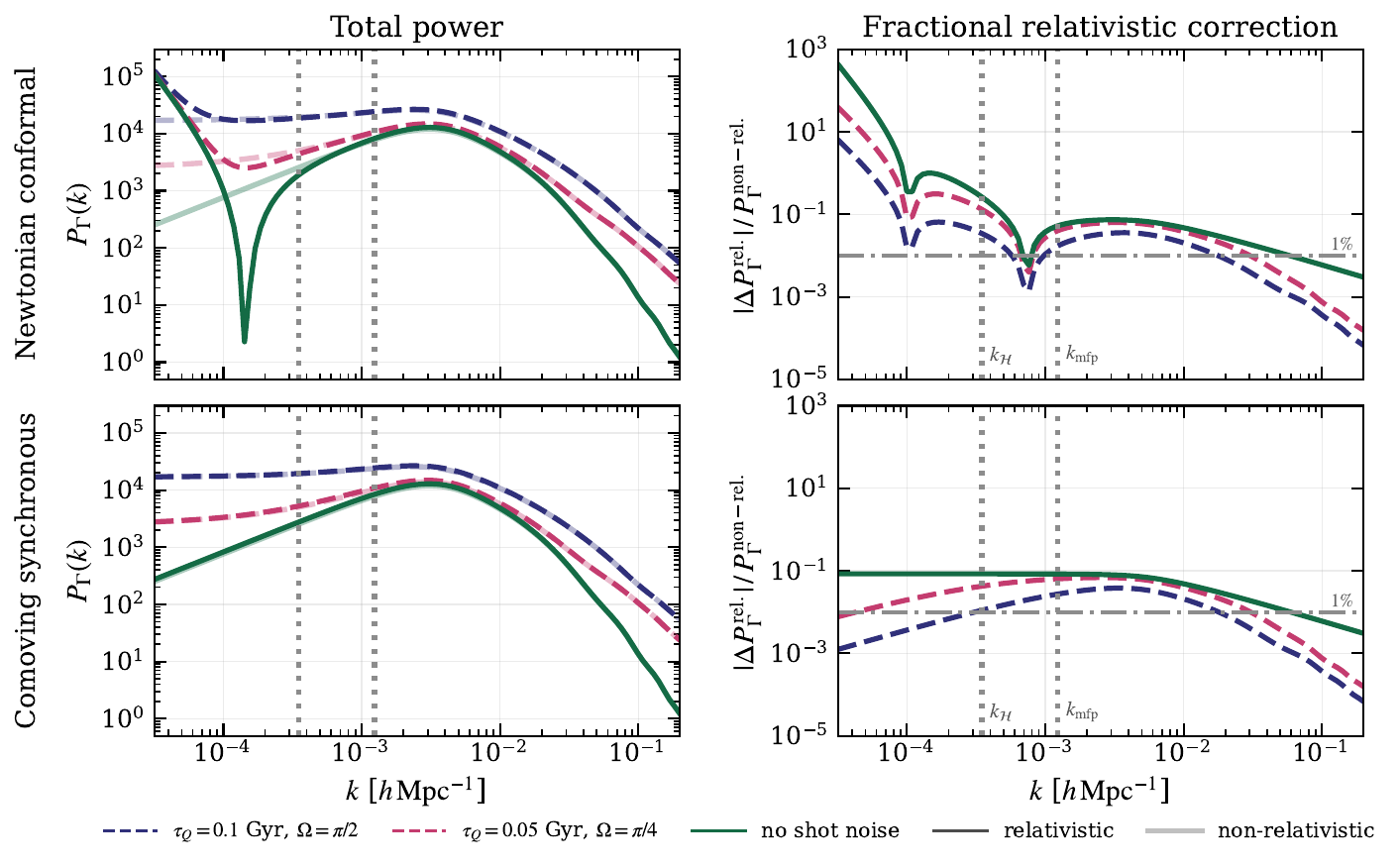}
    \caption{Comoving power spectrum ($\text{h}^{-3} \text{Mpc}^{3}$) of fluctuations in the conformal Newtonian and comoving synchronous gauges of the cosmic photoionization rate as a function of comoving wavenumber at z = 2.3. On the left panels, the bold curves present the total relativistic ionising rate power spectrum while the lighter curves show the corresponding non-relativistic results for two fiducial source models and a third not including the Poisson shot noise fluctuations, equivalent to sources with very short source lifetimes or tight beaming. Calculations in both gauges agree for sub-horizon modes. In the no shot noise case, the Newtonian conformal result diverges due to coordinate artifact behavior on large scales while the comoving synchronous result plateaus near 10$\%$. For reference, wavenumbers corresponding to the photon mean free path and horizon are indicated by the vertical dotted lines.}
    \label{fig:grcorrections}
\end{figure*}

\subsection{Clustering corrections}
Using the equations above we can couple our UVB photon hierarchy to the gravitational dynamics of dark matter as described in \cite{Ma_1995} using the CLASS \cite{lesgourgues2011cosmiclinearanisotropysolving} computation suite to compute the relevant matter and gravitational fluctuation power spectra, under both gauges. The impact of gravitational fluctuations and the discrepancy between foliations is presented in Figure \ref{fig:grcorrections}. We note that in the comoving synchronous gauge the corrections do not exceed the 10 percent level at all scales, and are diluted by the shot noise signal on large scales. In the conformal Newtonian gauge, a coordinate artifact diverges at large scales, whereas in the synchronous gauge the correction plateaus. Both gauges agree across modes well within the horizon, to within 1$\%$ at $z=2.3$ by $k=0.0022$hMpc$^{-1}$ without considering shot-noise, and on slightly larger scales when included. Furthermore, our integrations through either foliation produce power spectra that are consistent up to the relevant time-slicing correction between gauges on all scales presented to within a fractional numerical error below $10^{-3}$.

\section{Emissivity fluctuations}

\label{appendix: Effective Density}

The total emissivity from $N$ anisotropic sources is
\begin{equation}
j(\theta,\phi,t) = \sum_{i=1}^N \frac{L_i\mathcal{S}(t-t_i)}{4\pi(1-\cos\Omega)}f(\alpha_i,\beta_i,\theta,\phi)\delta^3(\boldsymbol{x}-\boldsymbol{x_i}),
\end{equation}
for anisotropic QSO source $i$ with beam direction $(\alpha_i,\beta_i)$ born at time $t_i$ at position $\boldsymbol{x_i}$, and having a luminosity $L_i\times \mathcal{S}(t-t_i)$ at time $t$, where $\mathcal{S}(t-t_i)$ represents a smooth window function with a compact support, normalised to unity at $\mathcal{S}(0)$. The contribution of QSOs to the mean volume emissivity is, in terms of the spherical harmonic components $f_\ell^m$ of $f$,

\begin{equation}
\begin{aligned}
\epsilon_\mathrm{bg}(t)&=\left\langle \int_0^T dt^\prime \int_0^\infty dL L\frac{\mathcal{S}(t-t^\prime)}{1-\cos\Omega}f(\alpha,\beta,\theta,\phi)\Psi(L,t^\prime)\right\rangle_{\alpha,\beta,\theta,\phi}\\
&=\biggl\langle \int_0^T dt^\prime \int_0^\infty\frac{dL L \mathcal{S}(t-t^\prime)}{1-\cos\Omega}\biggl[\int\,\frac{d^2\boldsymbol{\hat n}}{4\pi}\sum_{\ell, m} f_\ell^m(\alpha,\beta)Y_\ell^m(\theta,\phi)\biggr] \Psi(L,t^\prime)\biggr\rangle_{\alpha,\beta}\\
&=\int_0^T dt^\prime \int_0^\infty dL L \frac{\mathcal{S}(t-t^\prime)}{(4\pi)^{1/2}(1-\cos\Omega)}f_0\Psi(L,t^\prime)\\
&=\int_0^T dt^\prime \int_0^\infty dL L \mathcal{S}(t-t^\prime)\Psi(L,t^\prime)
\end{aligned}
\end{equation}
for the isotropic birth rate function $\Psi(L,t)$. The spherical harmonic components of the fluctuation $\delta_\epsilon=\epsilon/\epsilon_\mathrm{bg}-1$ in the volume emissivity $\epsilon=4\pi j$ from $N$ specific sources in a volume $V_u$ are given by
%The factor $(1-\cos\Omega)$ may be absorbed into the intrinsic luminosity function to obtain the observed luminosity function.
\begin{equation}
\begin{aligned}
\delta_\epsilon^{\ell m}(\boldsymbol{x},t)&= \frac{1}{\epsilon_\mathrm{bg}(t)V_u}\int\,d^2\boldsymbol{\hat n} Y^{*m}_\ell(\theta)\sum_{i=1}^N \frac{L_i\mathcal{S}(t-t_i)}{1-\cos\Omega}\\
&\times f(\alpha_i,\beta_i,\theta,\phi)\delta^3(\boldsymbol{x}-\boldsymbol{x_i})-(4\pi)^{1/2}\delta_{\ell, 0}\\
&=\frac{1}{\epsilon_\mathrm{bg}(t)V_u}\sum_{i=1}^N \frac{L_i\mathcal{S}(t-t_i)}{1-\cos\Omega}f_\ell^m(\alpha_i,\beta_i)\delta^3(\boldsymbol{x}-\boldsymbol{x_i})\\
&-(4\pi)^{1/2}\delta_{\ell, 0},
\end{aligned}
\end{equation}
where $\delta_{\ell, 0}$ is a Kronecker delta.

The Fourier components are, for $\vert\boldsymbol{k}\vert>0$,
\begin{equation}
    \hat\delta_\epsilon^{\ell m}(\boldsymbol{k},t)=\frac{1}{\epsilon_\mathrm{bg}(t)V_u}\sum_{i=1}^N \frac{L_i\mathcal{S}(t-t_i)}{1-\cos\Omega}f_\ell^m(\alpha_i,\beta_i)e^{i\boldsymbol{k}\cdot\boldsymbol{x_i}}.
\end{equation}
Inserting this into Eq.~(\ref{eq:Pksh}) gives
\begin{equation}
\begin{aligned}
    &\epsilon_\mathrm{bg}(t)\epsilon_\mathrm{bg}(t^\prime)V_u^2\left\langle \tilde\delta_\epsilon^{\ell m}(\boldsymbol{k}, t)\tilde\delta_\epsilon^{* \ell m}(\boldsymbol{k}, t^\prime)\right\rangle_{(\alpha, \beta)} \\
    &=\frac{1}{(4\pi)^N}\int \prod_{i^\prime=1}^N d^2\boldsymbol{\hat n}_{\alpha_{i^\prime},\beta_{i^\prime}} \sum_{i=1}^N\frac{L_i^2\mathcal{S}(t-t_i)\mathcal{S}(t^\prime-t_i)}{(1-\cos\Omega)^2}\left\vert f_\ell^m(\alpha_i,\beta_i)\right\vert^2 \\
    & +\frac{1}{(4\pi)^N}\int \prod_{i^{\prime\prime}=1}^N d^2\boldsymbol{\hat n}_{\alpha_{i^{\prime\prime}},\beta_{i^{\prime\prime}}}\sum_{i=1}^N\sum_{i^\prime\neq i}\frac{L_i L_{i^\prime}\mathcal{S}(t-t_i)\mathcal{S}(t^\prime-t_{i^\prime})}{(1-\cos\Omega)^2}\\
    &\times f_\ell^m(\alpha_i,\beta_i)f_\ell^{* m}(\alpha_{i^\prime},\beta_{i^\prime})e^{i\boldsymbol{k}\cdot(\boldsymbol{x}_i-\boldsymbol{x}_{i^\prime})} \\
    &= \sum_{i=1}^N\frac{L_i^2\mathcal{S}(t-t_i)\mathcal{S}(t^\prime-t_i)}{(1-\cos\Omega)^2}\frac{1}{4\pi}\int d^2\boldsymbol{\hat n}_{\alpha_i, \beta_i}\left\vert f_\ell^m(\alpha_i, \beta_i)\right\vert^2\\
    & +\sum_{i=1}^N\sum_{i^\prime\neq i}\frac{L_i L_{i^\prime}\mathcal{S}(t-t_i)\mathcal{S}(t^\prime-t_{i^\prime})}{(1-\cos\Omega)^2}e^{i\boldsymbol{k}\cdot(\boldsymbol{x}_i-\boldsymbol{x}_{i^\prime})} \\
    & \times \frac{1}{(4\pi)^2}\int d^2\boldsymbol{\hat n}_{\alpha_i,\beta_i} \int d^2\boldsymbol{\hat n}_{\alpha_{i^\prime},\beta_{i^\prime}} f_\ell^m(\alpha_i,\beta_i)f_\ell^{* m}(\alpha_{i^\prime},\beta_{i^\prime}).
    \label{eq:Pelm}
\end{aligned}
\end{equation}

The $f_{\ell}^m$ angle averages may be expressed in terms of the $f_\ell = (J_\ell/J)$ values in Eq.~(\ref{eq:Jl}) as follows. Let $\boldsymbol{R}$ represent a rotation between the coordinate system $(\theta, \phi)$ of a QSO with beam direction $\theta=0$ and the reference coordinate system $(\theta^\prime, \phi^\prime)$ in which the $f_\ell^m$ values are defined. Let $(\alpha, \beta)$ denote the rotation between the two systems. The spherical harmonic functions in the two coordinate systems are related through the rotation matrix $D^\ell_{m m^\prime}(\boldsymbol{R})$ by
\begin{equation}
Y_\ell^m(\theta^\prime,\phi^\prime) = \sum_{m^\prime=-\ell}^\ell D^{* \ell}_{m m^\prime}(\boldsymbol{R})Y_\ell^{m^\prime}(\theta,\phi).
\end{equation}
Then,
\begin{equation}
\begin{aligned}
f_\ell^m(\alpha,\beta) &= \int\,d^2\boldsymbol{\hat n}^\prime\,f^\prime(\theta^\prime,\phi^\prime)Y_\ell^{* m}(\theta^\prime, \phi^\prime)\\
&=\int\,d^2\boldsymbol{\hat n}^\prime\,f^\prime(\theta^\prime,\phi^\prime)\sum_{m^\prime=-\ell}^\ell D^{\ell}_{m m^\prime}(\boldsymbol{R})Y_\ell^{* m^\prime}(\theta,\phi)\\
&=\sum_{m^\prime=-\ell}^\ell D^{\ell}_{m m^\prime}(\boldsymbol{R})\int\,d^2\boldsymbol{\hat n}f(\theta,\phi)Y_\ell^{* m^\prime}(\theta,\phi)\\
&=\sum_{m^\prime=-\ell}^\ell D^{\ell}_{m m^\prime}(\boldsymbol{R})f_\ell\delta_{m^\prime, 0}=D^{\ell}_{m 0}(\boldsymbol{R})f_\ell,
\end{aligned}
\end{equation}
where, noting that under the rotation $\boldsymbol{R}$ carrying $(\theta, \phi)$ to $(\theta^\prime, \phi^\prime)$, $f^\prime(\theta^\prime, \phi^\prime)=f(\theta, \phi)$, and that the integrals are carried out over the full sky, so that $d^2\boldsymbol{\hat n}^\prime f^\prime(\theta^\prime, \phi^\prime)$ is replaced by $d^2\boldsymbol{\hat n}f(\theta,\phi)$. Using
\begin{equation}
D^\ell_{m 0}(\boldsymbol{R})=\left(\frac{4\pi}{2\ell+1}\right)^{1/2}Y_\ell^{* m}(\alpha,\beta)
\end{equation}
it follows that
\begin{equation}
\left\langle f_\ell^m(\alpha,\beta)\right\rangle_{\alpha, \beta}=(4\pi)^{1/2} Y_0^{*0}f_0=f_0,
\end{equation}
for $\ell=0$ and 0 for $\ell > 0$. The average of the product $f_\ell^m f_\ell^{* m}$ is then,

\begin{equation}
\begin{aligned}
\left\langle f_\ell^m f_\ell^{* m}\right\rangle_{\alpha, \beta}\ &= \frac{4\pi}{2\ell+1}f_\ell f_\ell^* \frac{1}{4\pi}\int\, d^2 \boldsymbol{\hat n}_{\alpha, \beta}Y_\ell^m(\alpha, \beta)Y_\ell^{* m}(\alpha, \beta) \\ 
&= \frac{1}{2\ell+1}f_\ell f_\ell^*.
\end{aligned}
\end{equation}
Inserting these into Eq.~(\ref{eq:Pelm}) gives the orientation averaged angular correlations,
\begin{eqnarray}
\begin{aligned}
 \epsilon_\mathrm{bg}(t)\epsilon_\mathrm{bg}(t^\prime)V_u^2\left\langle \tilde\delta_\epsilon^{\ell m}(\boldsymbol{k}, t)\tilde\delta_\epsilon^{* \ell m}(\boldsymbol{k}, t^\prime)\right\rangle_{(\alpha, \beta)}&=\sum_{i=1}^N\frac{L_i^2\mathcal{S}(t-t_i)\mathcal{S}(t^\prime-t_i)}{(1-\cos\Omega)^2}\frac{1}{2\ell+1}\left\vert f_\ell\right\vert^2\\
&+\sum_{i=1}^N\sum_{i^\prime\neq i}\frac{L_iL_{i^\prime}\mathcal{S}(t-t_i)\mathcal{S}(t^\prime-t_{i^\prime})}{(1-\cos\Omega)^2}\left\vert f_0\right\vert^2\delta_{\ell, 0}.\nonumber
 \label{eq:Pel}
\end{aligned}
\end{eqnarray}
This defines our statistic of interest, which we would like to average over different source configurations and the total number of sources created within volume $V_u$ and time interval T, conditional on some realization of the source creation distribution, which we also ensemble average. Such a procedure follows for a statistic X by calculating the expectation value as $\langle X\rangle = \langle \mathbb{E}_{p(N|\Psi)}[\prod_{j=1}^{N}\int d\mu_j p(\mu_j)X] \rangle$. Here the local probability measure for forming objects with luminosity in $(L, L+dL)$ in time interval $(t, t+dt)$ given by $dLdt\Psi(L,t)V_u$ is  $p(\boldsymbol{x}, L, t) d^3 x d L d t=\bar{N}^{-1} \Psi(\boldsymbol{x}, L, t) d^3 x d L d t$ and the conditional count is drawn from a Poisson distribution:\ $N\sim Po(\bar N|\Psi)$. The ensemble average of our emissivity statistic of interest is then

\begin{equation}
\begin{aligned}
&\epsilon_{b_g}(t)\epsilon_{b_g}\left(t^{\prime}\right) V_u^2\left\langle\bar{\delta}_{\epsilon}^{\ell m}(\boldsymbol{k}, t) \tilde{\delta}_{\epsilon}^{\ell m*}\left(\boldsymbol{k}^{\prime}, t^{\prime}\right)\right\rangle\\ 
&=\left\langle\biggl\langle \frac{1}{\bar{N}^N[\Psi]}\prod_{j=1}^N\int_0^T d t_j \int_0^{\infty} d L_j \int_{V_u} d^3 x_j \Psi\left(\boldsymbol{x}_j, L_j, t_j\right)\right.\\\ 
&\times\left.\langle\tilde{\delta}_{\epsilon}^{\ell m}(\boldsymbol{k}, t) \tilde{\delta}_{\epsilon}^{\ell m *}\left(\boldsymbol{k}^{\prime}, t^{\prime}\right)\rangle_{\alpha,\beta}\biggr\rangle_{P(N|\Psi)}\right\rangle_\Psi \\
&= \Biggl\langle\biggl\langle\frac{N}{\bar{N}[\Psi]} \int_0^T d t^{\prime\prime} \int_0^{\infty} d L L^2\mathcal{S}\left(t-t^{\prime\prime}\right) \mathcal{S}\left(t^{\prime}-t^{\prime\prime}\right) \\
&\times\frac{|f_{\ell}|^2}{(2\ell+1)}\frac{1}{(1-\cos{\Omega})^2}\int_{V_u} d^3 x {\Psi}\left(x,L, t^{\prime\prime}\right) e^{i\left(\boldsymbol{k}-\boldsymbol{k}^{\prime}\right) \cdot \boldsymbol{x}}\\
& +\frac{N(N-1)}{\bar{N}^2[\Psi]}\frac{|f_{0}|^2\delta^D_{\ell,0}}{(1-\cos{\Omega})^2}\int_0^T d t_i \int_0^{\infty} d L_i L_i\mathcal{S}\left(t-t_i\right) \\
&\times\int_0^T d t_{i^{\prime}}\int_0^{\infty} d L_{i^{\prime}} L_{i^{\prime}}\mathcal{S}\left(t^{\prime}-t_{i^{\prime}}\right)\int_{V_u} d^3 \boldsymbol{x}_i \int_{V_u} d^3 \boldsymbol{x}_{i^{\prime}} \\
&\times \left\langle\Psi\left(\boldsymbol{x}_i, L_i, t_i\right) \Psi\left(\boldsymbol{x}_{i^{\prime}}, L_{i^{\prime}}, t_{i^{\prime}}\right)\right\rangle e^{i\left(\boldsymbol{k}\cdot\boldsymbol{x}_i-\boldsymbol{k}^{\prime} \cdot \boldsymbol{x}_{i^{\prime}}\right)}\biggr\rangle_{P(N|\Psi)}\Biggr\rangle_\Psi \\
&=\int_0^T d t^{\prime\prime} \int_0^{\infty} d L L^2\mathcal{S}\left(t-t^{\prime\prime}\right) \mathcal{S}\left(t^{\prime}-t^{\prime\prime}\right) \\
&\times\frac{|f_{\ell}|^2}{(2\ell+1)}\frac{1}{(1-\cos{\Omega})^2}\int_{V_u} d^3 x \langle{\Psi}\left(x,L, t^{\prime\prime}\right)\rangle e^{i\left(\boldsymbol{k}-\boldsymbol{k}^{\prime}\right) \cdot \boldsymbol{x}}\\
& +\frac{|f_{0}|^2\delta^D_{\ell,0}}{(1-\cos{\Omega})^2}\int_0^T d t_i \int_0^{\infty} d L_i L_i\mathcal{S}\left(t-t_i\right) \\
&\times\int_0^T d t_{i^{\prime}}\int_0^{\infty} d L_{i^{\prime}} L_{i^{\prime}}\mathcal{S}\left(t^{\prime}-t_{i^{\prime}}\right)\int_{V_u} d^3 \boldsymbol{x}_i \int_{V_u} d^3 \boldsymbol{x}_{i^{\prime}} \\
& \times \left\langle\Psi\left(\boldsymbol{x}_i, L_i, t_i\right) \Psi\left(\boldsymbol{x}_{i^{\prime}}, L_{i^{\prime}}, t_{i^{\prime}}\right)\right\rangle e^{i\left(\boldsymbol{k}\cdot\boldsymbol{x}_i-\boldsymbol{k}^{\prime} \cdot \boldsymbol{x}_{i^{\prime}}\right)}.\\
\end{aligned}
\end{equation}

The sequence has been split between self-correlations and distinct pair correlations, before computing the Poisson average of coefficients $N(N-1)$ and $N$, given by $\bar N^2$ and $\bar N$ respectively. Finally, we have swapped the ensemble average over $\Psi$ for a volume average, taking the box size to be very large. As in MM19, we have  
assumed the source creation density traces the dark matter the same way as the source luminosity density
for the source creation moment $\langle \Psi_1 \Psi_2\rangle$. This implicitly assumes the source creation function shares the same bias as the sources, neglecting any motion of the sources after their creation. The resulting emissivity power spectrum is

\begin{equation}
    V_u\left\langle \tilde\delta_\epsilon^{\ell m}(\boldsymbol{k}, t)\tilde\delta_\epsilon^{* \ell m}(\boldsymbol{k}, t^\prime)\right\rangle_{(\alpha, \beta)}=\frac{1}{n_\mathrm{eff, Q}(t, t^\prime)}\frac{4\pi}{2\ell+1}\left(\frac{f_\ell}{f_0}\right)^2\nonumber+4\pi D(t)D(t^\prime)b(t)b(t^\prime)P_\mathrm{init}(k)\delta_{\ell, 0},
    \label{eq:Pelavg}
\end{equation}
where,

\begin{equation}
\begin{aligned}
\frac{1}{n_{\mathrm{eff, Q }}\left(t, t^{\prime}\right)}= & \frac{\int_0^{\infty} \mathrm{d} L L^2\mathfrak{\Xi}_s(L,t,t')}{\left[\int_0^{\infty} \mathrm{d} L L \Phi_Q(L, t)\right]\left[\int_0^{\infty} \mathrm{d} L L \Phi_Q\left(L, t^{\prime}\right)\right]} .
\end{aligned}
\label{eq:neffQ}
\end{equation}
Here, we have introduced a source lifetime kernel $\mathfrak{\Xi}_s(L,t,t')$ defined for an arbitrary source emission history $\mathcal{S}_s$ associated with the source $s$ population,

\begin{equation}
\begin{aligned}
\mathfrak{\Xi}_s(L,t,t')& = \int \mathrm{d}t^{\prime\prime} \mathcal{S}_s(L, t-t^{\prime\prime})\mathcal{S}_s(L, t^\prime-t^{\prime\prime})\Psi(L,t'')\\
&=\int \mathrm{d}t^{\prime\prime} \Pi(\tau_s, t-t^{\prime\prime})\Pi(\tau_s, t^\prime-t^{\prime\prime})\Phi_s(L,t'')\tau_s(L)^{-1}.
\label{eq:memorykernel}
\end{aligned}
\end{equation}
The last expression makes several simplifying assumptions in order to relate it to the source luminosity function $\Phi_s(L,t)$. In general, the relation between the luminosity function and birthrate function is non-trivial, as sources born at different times with different luminosities may have the same luminosity at a later time. Following MM19, we make the assumption that an individual source turns on and off like a light-bulb of fixed luminosity $L$ over a fixed time interval of width $\tau_s(L)$:\ $\mathcal{S}_s(L,t-t^\prime)=\Pi(\tau_s,t-t^\prime)$, where $\Pi(\tau_s, t-t^\prime)=1$ for $0 < t-t^\prime < \tau_s(L)$ and vanishes otherwise, so
\begin{equation}
\tau_s(L) = \int \mathrm{d}t^\prime\mathcal{S}_s(L, t-t^\prime).
\end{equation}
We make the further assumption that $\Psi$ negligibly evolves over a time interval $\tau_s(L)$, so that $\Psi(L,t)\simeq\Phi(L,t)/\tau_s(L)$. (In general, $\tau_s$ could depend on both source luminosity and time.) Finally, we shall assume the lifetimes are not luminosity-dependent, $\tau_s(L)=\tau_s$.

In Eq.~(\ref{eq:neffQ}), $\Phi_Q$ is the actual luminosity function of the QSOs, not the observed luminosity function $\Phi_{Q, \mathrm{obs}}$. In the presence of beaming, they differ both because the inferred observed luminosity is $L_\mathrm{obs}=L/(1-\cos\Omega)$ and because the observed luminosity function misses a fraction $(1-\cos\Omega)$ of sources because of beaming. Then,
\begin{equation}
dL\Phi_Q(L)=dL_\mathrm{obs}\Phi_{Q, \mathrm{obs}}(L_\mathrm{obs})/(1-\cos\Omega). 
\end{equation}
This gives,
\begin{eqnarray}
%\begin{aligned}
\int dL L \Phi_Q(L)&=&\int dL_\mathrm{obs} L_\mathrm{obs}(1-\cos\Omega)\frac{\Phi_{Q, \mathrm{obs}}(L_\mathrm{obs})}{1-\cos\Omega}\nonumber\\
&=&\int dL_\mathrm{obs} L_\mathrm{obs}\Phi_{Q, \mathrm{obs}}(L_\mathrm{obs})\\
&=&\int dL L\Phi_{Q, \mathrm{obs}}(L),\nonumber
%\end{aligned}
\end{eqnarray}
after replacing the dummy integration variable $L_\mathrm{obs}$ by $L$. By contrast, 
\begin{eqnarray}
%\begin{aligned}
\int dL L^2 \Phi_Q(L)&=&\int dL_\mathrm{obs} L_\mathrm{obs}^2(1-\cos\Omega)^2\frac{\Phi_{Q, \mathrm{obs}}(L_\mathrm{obs})}{1-\cos\Omega}\nonumber\\
&=&\int dL_\mathrm{obs} L_\mathrm{obs}^2(1-\cos\Omega)\Phi_{Q, \mathrm{obs}}(L_\mathrm{obs})\nonumber\\
&=&\int dL L^2(1-\cos\Omega)\Phi_{Q, \mathrm{obs}}(L).
%\end{aligned}
\end{eqnarray}

Summing over $\ell$ and $m$, and noting that the right hand side of Eq.~(\ref{eq:Pelavg}) is independent of $m$ so that each $\ell$ term occurs $2\ell+1$ times, allows us to express the result for $P_\epsilon(k,t,t^\prime)$ for mixed sources as

\begin{equation}
 \frac{V_u}{4\pi}\left\langle\tilde{\delta}_\epsilon^{\ell}(\boldsymbol{k}, t) \tilde{\delta}_\epsilon^{*\ell}\left(\boldsymbol{k}, t^{\prime}\right)\right\rangle= \frac{1}{\bar{n}_\ell\left(t, t^{\prime}\right)} \nonumber +\frac{1}{\epsilon_{\mathrm{bg}}(t) \epsilon_{\mathrm{bg}}\left(t^{\prime}\right)} \sum_{i, j \in \mathrm{q}, \mathrm{g}} \epsilon_{\mathrm{bg}}^{(i)}(t) \epsilon_{\mathrm{bg}}^{(j)}\left(t^{\prime}\right) P_{i j}\left(k, t, t^{\prime}\right)\delta_{\ell,0},
\end{equation}
where
\begin{equation}
\begin{aligned}
\frac{1}{\bar{n}_\ell\left(t, t^{\prime}\right)}&=  \frac{1}{\left[\int_0^{\infty} \mathrm{d} L L \Phi(L, t)\right]\left[\int_0^{\infty} \mathrm{d} L L \Phi\left(L, t^{\prime}\right)\right]} \\
& \times\Biggl[\int_0^{\infty} \mathrm{d} L L^2 \mathfrak{\Xi}_a(L,t,t')\frac{(1-\cos\Omega)}{2\ell+1}\left(\frac{f_\ell}{f_0}\right)^2\\
& +\int_0^{\infty} \mathrm{d} L L^2 \mathfrak{\Xi}_b(L,t,t')\delta_{\ell, 0}\Biggr].
\end{aligned}
\end{equation}

The slowly-evolving, constant brightness and fixed lifetime approximations we have adopted yield the following covariance structure in the limit that $\tau_S|\dot{\Phi}| \ll \Phi$, as used in our numerical calculations,

\begin{equation}
\begin{aligned}
\mathfrak{\Xi}_s(L,t,t')
=(1 / 2)\left[\Phi_s(L, t)+\Phi_s\left(L, t^{\prime}\right)\right]  \operatorname{Max}\left[0,\left(1-\frac{\left|t-t^{\prime}\right|}{\tau_{S}}\right)\right].
\label{eq:snapshotcovariance}
\end{aligned}
\end{equation}
We have compared this to a model where the observed equal-time luminosity function is held fixed for constant brightness sources with shared lifetime. The difference in unequal time correlations from solving eq. (\ref{eq:memorykernel}) exactly with $\Phi(L , t)=\int_{t-\tau_Q}^t \Psi\left(L, t^{\prime \prime}\right) d t^{\prime \prime}$, changes $P_{\Gamma}^{SN}$ by at most 8$\%$ for $\tau_Q\leq1$Gyr and 1$\%$ for $\tau_Q\leq0.1$Gyr. However, this requires allowing for negative birthrates in regimes where at fixed luminosity the number of active quasars needs to drop faster than the turn-off time of existing quasars can supply. Therefore, we apply eq. (\ref{eq:snapshotcovariance}) directly, including for long-lived sources and avoid solving eq. (\ref{eq:memorykernel}) for $\Psi(L,t)=\Phi(L,t)/\tau_s(L)$ which will not reproduce the observed luminosity function for long lived sources. Ultimately, modeling correlations induced by long-lived sources depends on birth-history modeling to the few percent level; we note that the framework may facilitate more detailed source evolution models in future efforts to constrain the detailed emission character of UVB sources.

\section{Asymptotic analysis}
\subsection{Quasi-static transport for anisotropic sources}
\label{appendix: SS anisotropic Asymptotic}
%\subsubsection{Large scale behavior ($\kappa \ll 1$)}
As all off-diagonal elements of $\psi$ (Eq.~[\ref{eq:psi}]) are linearly proportional to $\kappa$, for $\kappa\ll1$ we may perturbatively expand $\psi^{-1}$ as a Neumann series and explicitly compute to arbitrary order in $\kappa$ a closed form expression for $\delta_{\Gamma}$. First, we note that $\hat{\bm{\psi}}$ may be expressed as the difference between a diagonal attenuation matrix $\hat{\bm{\mathcal{D}}}$ and an off-diagonal  streaming matrix $\hat{\bm{\mathcal{\vartheta}}}$, linear in the small parameter $\kappa$,

\begin{equation}
  \Ps = \Dop - \Th.
\end{equation}
Since $\Th = \mathcal{O}(\kappa)$, we expand the inverse as a series,
\begin{align}
  \Ps^{-1} &= \sum_{n=0}^{\infty}\left(\Dop^{-1}\Th\right)^{n}\Dop^{-1} \nonumber\\
  &= \Dop^{-1} + \Dop^{-1}\Th\Dop^{-1}
     + \Dop^{-1}\Th\Dop^{-1}\Th\Dop^{-1} + \mathcal{O}(\kappa^{3}).
\end{align}
Here $\Dop$ is diagonal and $\Th$ is symmetric tridiagonal,
\begin{equation}
  \mathcal{D}_{jk} = \alpha_j\,\delta_{jk}, \qquad
  \vartheta_{jk} = -(\beta_j\,\delta_{k,j+1} + \beta_k\,\delta_{j,k+1}),
\end{equation}
with
\begin{equation}
  \alpha_j =
  \begin{cases}
    b_{\chi,\Gamma}\,\chi + \phi(\chi+\zeta), & j = 1,\\[2pt]
    \phi(\chi+\zeta), & j \geq 2,
  \end{cases} \quad 
    \beta_j = -\frac{\iu\kappa}{a}\sqrt{\frac{j^{2}}{4j^{2}-1}} .
\end{equation}

Writing $\Ps^{-1} = \sum_n \Ps^{-1(n)}$ with $\Ps^{-1(n)} = \mathcal{O}(\kappa^n)$,

\begin{align}
  \Ps^{-1(0)}_{jk} &= \frac{\delta_{jk}}{\alpha_j}, \\
  \Ps^{-1(1)}_{jk} &= \frac{-(\beta_j\,\delta_{k,j+1} + \beta_k\,\delta_{j,k+1})}{\alpha_j\alpha_k}, \\
  \Ps^{-1(2)}_{jk} &= \frac{\delta_{jk}}{\alpha_j^{2}}
     \left(\frac{\beta_{j-1}^{2}}{\alpha_{j-1}} + \frac{\beta_j^{2}}{\alpha_{j+1}}\right) \quad + \frac{\beta_j\beta_{j+1}\,\delta_{k,j+2} + \beta_k\beta_{k+1}\,\delta_{j,k+2}}
     {\alpha_j\,\alpha_{(j+k)/2}\,\alpha_k} .
\end{align}

Thus, we can apply the above sequence, truncated at second order, to our fiducial emissivity model. This yields the photoionisation rate power to second order in $\kappa$, with errors fourth order in $\kappa$, as

\begin{equation}
V_u\left\langle\delta_{\Gamma} \delta_{\Gamma}^{\dagger}\right\rangle^{\circledast}_{SS} =\frac{(b_{\chi,\Gamma}\chi )^2C_0(k;t,t)}{4 \pi \alpha_1^2}\left(1-\frac{2 \kappa^2}{3 a^2 \alpha_1 \alpha_2}\right)+O\left(\kappa^4\right),
\end{equation}
where for our fiducial source model odd $C_{\ell}$ components, for $V_u{\left\langle\tilde\delta_{s} \tilde\delta_{s}^{\dagger}\right\rangle^{\circledast}}_{SS}^{\ell\ell} =C_{\ell}$, vanish. We find that for the shot-noise entry, the anisotropic (QSO) contribution enters linearly in the covering fraction $(1-\cos\Omega)$. 

 Thus, we note that to leading order, the shot noise contribution to long-wavelength fluctuations is scale-independent and the contribution of any anisotropic source population would be marginalized against the covering-fraction weighted population distribution of beam opening angles.

\subsection{Dynamical transport for anisotropic sources}
\label{appendix: Dynamical Anistropic}

We adopt a similar approach for time-dependent asymptotics, noticing that the scale-invariant component of the system is diagonal and thus may be expanded via convolution with a linear kernel, $\bm{\hat{\mathcal{G}}}(t,t')$,

\begin{equation}
\bm{\hat{\mathcal{G}}}=\operatorname{\bm{Diag}}\left[G_0\left(t, t^{\prime}\right), G\left(t, t^{\prime}\right), \ldots, G\left(t, t^{\prime}\right)\right],
\end{equation}
using the original Green's function (eq. \ref{eqn: Greens Function G}) and additional piece,

\begin{equation}
G_0=\exp \left\{-\int_{\bar{t}^{\prime}}^{\bar{t}} \mathrm{~d} \bar{t}^{\prime \prime}\Big[b_{\chi, \Gamma}\left(\bar{t}^{\prime\prime}\right) \chi\left(\bar{t}^{\prime \prime}\right)+ \phi\left(\bar{t}^{\prime \prime}\right)\left[\chi\left(\bar{t}^{\prime \prime}\right)+\zeta\left(\bar{t}^{\prime \prime}\right)\right]\Big]\right\}.
\end{equation}

Writing out the inversion as an expansion we can look at the first terms,

\begin{equation}
\begin{aligned}
(\hat{\bm{\psi}})^{-1} &  =\sum_{n=0}^{\infty}\left(\bm{\hat{\mathcal{G}}}\circ  \hat{\bm{\mathcal{\vartheta}}}\right)^{\circ n} \bm{\hat{\mathcal{G}}} \circ \\
& \approx \bm{\hat{\mathcal{G}}}\circ+\bm{\hat{\mathcal{G}}}\circ\hat{\bm{\mathcal{\vartheta}}} \bm{\hat{\mathcal{G}}}\circ+\bm{\hat{\mathcal{G}}}\circ\hat{\bm{\mathcal{\vartheta}}} \bm{\hat{\mathcal{G}}}\circ\hat{\bm{\mathcal{\vartheta}}} \bm{\hat{\mathcal{G}}}\circ + \bm{O(\kappa^3)}.
\end{aligned}
\end{equation}

\begin{equation}
\begin{aligned}
\bm{O}(\kappa^0): \hat{\bm{\psi}}^{-1} & \supset 
\bm{\hat{\mathcal{G}}}\circ\\
& =\operatorname{\bm{Diag}}\left(G_{0}(t,t'), G(t,t'), \ldots, G(t,t')\right),\\
\end{aligned}
\end{equation}

\begin{equation}
\begin{aligned}
\bm{O}(\kappa^1):\quad \hat{\bm{\psi}}^{-1} &\supset \bm{\hat{\mathcal{G}}} \circ
\hat{\bm{\vartheta}} \, \bm{\hat{\mathcal{G}}} \circ \\
&= \begin{bmatrix}
 & - \bm{G_0} \circ (\beta_1\bm{G)} \circ & & & \\
-\bm{G} \circ(\beta_1  \bm{G_0}) \circ & & -\bm{G} \circ (\beta_2\bm{G}) \circ & & \\
 & - \bm{G} \circ (\beta_2\bm{G}) \circ & & \ddots & \\
 & & \ddots & & \\
 & & & & 
\end{bmatrix}
\end{aligned}
\end{equation}

It similarly follows that the asymptotic photionization power is insensitive to the higher multipole anisotropic source fluctuations to leading order on asymptotically large scales,

\begin{equation}
V_u\left\langle\delta_{\Gamma}(t) \delta_{\Gamma}^{\dagger}(t')\right\rangle(\kappa\ll1)=  G_0\circ b_{\chi,\Gamma}\chi (t)C_0(k;t,t')b_{\chi,\Gamma}\chi (t')\circ G_0/4\pi
 +\bm{\mathcal{O}}(\kappa^2),
\end{equation}
where $C_0$ is given in the previous subsection.

\section{Ly$\alpha$ linear bias parameters}
\subsection{Matter and peculiar velocity bias factors}

We have adopted scale-independent linear bias parameters for the Lyman-$\alpha$ forest power spectrum response to matter and peculiar velocity fluctuations in the redshift-space mapping. In particular we have used parameters from an EFT analysis based on hydrodynamic simulation fits at redshifts $z=2.8$ and 3.2 \cite{ivanov2024dontmissforesttrees}. For $z=2.3$, our parameters follow the fiducial values presented in \cite{2014MNRAS.442..187G}. The values and sources are listed in Table \ref{tab:b1_beta_nu}. 

\subsection{Ionization rate bias factor}
\label{appendix: b_Gamma}

\begin{figure}
    \centering
    \includegraphics[width=0.6\linewidth]{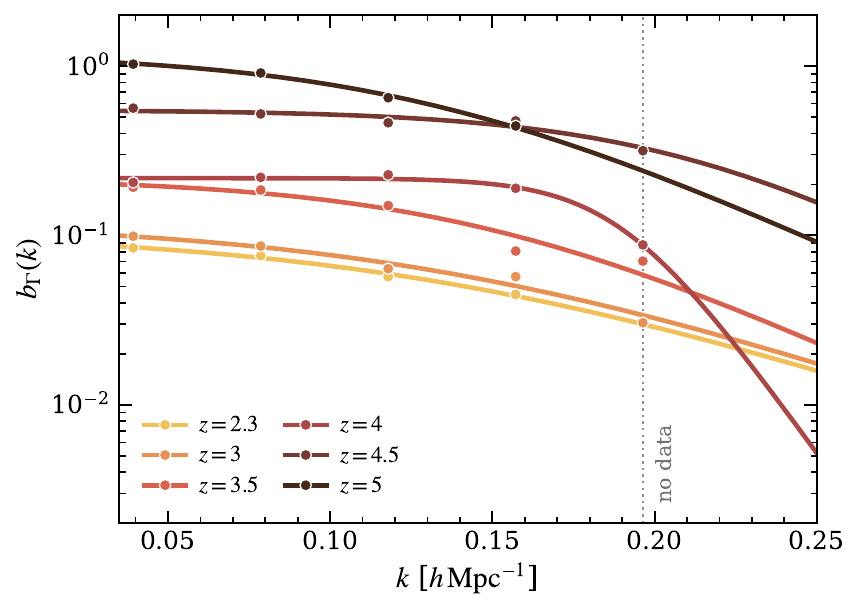}
    \caption{The dependence of the photoionisation rate bias factor $b_\Gamma$ on wavenumber at $z = 2.3$, 3.0, 3.5, 4.0, 4.5 and 5.0. The points are extracted from the Sherwood $\Lambda$CDM simulation in a box of comoving size 160$h^{-1}$Mpc and $2\times2048^3$ dark matter and gas particles. The curves are fits through the points (see text).}
    \label{fig:bGamma}
\end{figure}

The Ly$\alpha$ flux power spectrum is assumed to depend linearly on the photoionisation rate power spectrum for small fluctuations with a coefficient $b_\Gamma$. From Eq.~(\ref{eq:Palpha}),

\begin{equation}
b^2_\Gamma=\frac{\partial P_\alpha(k)}{\partial P_\Gamma(k)}\Bigg\vert_{n_\mathrm{H}, T},
\end{equation}
where the gas density and temperature are held constant. We infer $b_\Gamma$ by adding randomly distributed QSO sources to a $\Lambda$CDM simulation from the Sherwood simulation suite \cite{2017MNRAS.464..897B} with a comoving box size 160$h^{-1}$Mpc and $2\times2048$ dark matter and fluid particles, following the method of \cite{2024MNRAS.535.1035M}.

\begin{table}
    \centering
    \begin{tabular}{|c|c|c|c|}
        \hline
        $z$ & $b_{\Gamma 0}$ & $\alpha$ & $k_0$\\
        \hline
        2.3 & 0.1056 & 14.99 & 0.1345\\
        3.0 & 0.1209 & 15.48 & 0.1353\\
        3.5 & 0.2185 & 21.01 & 0.1485\\
        4.0 & 0.2179 & 61.80 & 0.1899\\
        4.5 & 0.5502 & 24.50 & 0.2124\\
        5.0 & 1.191 & 20.77 & 0.1303\\
        \hline
    \end{tabular}
    \caption{Coefficients of $b_\Gamma$ fit (Eq.~[\ref{eq:bGGfit}]) at different redshifts $z$.}
    \label{tab:bGamma_fit}
\end{table}

We extract the 3D power spectra from the line-of-sight power spectra. Because the sources are randomly distributed, the cross terms between the fluctuations in density and the photoionising background in Eq.~(\ref{eq:Palpha}) vanish. The line-of-sight contribution of the photoionisation rate fluctuations to the line-of-sight Ly$\alpha$ power spectrum is then given by

\begin{equation}
\begin{aligned}
    \Delta P_{\alpha, \mathrm{1D}}(k_z) &= \frac{1}{2\pi}\int_{k_z}^\infty dk\, k [P_{\alpha}(k,\mu_k=1)-P_{\alpha, \mathrm{unif}}(k,\mu_k=1)]\\
    &=\frac{1}{2\pi}\int_{k_z}^\infty dk\, k b^2_\Gamma P_{\Gamma\Gamma}(k),
\end{aligned}
\end{equation}
where $P_{\alpha, \mathrm{unif}}$ is the 3D Ly$\alpha$ flux power spectrum for a spatially uniform photoionization rate and $P_{\Gamma \Gamma}=V_u\langle \delta_\Gamma\delta^\dagger_\Gamma\rangle$ is the photoionization rate power spectrum.

If $b_\Gamma$ were independent of $k$, we could then divide $\Delta P_{\alpha, \mathrm{1D}}$ by the 1D photoionization rate power spectrum to extract $b^2_\Gamma$. In general, however, the integrals must be inverted,

\begin{equation}
    b^2_\Gamma(k) = \frac{d\Delta P_{\alpha, \mathrm{1D}}(k)/dk}{d P_{\Gamma\Gamma, \mathrm{1D}}(k)/dk},
\end{equation}
where $P_{\Gamma\Gamma, \mathrm{1D}}(k)$ is the 1D projected photoionization rate power spectrum. The resulting values for $b_\Gamma$ are shown in Fig.~\ref{fig:bGamma} at $z=2.3$, 3.0, 3.5, 4.0, 4.5 and 5.0. In general, $b_\Gamma$ is found to depend on the wavenumber, although the trend flattens at small $k$. The points are fit by the functional form

\begin{equation}
b_\Gamma = \frac{b_{\Gamma 0}}{\exp\left[\alpha(k-k_0)\right]+1},
\label{eq:bGGfit}
\end{equation}
with the coefficients provided in Table~\ref{tab:bGamma_fit}.

We performed a similar analysis for a 160$h^{-1}$Mpc$/2048^3$ simulation from the Sherwood-Relics suite of simulations \cite{2023MNRAS.519.6162P}. While the characteristics of the photoionization rate are nearly identical, the gas temperatures differ with a consequent small change in the effective optical depths of the spectra. The values for $b_\Gamma$ are found to be about half the size found here. This may be interpreted as an uncertainty in the value, subject to the uncertainty in the effective optical depth and possibly to other characteristics of the IGM. Exploring these dependences is beyond the scope of this work.

\bibliographystyle{JHEP}
\bibliography{ReferencesADS}

@ARTICLE{2025PhRvD.112h3514AarXiv250314739D,
       author = {{Abdul Karim}, M. and {Aguilar}, J. and {Ahlen}, S. and {Allende Prieto}, C. and {Alves}, O. and {Anand}, A. and {Andrade}, U. and {Armengaud}, E. and {Aviles}, A. and {Bailey}, S. and et al.},
        title = "{DESI DR2 results. I. Baryon acoustic oscillations from the Lyman alpha forest}",
      journal = {\prd},
         year = 2025,
        month = oct,
       volume = {112},
       number = {8},
          eid = {083514},
        pages = {083514},
          doi = {10.1103/2wwn-xjm5},
archivePrefix = {arXiv},
       eprint = {2503.14739},
 primaryClass = {astro-ph.CO},
       adsurl = {https://scixplorer.org/abs/2025PhRvD.112h3514A}
}

@ARTICLE{2024AJ....167...62D,
       author = {{DESI Collaboration} and {Adame}, A.~G. and {Aguilar}, J. and {Ahlen}, S. and {Alam}, S. and {Aldering}, G. and {Alexander}, D.~M. and {Alfarsy}, R. and {Allende Prieto}, C. and {Alvarez}, M. and et al.},
        title = "{Validation of the Scientific Program for the Dark Energy Spectroscopic Instrument}",
      journal = {\aj},
         year = 2024,
        month = feb,
       volume = {167},
       number = {2},
          eid = {62},
        pages = {62},
          doi = {10.3847/1538-3881/ad0b08},
archivePrefix = {arXiv},
       eprint = {2306.06307},
 primaryClass = {astro-ph.CO},
       adsurl = {https://scixplorer.org/abs/2024AJ....167...62D}
}

@ARTICLE{Bautista_2017,
       author = {{Bautista}, Julian E. and {Busca}, Nicol{\'a}s G. and {Guy}, Julien and {Rich}, James and {Blomqvist}, Michael and {du Mas des Bourboux}, H{\'e}lion and {Pieri}, Matthew M. and {Font-Ribera}, Andreu and {Bailey}, Stephen and {Delubac}, Timoth{\'e}e and et al.},
        title = "{Measurement of baryon acoustic oscillation correlations at z = 2.3 with SDSS DR12 Ly{\ensuremath{\alpha}}-Forests}",
      journal = {\aap},
         year = 2017,
        month = jun,
       volume = {603},
          eid = {A12},
        pages = {A12},
          doi = {10.1051/0004-6361/201730533},
archivePrefix = {arXiv},
       eprint = {1702.00176},
 primaryClass = {astro-ph.CO},
       adsurl = {https://scixplorer.org/abs/2017A&A...603A..12B}
}

@ARTICLE{2017MNRAS.464..897B,
       author = {{Bolton}, James S. and {Puchwein}, Ewald and {Sijacki}, Debora and {Haehnelt}, Martin G. and {Kim}, Tae-Sun and {Meiksin}, Avery and {Regan}, John A. and {Viel}, Matteo},
        title = "{The Sherwood simulation suite: overview and data comparisons with the Lyman {\ensuremath{\alpha}} forest at redshifts 2 {\ensuremath{\leq}} z {\ensuremath{\leq}} 5}",
      journal = {\mnras},
         year = 2017,
        month = jan,
       volume = {464},
       number = {1},
        pages = {897-914},
          doi = {10.1093/mnras/stw2397},
archivePrefix = {arXiv},
       eprint = {1605.03462},
 primaryClass = {astro-ph.CO},
       adsurl = {https://scixplorer.org/abs/2017MNRAS.464..897B}
}

@ARTICLE{Bouwens_2021,
       author = {{Bouwens}, R.~J. and {Oesch}, P.~A. and {Stefanon}, M. and {Illingworth}, G. and {Labb{\'e}}, I. and {Reddy}, N. and {Atek}, H. and {Montes}, M. and {Naidu}, R. and {Nanayakkara}, T. and et al.},
        title = "{New Determinations of the UV Luminosity Functions from z 9 to 2 Show a Remarkable Consistency with Halo Growth and a Constant Star Formation Efficiency}",
      journal = {\aj},
         year = 2021,
        month = aug,
       volume = {162},
       number = {2},
          eid = {47},
        pages = {47},
          doi = {10.3847/1538-3881/abf83e},
archivePrefix = {arXiv},
       eprint = {2102.07775},
 primaryClass = {astro-ph.GA},
       adsurl = {https://scixplorer.org/abs/2021AJ....162...47B}
}

@ARTICLE{2013ApJ...762...70C,
       author = {{Conroy}, Charlie and {White}, Martin},
        title = "{A Simple Model for Quasar Demographics}",
      journal = {\apj},
         year = 2013,
        month = jan,
       volume = {762},
       number = {2},
          eid = {70},
        pages = {70},
          doi = {10.1088/0004-637X/762/2/70},
       adsurl = {https://ui.adsabs.harvard.edu/abs/2013ApJ...762...70C}
}

@ARTICLE{2004ApJ...610..642C,
       author = {{Croft}, Rupert A.~C.},
        title = "{Ionizing Radiation Fluctuations and Large-Scale Structure in the Ly{\ensuremath{\alpha}} Forest}",
      journal = {\apj},
         year = 2004,
        month = aug,
       volume = {610},
       number = {2},
        pages = {642-662},
          doi = {10.1086/421839},
       adsurl = {https://ui.adsabs.harvard.edu/abs/2004ApJ...610..642C}
}

@ARTICLE{2017A&A...608A.130D,
       author = {{du Mas des Bourboux}, H{\'e}lion and {Le Goff}, Jean-Marc and {Blomqvist}, Michael and {Busca}, Nicol{\'a}s G. and {Guy}, Julien and {Rich}, James and {Y{\`e}che}, Christophe and {Bautista}, Julian E. and {Burtin}, {\'E}tienne and {Dawson}, Kyle S. and {Eisenstein}, Daniel J. and {Font-Ribera}, Andreu and {Kirkby}, David and {Miralda-Escud{\'e}}, Jordi and {Noterdaeme}, Pasquier and {Palanque-Delabrouille}, Nathalie and {P{\^a}ris}, Isabelle and {Petitjean}, Patrick and {P{\'e}rez-R{\`a}fols}, Ignasi and {Pieri}, Matthew M. and {Ross}, Nicholas P. and {Schlegel}, David J. and {Schneider}, Donald P. and {Slosar}, An{\v{z}}e and {Weinberg}, David H. and {Zarrouk}, Pauline},
        title = "{Baryon acoustic oscillations from the complete SDSS-III Ly{\ensuremath{\alpha}}-quasar cross-correlation function at z = 2.4}",
      journal = {\aap},
         year = 2017,
        month = dec,
       volume = {608},
          eid = {A130},
        pages = {A130},
          doi = {10.1051/0004-6361/201731731},
       adsurl = {https://ui.adsabs.harvard.edu/abs/2017A&A...608A.130D}
}

@ARTICLE{2018ApJ...855..131F,
       author = {{Fabbiano}, G. and {Paggi}, A. and {Karovska}, M. and {Elvis}, M. and {Maksym}, W.~P. and {Risaliti}, G. and {Wang}, Junfeng},
        title = "{Deep Chandra Observations of ESO 428-G014. II. Spectral Properties and Morphology of the Large-scale Extended X-Ray Emission}",
      journal = {\apj},
         year = 2018,
        month = mar,
       volume = {855},
       number = {2},
          eid = {131},
        pages = {131},
          doi = {10.3847/1538-4357/aab1f4},
       adsurl = {https://ui.adsabs.harvard.edu/abs/2018ApJ...855..131F}
}

@ARTICLE{2013ApJS..209....1F,
       author = {{Fischer}, T.~C. and {Crenshaw}, D.~M. and {Kraemer}, S.~B. and {Schmitt}, H.~R.},
        title = "{Determining Inclinations of Active Galactic Nuclei via their Narrow-line Region Kinematics. I. Observational Results}",
      journal = {\apjs},
         year = 2013,
        month = nov,
       volume = {209},
       number = {1},
          eid = {1},
        pages = {1},
          doi = {10.1088/0067-0049/209/1/1},
       adsurl = {https://ui.adsabs.harvard.edu/abs/2013ApJS..209....1F}
}

@ARTICLE{2019ApJ...884...19G,
       author = {{Giallongo}, E. and {Grazian}, A. and {Fiore}, F. and {Kodra}, D. and {Urrutia}, T. and {Castellano}, M. and {Cristiani}, S. and {Dickinson}, M. and {Fontana}, A. and {Menci}, N. and {Pentericci}, L. and {Boutsia}, K. and {Newman}, J.~A. and {Puccetti}, S.},
        title = "{Space Densities and Emissivities of Active Galactic Nuclei at z > 4}",
      journal = {\apj},
         year = 2019,
        month = oct,
       volume = {884},
       number = {1},
          eid = {19},
        pages = {19},
          doi = {10.3847/1538-4357/ab39e1},
       adsurl = {https://ui.adsabs.harvard.edu/abs/2019ApJ...884...19G}
}

@ARTICLE{2014MNRAS.442..187G,
       author = {{Gontcho A Gontcho}, Satya and {Miralda-Escud{\'e}}, Jordi and {Busca}, Nicol{\'a}s G.},
        title = "{On the effect of the ionizing background on the Ly{\ensuremath{\alpha}} forest autocorrelation function}",
      journal = {\mnras},
         year = 2014,
        month = jul,
       volume = {442},
       number = {1},
        pages = {187-195},
          doi = {10.1093/mnras/stu860},
       adsurl = {https://ui.adsabs.harvard.edu/abs/2014MNRAS.442..187G}
}

@ARTICLE{2012ApJ...746..125H,
       author = {{Haardt}, Francesco and {Madau}, Piero},
        title = "{Radiative Transfer in a Clumpy Universe. IV. New Synthesis Models of the Cosmic UV/X-Ray Background}",
      journal = {\apj},
         year = 2012,
        month = feb,
       volume = {746},
       number = {2},
          eid = {125},
        pages = {125},
          doi = {10.1088/0004-637X/746/2/125},
       adsurl = {https://ui.adsabs.harvard.edu/abs/2012ApJ...746..125H}
}

@ARTICLE{1998MNRAS.300..817H,
       author = {{Haehnelt}, Martin G. and {Natarajan}, Priyamvada and {Rees}, Martin J.},
        title = "{High-redshift galaxies, their active nuclei and central black holes}",
      journal = {\mnras},
         year = 1998,
        month = nov,
       volume = {300},
       number = {3},
        pages = {817-827},
          doi = {10.1046/j.1365-8711.1998.01951.x},
       adsurl = {https://ui.adsabs.harvard.edu/abs/1998MNRAS.300..817H}
}

@ARTICLE{1998ApJ...503..505H,
       author = {{Haiman}, Zolt{\'a}n and {Loeb}, Abraham},
        title = "{Observational Signatures of the First Quasars}",
      journal = {\apj},
         year = 1998,
        month = aug,
       volume = {503},
       number = {2},
        pages = {505-517},
          doi = {10.1086/306017},
       adsurl = {https://ui.adsabs.harvard.edu/abs/1998ApJ...503..505H}
}

@INPROCEEDINGS{1998ASSL..231..185H,
       author = {{Hamilton}, A.~J.~S.},
        title = "{Linear Redshift Distortions: a Review}",
    booktitle = {The Evolving Universe},
         year = 1998,
       editor = {{Hamilton}, Donald},
       series = {Astrophysics and Space Science Library},
       volume = {231},
        month = jan,
        pages = {185},
          doi = {10.1007/978-94-011-4960-0_17},
       adsurl = {https://ui.adsabs.harvard.edu/abs/1998ASSL..231..185H}
}

@ARTICLE{2026arXiv260916992I,
       author = {{Ir{\v{s}}i{\v{c}}}, Vid and {Meiksin}, Avery},
        title = "{Lyman-$\alpha$ forest 1D flux power spectrum constraints on QSO-assisted reionization models}",
      journal = {arXiv e-prints},
         year = 2026,
        month = sep,
          eid = {arXiv:2609.16992},
        pages = {arXiv:2609.16992},
          doi = {10.48550/arXiv.2609.16992},
archivePrefix = {arXiv},
       eprint = {2609.16992},
 primaryClass = {astro-ph.GA},
       adsurl = {https://scixplorer.org/abs/2026arXiv260916992I}
}

@ARTICLE{ivanov2024dontmissforesttrees,
       author = {{Ivanov}, Mikhail M.},
        title = "{Lyman alpha forest power spectrum in effective field theory}",
      journal = {\prd},
         year = 2024,
        month = jan,
       volume = {109},
       number = {2},
          eid = {023507},
        pages = {023507},
          doi = {10.1103/PhysRevD.109.023507},
archivePrefix = {arXiv},
       eprint = {2309.10133},
 primaryClass = {astro-ph.CO},
       adsurl = {https://scixplorer.org/abs/2024PhRvD.109b3507I}
}

@ARTICLE{2021MNRAS.505..649K,
       author = {{Khrykin}, Ilya S. and {Hennawi}, Joseph F. and {Worseck}, G{\'a}bor and {Davies}, Frederick B.},
        title = "{The first measurement of the quasar lifetime distribution}",
      journal = {\mnras},
         year = 2021,
        month = jul,
       volume = {505},
       number = {1},
        pages = {649-662},
          doi = {10.1093/mnras/stab1288},
       adsurl = {https://ui.adsabs.harvard.edu/abs/2021MNRAS.505..649K}
}

@ARTICLE{2013JCAP...03..024K,
       author = {{Kirkby}, David and {Margala}, Daniel and {Slosar}, An{\v{z}}e and {Bailey}, Stephen and {Busca}, Nicol{\'a}s G. and {Delubac}, Timoth{\'e}e and {Rich}, James and {Bautista}, Julian E. and {Blomqvist}, Michael and {Brownstein}, Joel R. and {Carithers}, Bill and {Croft}, Rupert A.~C. and {Dawson}, Kyle S. and {Font-Ribera}, Andreu and {Miralda-Escud{\'e}}, Jordi and {Myers}, Adam D. and {Nichol}, Robert C. and {Palanque-Delabrouille}, Nathalie and {P{\^a}ris}, Isabelle and {Petitjean}, Patrick and {Rossi}, Graziano and {Schlegel}, David J. and {Schneider}, Donald P. and {Viel}, Matteo and {Weinberg}, David H. and {Y{\`e}che}, Christophe},
        title = "{Fitting methods for baryon acoustic oscillations in the Lyman-{\ensuremath{\alpha}} forest fluctuations in BOSS data release 9}",
      journal = {\jcap},
         year = 2013,
        month = mar,
       volume = {2013},
       number = {3},
          eid = {024},
        pages = {024},
          doi = {10.1088/1475-7516/2013/03/024},
       adsurl = {https://ui.adsabs.harvard.edu/abs/2013JCAP...03..024K}
}

@ARTICLE{1996AnPhy.246...49K,
       author = {{Kosowsky}, A.},
        title = "{Cosmic microwave background polarization.}",
      journal = {Annals of Physics},
         year = 1996,
        month = feb,
       volume = {246},
       number = {1},
        pages = {49-85},
          doi = {10.1006/aphy.1996.0020},
       adsurl = {https://ui.adsabs.harvard.edu/abs/1996AnPhy.246...49K}
}

@ARTICLE{Kulkarni_2019,
       author = {{Kulkarni}, Girish and {Worseck}, G{\'a}bor and {Hennawi}, Joseph F.},
        title = "{Evolution of the AGN UV luminosity function from redshift 7.5}",
      journal = {\mnras},
         year = 2019,
        month = sep,
       volume = {488},
       number = {1},
        pages = {1035-1065},
          doi = {10.1093/mnras/stz1493},
archivePrefix = {arXiv},
       eprint = {1807.09774},
 primaryClass = {astro-ph.GA},
       adsurl = {https://scixplorer.org/abs/2019MNRAS.488.1035K}
}

@ARTICLE{1966AnPhy..37..487L,
       author = {{Lindquist}, Richard W.},
        title = "{Relativistic transport theory}",
      journal = {Annals of Physics},
         year = 1966,
        month = may,
       volume = {37},
       number = {3},
        pages = {487-518},
          doi = {10.1016/0003-4916(66)90207-7},
       adsurl = {https://ui.adsabs.harvard.edu/abs/1966AnPhy..37..487L}
}

@ARTICLE{2023MNRAS.520..948L,
       author = {{Long}, Heyang and {Hirata}, Christopher M.},
        title = "{Probing large-scale ionizing background fluctuation with Lyman {\ensuremath{\alpha}} forest and galaxy cross-correlation at z = 2.4}",
      journal = {\mnras},
         year = 2023,
        month = mar,
       volume = {520},
       number = {1},
        pages = {948-962},
          doi = {10.1093/mnras/stad184},
       adsurl = {https://ui.adsabs.harvard.edu/abs/2023MNRAS.520..948L}
}

@ARTICLE{2004MNRAS.350.1107M,
       author = {{Meiksin}, Avery and {White}, Martin},
        title = "{The effects of ultraviolet background correlations on Ly{\ensuremath{\alpha}} forest flux statistics}",
      journal = {\mnras},
         year = 2004,
        month = may,
       volume = {350},
       number = {3},
        pages = {1107-1126},
          doi = {10.1111/j.1365-2966.2004.07724.x},
       adsurl = {https://ui.adsabs.harvard.edu/abs/2004MNRAS.350.1107M}
}

@ARTICLE{2019MNRAS.482.4777M,
       author = {{Meiksin}, Avery and {McQuinn}, Matthew},
        title = "{Time-dependent fluctuations in the metagalactic photoionization background}",
      journal = {\mnras},
         year = 2019,
        month = feb,
       volume = {482},
       number = {4},
        pages = {4777-4797},
          doi = {10.1093/mnras/sty2907},
       adsurl = {https://ui.adsabs.harvard.edu/abs/2019MNRAS.482.4777M}
}

@ARTICLE{2024MNRAS.535.1035M,
       author = {{Meiksin}, Avery and {Puchwein}, Ewald},
        title = "{The effect of helium reionization on the Ly {\ensuremath{\alpha}} forest hydrogen flux statistics}",
      journal = {\mnras},
         year = 2024,
        month = nov,
       volume = {535},
       number = {1},
        pages = {1035-1051},
          doi = {10.1093/mnras/stae2438},
       adsurl = {https://ui.adsabs.harvard.edu/abs/2024MNRAS.535.1035M}
}

@ARTICLE{Meurant,
       author = {{Meurant}, G{\'e}rard},
        title = "{A Review on the Inverse of Symmetric Tridiagonal and Block Tridiagonal Matrices}",
      journal = {SIAM Journal on Matrix Analysis and Applications},
         year = 1992,
       volume = {13},
       number = {3},
        pages = {707-728},
          doi = {10.1137/0613045}
}

@ARTICLE{2015ARA&A..53..365N,
       author = {{Netzer}, Hagai},
        title = "{Revisiting the Unified Model of Active Galactic Nuclei}",
      journal = {\araa},
         year = 2015,
        month = aug,
       volume = {53},
        pages = {365-408},
          doi = {10.1146/annurev-astro-082214-122302},
       adsurl = {https://ui.adsabs.harvard.edu/abs/2015ARA&A..53..365N}
}

@ARTICLE{1970ApJ...162..815P,
       author = {{Peebles}, P.~J.~E. and {Yu}, J.~T.},
        title = "{Primeval Adiabatic Perturbation in an Expanding Universe}",
      journal = {\apj},
         year = 1970,
        month = dec,
       volume = {162},
        pages = {815},
          doi = {10.1086/150713},
       adsurl = {https://ui.adsabs.harvard.edu/abs/1970ApJ...162..815P}
}

@ARTICLE{Pizzati_2024,
       author = {{Pizzati}, Elia and {Hennawi}, Joseph F. and {Schaye}, Joop and {Schaller}, Matthieu},
        title = "{Revisiting the extreme clustering of z {\ensuremath{\approx}} 4 quasars with large volume cosmological simulations}",
      journal = {\mnras},
         year = 2024,
        month = mar,
       volume = {528},
       number = {3},
        pages = {4466-4489},
          doi = {10.1093/mnras/stae329},
archivePrefix = {arXiv},
       eprint = {2311.17181},
 primaryClass = {astro-ph.GA},
       adsurl = {https://scixplorer.org/abs/2024MNRAS.528.4466P}
}

@ARTICLE{1988ApJ...328..519P,
       author = {{Pogge}, Richard W.},
        title = "{An Extended Ionizing Radiation Cone from the Nucleus of the Seyfert 2 Galaxy NGC 1068}",
      journal = {\apj},
         year = 1988,
        month = may,
       volume = {328},
        pages = {519},
          doi = {10.1086/166309},
       adsurl = {https://ui.adsabs.harvard.edu/abs/1988ApJ...328..519P}
}

@ARTICLE{Pontzen_2014,
       author = {{Pontzen}, Andrew},
        title = "{Scale-dependent bias in the baryonic-acoustic-oscillation-scale intergalactic neutral hydrogen}",
      journal = {\prd},
         year = 2014,
        month = apr,
       volume = {89},
       number = {8},
          eid = {083010},
        pages = {083010},
          doi = {10.1103/PhysRevD.89.083010},
archivePrefix = {arXiv},
       eprint = {1402.0506},
 primaryClass = {astro-ph.CO},
       adsurl = {https://scixplorer.org/abs/2014PhRvD..89h3010P}
}

@ARTICLE{2014ApJ...792L..34P,
       author = {{Pontzen}, Andrew and {Bird}, Simeon and {Peiris}, Hiranya and {Verde}, Licia},
        title = "{Constraints on Ionizing Photon Production from the Large-scale Ly{\ensuremath{\alpha}} Forest}",
      journal = {\apjl},
         year = 2014,
        month = sep,
       volume = {792},
       number = {2},
          eid = {L34},
        pages = {L34},
          doi = {10.1088/2041-8205/792/2/L34},
       adsurl = {https://ui.adsabs.harvard.edu/abs/2014ApJ...792L..34P}
}

@ARTICLE{2019MNRAS.485...47P,
       author = {{Puchwein}, Ewald and {Haardt}, Francesco and {Haehnelt}, Martin G. and {Madau}, Piero},
        title = "{Consistent modelling of the meta-galactic UV background and the thermal/ionization history of the intergalactic medium}",
      journal = {\mnras},
         year = 2019,
        month = may,
       volume = {485},
       number = {1},
        pages = {47-68},
          doi = {10.1093/mnras/stz222},
       adsurl = {https://ui.adsabs.harvard.edu/abs/2019MNRAS.485...47P}
}

@ARTICLE{2023MNRAS.519.6162P,
       author = {{Puchwein}, Ewald and {Bolton}, James S. and {Keating}, Laura C. and {Molaro}, Margherita and {Gaikwad}, Prakash and {Kulkarni}, Girish and {Haehnelt}, Martin G. and {Ir{\v{s}}i{\v{c}}}, Vid and {{\v{S}}oltinsk{\'y}}, Tom{\'a}{\v{s}} and {Viel}, Matteo and {Aubert}, Dominique and {Becker}, George D. and {Meiksin}, Avery},
        title = "{The Sherwood-Relics simulations: overview and impact of patchy reionization and pressure smoothing on the intergalactic medium}",
      journal = {\mnras},
         year = 2023,
        month = mar,
       volume = {519},
       number = {4},
        pages = {6162-6183},
          doi = {10.1093/mnras/stac3761},
       adsurl = {https://ui.adsabs.harvard.edu/abs/2023MNRAS.519.6162P}
}

@ARTICLE{2018ApJ...861..122S,
       author = {{Schmidt}, Tobias M. and {Hennawi}, Joseph F. and {Worseck}, G{\'a}bor and {Davies}, Frederick B. and {Luki{\'c}}, Zarija and {O{\~n}orbe}, Jose},
        title = "{Modeling the He II Transverse Proximity Effect: Constraints on Quasar Lifetime and Obscuration}",
      journal = {\apj},
         year = 2018,
        month = jul,
       volume = {861},
       number = {2},
          eid = {122},
        pages = {122},
          doi = {10.3847/1538-4357/aac8e4},
       adsurl = {https://ui.adsabs.harvard.edu/abs/2018ApJ...861..122S}
}

@ARTICLE{1992MNRAS.259..725S,
       author = {{Small}, Todd A. and {Blandford}, Roger D.},
        title = "{Quasar evolution and the growth of black holes.}",
      journal = {\mnras},
         year = 1992,
        month = dec,
       volume = {259},
        pages = {725-737},
          doi = {10.1093/mnras/259.4.725},
       adsurl = {https://ui.adsabs.harvard.edu/abs/1992MNRAS.259..725S}
}

@ARTICLE{Suarez_2017,
       author = {{Suarez}, Teresita and {Pontzen}, Andrew},
        title = "{Large-scale fluctuations in the cosmic ionizing background: the impact of beamed source emission}",
      journal = {\mnras},
         year = 2017,
        month = dec,
       volume = {472},
       number = {3},
        pages = {2643-2650},
          doi = {10.1093/mnras/stx2104},
archivePrefix = {arXiv},
       eprint = {1706.02716},
 primaryClass = {astro-ph.CO},
       adsurl = {https://scixplorer.org/abs/2017MNRAS.472.2643S}
}

@ARTICLE{1989Natur.341..422T,
       author = {{Tadhunter}, Clive and {Tsvetanov}, Zlatan},
        title = "{Anisotropic ionizing radiation in NGC5252}",
      journal = {\nat},
         year = 1989,
        month = oct,
       volume = {341},
       number = {6241},
        pages = {422-424},
          doi = {10.1038/341422a0},
       adsurl = {https://ui.adsabs.harvard.edu/abs/1989Natur.341..422T}
}

@ARTICLE{2020,
       author = {{Planck Collaboration} and {Aghanim}, N. and {Akrami}, Y. and {Ashdown}, M. and {Aumont}, J. and {Baccigalupi}, C. and {Ballardini}, M. and {Banday}, A.~J. and {Barreiro}, R.~B. and {Bartolo}, N. and et al.},
        title = "{Planck 2018 results. VI. Cosmological parameters}",
      journal = {\aap},
         year = 2020,
        month = sep,
       volume = {641},
          eid = {A6},
        pages = {A6},
          doi = {10.1051/0004-6361/201833910},
archivePrefix = {arXiv},
       eprint = {1807.06209},
 primaryClass = {astro-ph.CO},
       adsurl = {https://scixplorer.org/abs/2020A&A...641A...6P}
}

@ARTICLE{2024MNRAS.535..621T,
       author = {{Trindade Falc{\~a}o}, Anna and {Kraemer}, S.~B. and {Fischer}, T.~C. and {Schmitt}, H.~R. and {Feuillet}, L. and {Crenshaw}, D.~M. and {Revalski}, M. and {Maksym}, W.~P. and {Vestergaard}, M. and {Elvis}, M. and {Gaskell}, C.~M. and {Ho}, L.~C. and {Netzer}, H. and {Storchi-Bergmann}, T. and {Turner}, T.~J. and {Ward}, M.~J.},
        title = "{Hubble Space Telescope observations of nearby type 1 quasars. I. Characterization of the extended [O III] 5007 {\r{A}} emission}",
      journal = {\mnras},
         year = 2024,
        month = nov,
       volume = {535},
       number = {1},
        pages = {621-633},
          doi = {10.1093/mnras/stae2412},
       adsurl = {https://ui.adsabs.harvard.edu/abs/2024MNRAS.535..621T}
}

@ARTICLE{Ma_1995,
       author = {{Ma}, Chung-Pei and {Bertschinger}, Edmund},
        title = "{Cosmological Perturbation Theory in the Synchronous and Conformal Newtonian Gauges}",
      journal = {\apj},
         year = 1995,
        month = dec,
       volume = {455},
        pages = {7},
          doi = {10.1086/176550},
archivePrefix = {arXiv},
       eprint = {astro-ph/9506072},
 primaryClass = {astro-ph},
       adsurl = {https://scixplorer.org/abs/1995ApJ...455....7M}
}

@ARTICLE{2008MNRAS.390.1179W,
       author = {{White}, Martin and {Martini}, Paul and {Cohn}, J.~D.},
        title = "{Constraints on the correlation between QSO luminosity and host halo mass from high-redshift quasar clustering}",
      journal = {\mnras},
         year = 2008,
        month = nov,
       volume = {390},
       number = {3},
        pages = {1179-1184},
          doi = {10.1111/j.1365-2966.2008.13817.x},
       adsurl = {https://ui.adsabs.harvard.edu/abs/2008MNRAS.390.1179W}
}

@ARTICLE{2003AJ....126....1W,
       author = {{White}, Richard L. and {Becker}, Robert H. and {Fan}, Xiaohui and {Strauss}, Michael A.},
        title = "{Probing the Ionization State of the Universe at z>6}",
      journal = {\aj},
         year = 2003,
        month = jul,
       volume = {126},
       number = {1},
        pages = {1-14},
          doi = {10.1086/375547},
       adsurl = {https://ui.adsabs.harvard.edu/abs/2003AJ....126....1W}
}

@ARTICLE{2014MNRAS.445.1745W,
       author = {{Worseck}, G{\'a}bor and {Prochaska}, J. Xavier and {O'Meara}, John M. and {Becker}, George D. and {Ellison}, Sara L. and {Lopez}, Sebastian and {Meiksin}, Avery and {M{\'e}nard}, Brice and {Murphy}, Michael T. and {Fumagalli}, Michele},
        title = "{The Giant Gemini GMOS survey of z$_{em}$ > 4.4 quasars - I. Measuring the mean free path across cosmic time}",
      journal = {\mnras},
         year = 2014,
        month = dec,
       volume = {445},
       number = {2},
        pages = {1745-1760},
          doi = {10.1093/mnras/stu1827},
       adsurl = {https://ui.adsabs.harvard.edu/abs/2014MNRAS.445.1745W}
}

@ARTICLE{2002MNRAS.335..965Y,
       author = {{Yu}, Qingjuan and {Tremaine}, Scott},
        title = "{Observational constraints on growth of massive black holes}",
      journal = {\mnras},
         year = 2002,
        month = oct,
       volume = {335},
       number = {4},
        pages = {965-976},
          doi = {10.1046/j.1365-8711.2002.05532.x},
       adsurl = {https://ui.adsabs.harvard.edu/abs/2002MNRAS.335..965Y}
}

@ARTICLE{2019ApJ...883..123Z,
       author = {{Zheng}, Wei and {Meiksin}, Avery and {Syphers}, David},
        title = "{Development of Hydrogen and Helium Proximity Zones around Quasars}",
      journal = {\apj},
         year = 2019,
        month = oct,
       volume = {883},
       number = {2},
          eid = {123},
        pages = {123},
          doi = {10.3847/1538-4357/ab3b5c},
       adsurl = {https://ui.adsabs.harvard.edu/abs/2019ApJ...883..123Z}
}

@ARTICLE{lesgourgues2011cosmiclinearanisotropysolving,
       author = {{Blas}, Diego and {Lesgourgues}, Julien and {Tram}, Thomas},
        title = "{The Cosmic Linear Anisotropy Solving System (CLASS). Part II: Approximation schemes}",
      journal = {\jcap},
         year = 2011,
        month = jul,
       volume = {2011},
       number = {7},
          eid = {034},
        pages = {034},
          doi = {10.1088/1475-7516/2011/07/034},
archivePrefix = {arXiv},
       eprint = {1104.2933},
 primaryClass = {astro-ph.CO},
       adsurl = {https://scixplorer.org/abs/2011JCAP...07..034B}
}

@ARTICLE{Ir_i__2016,
       author = {{Ir{\v{s}}i{\v{c}}}, Vid and {Di Dio}, Enea and {Viel}, Matteo},
        title = "{Relativistic effects in Lyman-{\ensuremath{\alpha}} forest}",
      journal = {\jcap},
         year = 2016,
        month = feb,
       volume = {2016},
       number = {2},
        pages = {051-051},
          doi = {10.1088/1475-7516/2016/02/051},
archivePrefix = {arXiv},
       eprint = {1510.03436},
 primaryClass = {astro-ph.CO},
       adsurl = {https://scixplorer.org/abs/2016JCAP...02..051I}
}

@ARTICLE{1987MNRAS.227....1K,
       author = {{Kaiser}, Nick},
        title = "{Clustering in real space and in redshift space}",
      journal = {\mnras},
         year = 1987,
        month = jul,
       volume = {227},
        pages = {1-21},
          doi = {10.1093/mnras/227.1.1},
       adsurl = {https://ui.adsabs.harvard.edu/abs/1987MNRAS.227....1K}
}

@ARTICLE{harris2020array,
       author = {{Harris}, Charles R. and {Millman}, K. Jarrod and {van der Walt}, St{\'e}fan J. and {Gommers}, Ralf and {Virtanen}, Pauli and {Cournapeau}, David and {Wieser}, Eric and {Taylor}, Julian and {Berg}, Sebastian and {Smith}, Nathaniel J. and et al.},
        title = "{Array programming with NumPy}",
      journal = {\nat},
         year = 2020,
        month = sep,
       volume = {585},
       number = {7825},
        pages = {357-362},
          doi = {10.1038/s41586-020-2649-2},
archivePrefix = {arXiv},
       eprint = {2006.10256},
 primaryClass = {cs.MS},
       adsurl = {https://scixplorer.org/abs/2020Natur.585..357H}
}

@ARTICLE{2020SciPy-NMeth,
       author = {{Virtanen}, Pauli and {Gommers}, Ralf and {Oliphant}, Travis E. and {Haberland}, Matt and {Reddy}, Tyler and {Cournapeau}, David and {Burovski}, Evgeni and {Peterson}, Pearu and {Weckesser}, Warren and {Bright}, Jonathan and et al.},
        title = "{SciPy 1.0: fundamental algorithms for scientific computing in Python}",
      journal = {Nature Methods},
         year = 2020,
        month = feb,
       volume = {17},
        pages = {261-272},
          doi = {10.1038/s41592-019-0686-2},
archivePrefix = {arXiv},
       eprint = {1907.10121},
 primaryClass = {cs.MS},
       adsurl = {https://scixplorer.org/abs/2020NaMet..17..261V}
}

@ARTICLE{2018,
       author = {{Astropy Collaboration} and {Price-Whelan}, A.~M. and {Sip{\H{o}}cz}, B.~M. and {G{\"u}nther}, H.~M. and {Lim}, P.~L. and {Crawford}, S.~M. and {Conseil}, S. and {Shupe}, D.~L. and {Craig}, M.~W. and {Dencheva}, N. and et al.},
        title = "{The Astropy Project: Building an Open-science Project and Status of the v2.0 Core Package}",
      journal = {\aj},
         year = 2018,
        month = sep,
       volume = {156},
       number = {3},
          eid = {123},
        pages = {123},
          doi = {10.3847/1538-3881/aabc4f},
archivePrefix = {arXiv},
       eprint = {1801.02634},
 primaryClass = {astro-ph.IM},
       adsurl = {https://scixplorer.org/abs/2018AJ....156..123A}
}

\end{document}